\documentclass[a4paper,11pt]{article}
\pdfoutput=1
\usepackage{jcappub} 
\usepackage{amsmath,amssymb}
\usepackage{graphicx} 
\usepackage{dcolumn}
\usepackage{bm}
\usepackage{hyperref}
\usepackage{xcolor}
\usepackage[normalem]{ulem}
\usepackage{comment}
\usepackage{diagbox}
\usepackage{float}
\usepackage{afterpage}
\usepackage{appendix}
\usepackage{mathtools}
\usepackage{accents}
\newcommand*{\dt}[1]{%
  \accentset{\mbox{\large\bfseries .}}{#1}}

\renewcommand\[{\begin{equation}} 
\renewcommand\]{\end{equation}}

\newcommand{\GeV}{\rm GeV}

\definecolor{blue}{rgb}{0.35, 0.43, 0.62}

\definecolor{lightPurple}{rgb}
{.55,.5,.7}

\definecolor{green}{rgb}{0.43, 0.53, 0.22}
\usepackage{tabularx}
\usepackage{multirow}
\usepackage{array}
\usepackage{ulem}

\begin{document}

\title{Enhancement of Supermassive Black Hole Production from Dissipative Dark Matter}

\author[a,b,c]{Niayesh Afshordi,}
\author[d,e]{David Dunsky,}
\author[f]{Akshay Ghalsasi,}
\author[f]{and Lisa Randall}
\affiliation[a]{Waterloo Centre for Astrophysics, University of Waterloo, Waterloo, ON, N2L 3G1, Canada}
\affiliation[b]{Department of Physics and Astronomy, University of Waterloo, 200 University Ave W, N2L 3G1, Waterloo, Canada}
\affiliation[c]{Perimeter Institute For Theoretical Physics, 31 Caroline St N, Waterloo, ON, N2L 2Y5, Canada}

\affiliation[d]{Center for Cosmology and Particle Physics, Department of Physics, New York University, New York, NY 10003, USA}

\affiliation[e]{Maryland Center for Fundamental Physics, Department of Physics,
University of Maryland, College Park, MD 20742, USA}
\affiliation[f]{Department of Physics, Harvard University, Cambridge, MA 02138, U.S.A.}
\emailAdd{nafshordi@pitp.ca}
\emailAdd{ddunsky@umd.edu}\emailAdd{aghalsasi@fas.harvard.edu} \emailAdd{randall@physics.harvard.edu}

\date{\today}

\abstract
{
Even if most dark matter is cold and collisionless, a subdominant component that can radiate away its energy would cool and collapse much as baryons do. In this work, we show how such a dissipative dark matter (DDM) component can explain the high-redshift supermassive black holes (SMBHs) observed by the James Webb Space Telescope, which are challenging to reconcile with standard astrophysical models. We chronicle the rich astrophysical phenomenology of black hole formation and growth in the presence of DDM. Following a realistic halo growth history, we compute how much DDM cools and settles into the galaxy as a function of redshift. 
 We show how cold DDM in the galaxy can form gravitationally bound clumps that Jeans collapse to source heavy black hole seeds or partially remain as gravitationally unbound diffuse DDM gas that can lose angular momentum via gravitational torques and migrate towards the galactic center to feed a central black hole that was formed from conventional matter or from DDM. We show how the DDM accretion disk surrounding this central black hole can possess a significantly lower opacity than a SM accretion disk, leading to reduced radiation pressure and thus to super-Eddington accretion. We isolate a region of parameter space with 
``neutral accretion'' not directly constrained by Eddington accretion and a region of parameter space in which direct collapse black holes form. Altogether we find a large region of DDM parameter space in which some or all of these effects enhance SMBH production to match high-redshift observations.}
\maketitle

\newpage
\section{Introduction}
\label{sec:intro}

\begin{figure}
    \centering
    \includegraphics[width=0.99\linewidth]{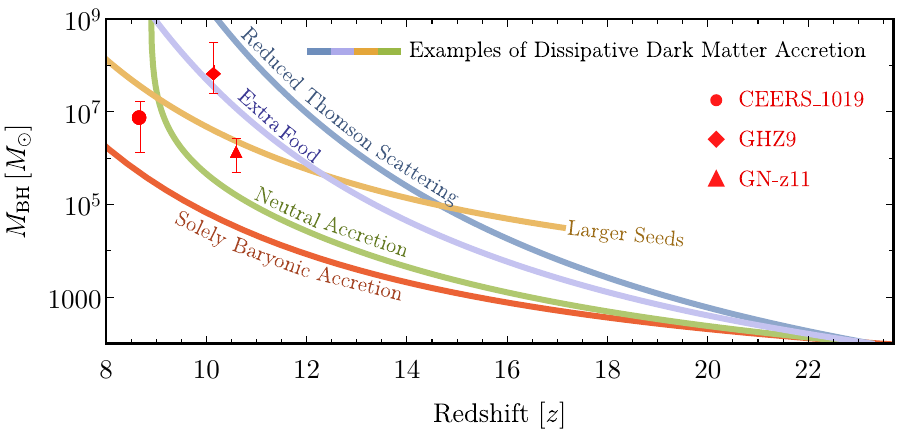}
    \caption{
    The growth of a SMBH as a function of redshift assuming Eddington-limited accretion with radiative efficiency of $\eta = 0.1$ and an unlimited reservoir to accrete from. The {\bf \color{red} red} curve shows the SMBH evolution assuming just SM accretion from a $100 M_{\odot}$ BH seed originating from a Pop III star. The {\bf \color{lightPurple} purple} $(\alpha_{\rm SM},m_e,m_p)$, {\bf \color{blue} blue} $(\alpha_{\rm SM},1.25m_e,m_p)$, and {\bf \color{green} green} $(5\alpha_{\rm SM},2.5m_e,m_p)$ contours show SMBH evolution for the same $100M_{\odot}$ BH seed but including DDM accretion with different $(\alpha_X,m_c,m_X)$. The {\bf \color{orange} orange} curve shows SM+DDM accretion from a BH formed from a DDM star in a dark atomically cooled cloud with $(\alpha_{\rm SM},0.1m_e,m_p)$. Each DDM + SM curve demonstrates a particular way DDM can enhance SMBH growth compared to pure SM baryonic accretion ({\bf \color{red} red}); see Sec.\,\ref{sec:illustrate} for more details on the  $(\alpha_X,m_c,m_X)$ that can explain the benchmark SMBH observations ({\bf \color{red} red} points), taking into account the limited reservoir for the SMBH.}
    \label{fig:MBHScatterPlot}
\end{figure}

The James Webb Space Telescope (JWST) has recently opened a new window into the early Universe. Among  the many striking observations is the existence of supermassive black holes (SMBHs) at high redshifts. The first discoveries include a mass of $M_{\rm BH} \sim 10^{7} M_{\odot}$ observed at redshift $z = 8.7$ (CEERS\_1019) \cite{2023ApJ...953L..29L} and another of mass $M_{\rm BH} \sim 10^{6} M_{\odot}$ at redshift $z = 10.6$ (GN-z11)\cite{Maiolino:2023zdu}, with new discoveries constantly pushing the mass/redshift frontier.
Another high-redshift black hole (GHz9) has been observed using the Chandra X-ray observatory with $M_{\rm BH} \sim 10^{7} - 10^{8} M_{\odot}$ at $z = 10.1$ \cite{Kovacs:2024zfh,2025ApJ...989...75N}.  The red points in Fig.\,\ref{fig:MBHScatterPlot} highlight these observations. 
Prior to JWST, surveys of high redshift quasars  found extremely massive BHs between $6 \lesssim z \lesssim 8$, the heaviest having a mass $M_{\rm BH} = 1.2 \times 10^{10}M_{\odot}$ at $z = 6.3$ \cite{2015Natur.518..512W} and  the earliest active SMBH having a mass $M_{\rm BH} = 7.8 \times 10^{8} M_{\odot}$ at $z = 7.54$ \cite{Banados:2017unc}.

The existence of such heavy black holes (BHs) within the first billion years of cosmic history poses an interesting question as to how these BHs formed (see \cite{Inayoshi:2019fun} for a review). This is because the collapse of Population (Pop) III stars is expected to seed BHs with masses of order $10^2M_{\odot}$  \cite{Hirano:2013lba}, and even growing at their maximum accretion rate, known as the Eddington limit, these light seeds are unable to grow quickly enough to explain the large SMBH masses seen by these high-z observations. This was already a question before JWST, but with the newer results, the question has become even more pertinent.
The time it takes to grow a seed BH of mass $M_{\rm seed}$ to a SMBH of mass $M_{\rm SMBH}$ through Eddington-limited accretion is 
\begin{align}
    \label{eq:tgroweddington}
    t_{\rm grow} = \frac{\eta}{1-\eta}\tau_{\rm sal} ~ \log\left(\frac{M_{\rm SMBH}}{M_{\rm seed}}\right) \approx (3-30) \times 10^{7} {\rm yrs} ~ \log\left(\frac{M_{\rm SMBH}}{M_{\rm seed}}\right) \, ,
\end{align}
where $\tau_{\rm sal} = 4.5 \times 10^{8}~{\rm yrs}$ is the Salpeter time \cite{Salpeter:1964kb}, and $\eta$ is the efficiency with which infalling matter is converted into radiation (see Sec.\,\ref{sec:bhacc} for more details). For a non-spinning BH,  $\eta = 0.057$, whereas for a maximally spinning BH, $\eta = 0.42 $ \cite{Shapiro:2004ud}. However, $\eta > 0.1$ is a more realistic range  considering non-zero BH spin and episodic accretion (see Sec.\,\ref{sec:bhacc} for more details). 
With these expected accretion efficiencies, the duration $t_{\rm grow}$ is too slow for standard BH seeds to match the observations of high-redshift SMBHs. This can be seen by the red contour of Fig.\,\ref{fig:MBHScatterPlot}, which shows the evolution of $M_{\rm BH}$ for $\eta =0.1$, assuming a seed mass of a typical Pop III star, $M_{\rm seed} = 10^2 M_{\odot}$  at $z \gtrsim 20$.

A solution to early BH growth must rely on  either increasing the seed mass, relaxing the bound on the Eddington accretion timescale, forming the seeds earlier, or a combination of the above. Multiple solutions have already been proposed along each of these lines. Since $t_{\rm grow}$ is only logarithmically sensitive to $M_{\rm seed}$, a much larger seed ($> 10^{4} M_{\odot}$) would be required to  make $t_{\rm grow}$ smaller than the age of the universe at the time of observations.   Direct collapse of ``pristine'' gas (gas without molecular or metallic cooling) might allow for large seeds with $M_{\rm seed} = 10^{5-6} M_{\odot}$ which can subsequently grow by Eddington limited accretion \cite{Bromm:2002hb, Volonteri:2005fj, Lodato:2006hw,Chon:2026vqc}.
However, heavy seeds from direct collapse require special environments with no molecular cooling. As of now, JWST has found some evidence of the required large Lyman-Werner flux needed to destroy molecules, but only near little red dots \cite{baggen2026connecting,Pacucci:2026occ}. Another suggested mechanism for forming heavy seeds is the collision of stars in dense stellar clusters \cite{2008ApJ...686..801O,2009ApJ...694..302D}.
Note that forming the seed earlier is not particularly helpful since the Eddington timescale is comparable to the age of the universe at the high redshifts at which such seeds form, as can be seen by the negligible slope of the contours of Fig.\,\ref{fig:MBHScatterPlot} at $z \gtrsim 20$. Significant growth at such high redshifts  requires the BH to accrete faster than the Eddington limit. Super-Eddington accretion rates have been proposed for spherically symmetric Bondi accretion where the photons are trapped at a radius much smaller than the Bondi radius \cite{2015MNRAS.452.1922P,2016MNRAS.459.3738I,Ryu:2016dou} as well as non-spherically symmetric accretion \cite{Abramowicz:2004vi,McKinney:2015lma}.

Several beyond the Standard Model (BSM) solutions have also been proposed as sources of large seeds and/or enhanced accretion rates \cite{Qin:2025ymc, Pollack:2014rja,Hu:2005cd, Padilla:2020sjy, Feng:2021rst, Hennawi:2001be,Xiao:2021ftk}. Such models do require as-yet unseen physics. However, unlike the Standard Model (SM) explanations, they do not require exotic astrophysical mechanisms. 

If the proposed exotic astrophysical mechanisms are not supported by future observations, some new physics might be called for. To further motivate our study, new physics solutions should be distinguishable (with enough data) from SM origins, helping us learn both about BH growth and BSM physics. Finally, in carefully evaluating non-standard theories, we often learn more about conventional physics as well. 

\begin{figure}
    \centering
    \includegraphics[width=0.99\linewidth]{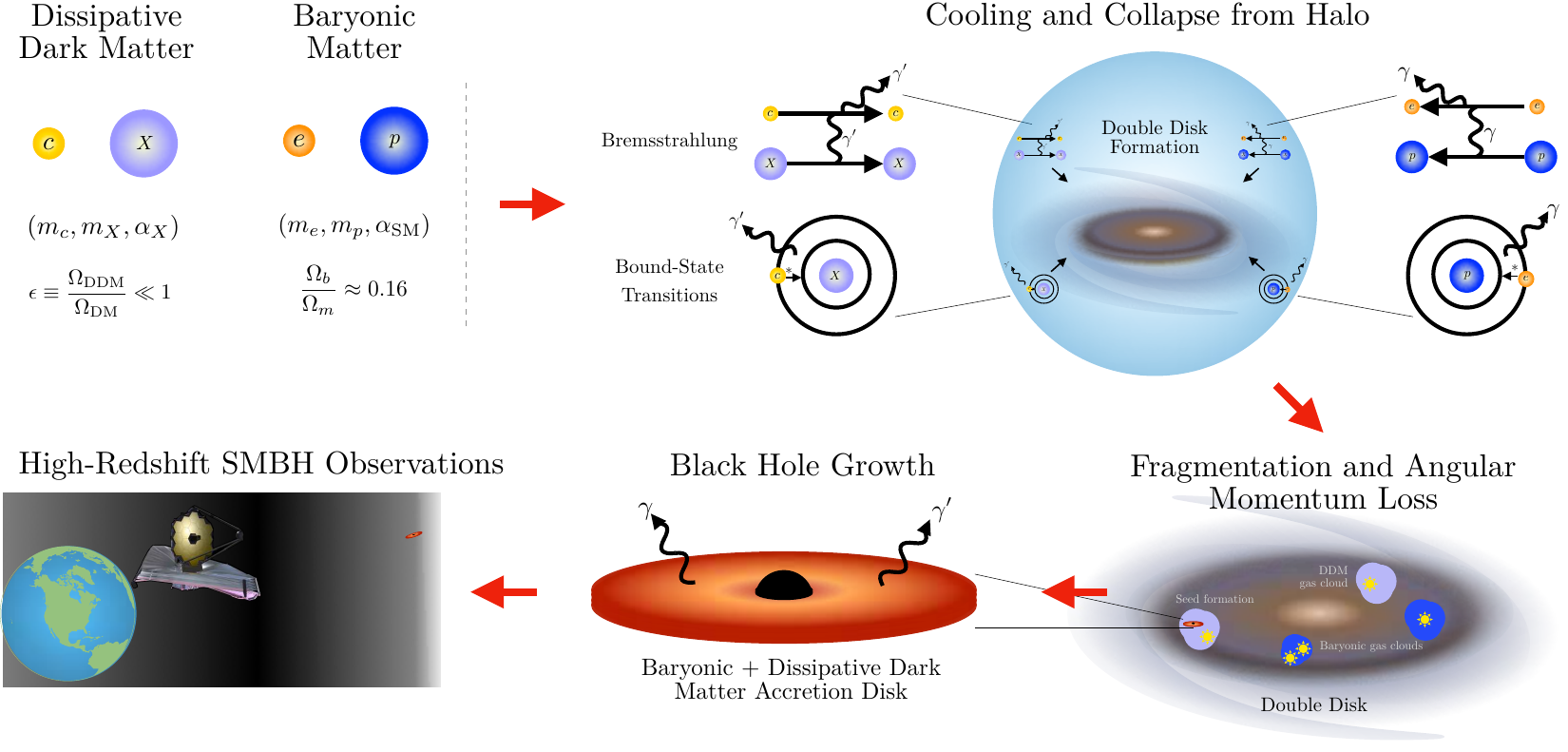}
    \caption{A schematic illustration of growth of a SMBH assuming DDM. In addition to the usual SM physics, DDM can cool through bremsstrahlung or atomic cooling allowing it to form a dark galactic disk which, together with the SM disk, form a double-disk. In the double-disk, the DDM and SM can lose angular momentum through non-axisymmetric torques leading to the flow of gas into the inner region of the galaxy where it can become part of the accretion disk around the central BH. Like baryonic matter, the DDM gas can also fragment to form DDM stars which eventually can collapse to form the seed central BH. The BH then grows through accretion of baryons as well as DDM.}\label{fig:diagramaticSetup}
\end{figure}

In this work, we explore a particular BSM solution to the growth of SMBHs within the paradigm of dissipative dark matter (DDM), as shown schematically in Fig.\,\ref{fig:diagramaticSetup}. Our canonical example of DDM will be a sector of a sub-component of dark matter, consisting of a dark proton with mass $m_{X}$, dark electron with mass $m_{c}$, and a massless dark photon which couples with a dark electromagnetic fine-structure constant $\alpha_{X}$. This simple model for a component of dark matter is sometimes referred to as atomic dark matter (aDM). Such a model is perhaps the simplest DDM theory. Since we know very little about the make-up of dark matter, it is worth entertaining the notion that -- like the Standard Model -- dark matter consists of more than one type of species. If such dark matter interacts non-gravitationally only with itself, the primary way to search for its existence will be through deviations to expected structure formation (though see \cite{Dunsky:2025pvd} for an alternative signal).

A fractional component of DDM can have significant effects on astronomy, as discussed in \cite{Fan:2013yva,Randall:2014kta,Kramer:2016dew,Kramer:2016dqu,Ghalsasi:2017jna,Fernandez:2022zmc,Agrawal:2016quu}.
Previous work considered parameters that might lead to a thin dark disk, at the verge of fragmentation. Here, we study a different  regime in which we exploit fragmentation due to the Toomre instability. Such an instability could lead to a significant amount of DDM in the galactic center, despite the overall small fraction of DDM.

We show how such a DDM component can enhance BH seed masses and/or source faster accretion, thereby offering a BSM solution to the anomalously large SMBHs in the early universe. The formation and growth of SMBHs within galaxies proceeds through a series of interconnected steps: the story begins with the host galaxy growing through mergers until its virial temperature is large enough for gas to ionize and start cooling and collapsing to form a galactic disk, as indicated in the top right  panel of Fig.\,\ref{fig:diagramaticSetup}. Within the SM and DDM galactic disks, further collapse of density perturbations in the gas occur on length scales larger than the Jeans scale, which collapse and form DDM stars, which can seed the first BHs.
\footnote{Since we assume no nuclear physics in the dark sectors, the collapsed objects formed from dark baryons are not powered by fusion. We will refer to them as dissipative dark matter stars (DDM stars). Further work can include seeing how this scenario would be modified in a model that still more closely mimics SM physics.}

The rate of growth of DDM and SM BH 
seeds is determined by physics on galactic scales as well as the physics of the BH accretion disk. The host galaxy of the BH grows by accreting baryons or DDM 
that cool and form the galactic disk. A fraction of SM baryons and DDM then lose enough angular momentum to fall into the central region of the galaxy where they become part of the BH accretion disk that grows the black hole, as indicated in the bottom right panel of Fig.\,\ref{fig:diagramaticSetup}.

\begin{figure}
    \centering
    \includegraphics[width=1\linewidth]{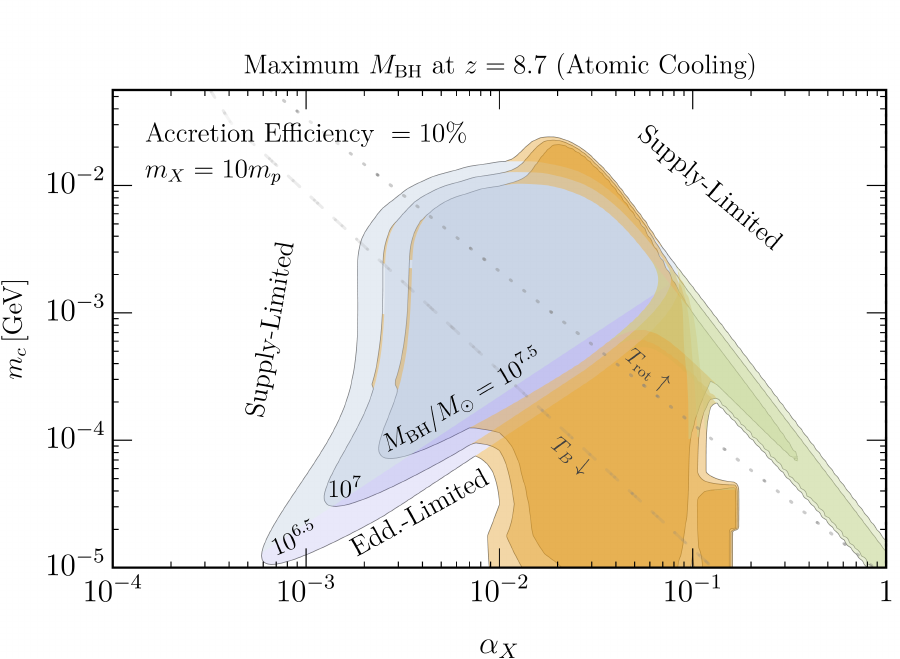}
    \caption{The isocontours for the final mass of the SMBH at $z = 8.7$, for a dark proton mass $m_{X} = 10 m_{p}$. The colors indicate the mechanism responsible for growing a large SMBH: 
    the {\bf \color{blue} blue} region indicates where DDM can cool from the halo and accrete onto the BH at a super-Eddington rate due to the reduced dark Thomson opacity relative to the SM; the {\bf \color{lightPurple} purple} indicates where DDM, even accreting at a sub-Eddington rate, allows for large SMBH; the {\bf \color{orange} orange} to large initial BH seeds formed from the collapse of DDM stars (assuming DDM star formation happens in atomically cooled halos); the {\bf \color{green} green} to neutral accretion of DDM. To the left of the dashed line labeled $T_B$, only atomic cooling is efficient, while to the right of the dotted line, molecular cooling is likely to be efficient, so the orange region to the left of the dashed line is the most reliable large seed region.
    We always assume SM star-forming clouds are able to cool efficiently through molecular $H_2$.}\label{fig:illustrationplot}
\end{figure}

Growing SMBHs by DDM accretion has been proposed before \cite{Outmezguine:2018nce, Buckley:2024eoe}, with the authors of \cite{Outmezguine:2018nce} finding it challenging since the $(m_X,m_c,\alpha_X)$ that permit DDM to accrete efficiently onto a BH do not  necessarily permit DDM to cool from the halo into the galactic disk in the first place. Our work differs in four main respects.  A big quantitative difference in our analysis arises because we consider the \textit{cumulative} amount of DDM that cools and falls into the disk over the entire halo history. Second, we determine the fraction of the DDM in the disk that is able to lose sufficient angular momentum and migrate towards the BH at the galactic center. Third, we also incorporate the masses of BH seeds formed from the evolution and collapse of DDM stars. Finally, we compute the effect of radiation pressure on the accreting DDM to find the maximum BH accretion rate. We find a new type of super-Eddington accretion where the temperature of the BH accretion disk is below the DDM binding energy, which we refer to as neutral accretion. Together, these effects can significantly change the ($\alpha_X,m_c,m_X)$ parameter space for which dissipative dark matter offers an explanation to the observations of large SMBHs at high redshifts. Fig. \ref{fig:illustrationplot} illustrates each of these effects that can explain the JWST observations; reduced Thomson scattering (blue), heavy BH seeds (orange) and neutral accretion (green). The entire parameter space also includes the effect of having both DDM and SM gas available for the SMBH to accrete, taking into account the cooling and inflow of the gas that becomes part of the BH accretion disk.

The rest of the paper is organized as follows: In Section \ref{sec:DA}, we introduce the particular DDM model we use and discuss constraints on the parameter space that are independent of the ability for DDM to cool into a galaxy. In Section \ref{sec:MP}, we  model the growth of the main progenitor halo that hosts the SMBH by deriving its average mass accretion history. This allows us to model the formation of the SM as well as the dark components of the galaxy, giving rise to constraints on DDM parameter space as discussed in Section \ref{sec:galaxy}. In Section~\ref{sec:foodNew}, we discuss the fragmentation of gas in the galaxy and the formation of gravitationally bound DDM clumps. We estimate the gas fraction that is not bound in DDM stars and highlight how such diffuse gas can lose angular momentum and flow to the center of the galaxy to feed the BH.  In Section \ref{sec:ddmstars}, we discuss the formation and evolution of DDM stars, their masses and the DDM parameter space that forms BH seeds. We find that parts of the DDM parameter space forms large enough seeds to explain the JWST observations. In particular, we find a region that corresponds to direct collapse in atomically cooled halos. In Section \ref{sec:bhacc}, we explain the Eddington limit for BH accretion. In order to get the BH accretion rate precisely, we solve the $\alpha-$disk accretion model. A major result of our analysis is that for  parts of the parameter space, the accretion disk temperature drops below the binding energy of DDM, allowing for {\it neutral
} super-Eddington accretion, even for geometrically thin disks. In Section \ref{sec:illustrate} we combine the physics discussed in the previous sections and introduce an algorithm to calculate the BH growth for any given point in parameter space. We also discuss the high redshift observations that we aim to explain in this work. We then use the algorithm to calculate the BH evolution across the DDM parameter space, illustrate  the different ways DDM can help enhance SMBH growth, and highlight the parameter space that can explain the high redshift SMBH observations. In Section \ref{sec:future}, we discuss future prospects and observations that can support the existence of DDM, and conclude in Section \ref{sec:con}.
\section{Dissipative Dark Matter} 
\label{sec:DA}

We are interested in a model in which dissipation enhances the density of dark matter so that it falls out of the halo and can ultimately contribute to compact galactic objects. One example is a model containing a  fraction of dark matter with interactions analogous to those of the Standard Model.  We therefore consider a simple dark sector charged under its own $U(1)$. The model consists of a heavy charged particle, the ``dark proton", with mass $m_{X}$; a light charged particle, the ``dark electron'', with mass $m_{c}$; and a dark photon that couples with the strength of dark electromagnetic coupling constant $\alpha_{X}$ \footnote{It is assumed that the dark electromagnetic coupling is sufficiently large to allow for annihilation of dark matter and antimatter and that an asymmetry is created in the early Universe.}, as shown schematically in top left panel of Fig.\,\ref{fig:diagramaticSetup}. These darkly charged states constitute only a fraction $\epsilon  = \Omega_{\rm DDM}/\Omega_{\rm DM}$ of the total dark matter abundance.

As the Universe expands and cools, the sector undergoes dark recombination, forming dark neutral bound states with binding energy $B_{X} = \frac{1}{2}\alpha^{2}_{X} m_{c}$, as shown in the top middle panel of Fig.\,\ref{fig:diagramaticSetup}. We assume this dark recombination occurs well before galaxy formation,  that the residual cosmic dark photon background has an unknown present-day temperature, $T_{d,0}$ consistent with bounds on $\Delta N_{\rm eff}$, and that there is no nuclear physics in the dark sector. \footnote{This last assumption is for simplicity. It would also be interesting to allow for nuclear forces. See \cite{Asadi:2026mzg,Asadi:2026oae} for recent work.} Such dark sectors are sometimes motivated in particular models that attempt to explain  the electroweak hierarchy problem (e.g. \cite{Chacko:2005pe,Arkani-Hamed:2016rle}) or in UV completions \cite{Guendelman:2025iof}, but are also motivated as a simple possibility  that can affect structure in ways that we can ultimately test.
DDM and associated phenomenology has been explored extensively \cite{Goldberg:1986nk,Kaplan:2009de, Kaplan:2011yj, Cyr-Racine:2012tfp, Cline:2012is,Cline:2013pca, Fan:2013yva,Fan:2013tia,Fan:2013bea,Cyr-Racine:2013fsa,2014,Foot:2014osa,Foot:2014uba, Foot:2016wvj,Rosenberg:2017qia, Ghalsasi:2017jna,Chang:2018bgx,Shandera:2018xkn,Gresham:2018anj,Essig:2018pzq,Alvarez:2019nwt,Roux:2020wkp,Cyr-Racine:2021oal,Cline:2021itd,Chacko:2021vin,Ryan:2021dis,Gurian:2021qhk,Ryan:2021tgw,Howe:2021neq,Blinov:2021mdk,Bansal:2021dfh,Cruz:2022otv,Peled:2022byr,Roy:2023zar, Gemmell:2023trd,Kouvaris:2015rea, Giudice:2016zpa, Curtin:2019lhm, Hippert:2021fch, Gross:2021qgx, Ryan:2022hku, Gurian:2022nbx, Armstrong:2023cis, Lankester--Broche:2025rkm, Bhalla:2026add, Lankester--Broche:2026wjd}. 
 
As the Universe continues to cool, dark matter -- including DDM -- and baryons form galactic halos. Because the charged sector has self-interactions, it can potentially cool like baryons into a separate but aligned galactic disk. Whether this occurs depends primarily on the relative ratios of the dark atomic binding energy, $B_X$, to the halo virial temperature \cite{Barkana:2000fd},

\begin{align}
    \label{eq:Tvir}
    T_{\rm vir}
     &\simeq 35 ~{\rm eV} \left(\frac{M_{\rm halo}}{10^{10} M_{\odot}\times h^{-1}}\right)^{2/3} \left(\frac{m_{X}}{1 \, \GeV}\right) \left(\frac{1+z}{10}\right) \, .
\end{align}

Here, $h$ is defined in terms of the Hubble constant, $H_0$, by $h \equiv H_0/(100 \,{\rm km s^{-1} Mpc^{-1})} \approx 0.7$. When $T_{\rm vir} \gtrsim B_{X}/10$, the charged dark matter gas is sufficiently ionized to cool through atomic transitions or bremsstrahlung on timescales:

\begin{align}
\label{eq:tcooling}
    &t_{\rm brem} \simeq \frac{9}{32} \left(\frac{3\pi}{2}\right)^{1/2} \left(\frac{m^{3/2}_{c}T_{\rm vir}^{1/2}}{\alpha^{3}_{X}n x_{\rm ion}^{2}}\right) \approx 9\times10^6 \, {\rm yr} \left(\frac{m_c}{m_e}\right)^{3/2} \left(\frac{T_{\rm vir}}{35 \, {\rm eV}}\right)^{1/2} \left(\frac{\alpha_{\rm SM}}{\alpha_X}\right)^{3} \left(\frac{1 \, {\rm cm^{-3}}}{n \, x_{\rm ion}^2}\right)\,, \nonumber \\
    &t_{\rm atomic}(T_{\rm vir} > B_{X}) \simeq \frac{\sqrt{243 \pi}}{32}\left(\frac{T_{\rm vir}^{2}}{\alpha^{6}_{X}n(1-x_{\rm ion})}\right) \approx 1\times 10^7 \, {\rm yr} \left(\frac{T_{\rm vir}}{35 \, \rm eV} \right)^2 \left(\frac{\alpha_{\rm SM}}{\alpha_X} \right)^{6} \left(\frac{1 \, {\rm cm^{-3}}}{n(1-x_{\rm ion})} \right),
\end{align}
where $n$ and $x_{\rm ion}$ are the number density and ionization fraction of DDM, respectively. 
\footnote{We conservatively ignore Compton cooling since it depends on $T_{d,0}$, which we do not specify.}
While we use the more accurate cooling rates derived in \cite{Rosenberg:2017qia} in our analysis (see App. \ref{sec:appcoolingtimes} for further details), the  timescales of Eq.\,\eqref{eq:tcooling} are good approximations and highlight how the cooling rates  scale with DDM parameters. In general, large $\alpha_X$ and smaller $m_c$ lead to efficient cooling and collapse into the galaxy, which may subsequently fragment, further cool, and either form a seed or accrete onto an existing black hole. 

One of the conditions for the gas to cool efficiently is that the cooling times are faster than the dynamical time-scale of the halo, $t_{\rm dyn}$. The dynamical (or free-fall) timescale is the time it takes for matter to orbit once around the center of the halo and  is also approximately the timescale to double the halo mass through mergers and accretions. It is given by
\begin{align}
    \label{eq:tdyn}
    t_{\rm dyn} = \frac{1}{\sqrt{8\pi G \times 18\pi^{2} \times \rho_{m}}} \, ,
\end{align}
where $\rho_m$ is the dark matter density and $G$ Newton's constant.

When gas falls into the halo, the dark protons are shock heated to the virial temperature, Eq.\,\ref{eq:Tvir}. We assume the requirement that through Rutherford scattering, dark electrons maintain equilibrium with dark protons. Dark electrons cool fast and cool dark protons as well when  they are in equilibrium, though dark protons can also cool. We note that  requiring the protons and electrons to be in equilibrium is somewhat conservative. This is because if electrons cool faster than protons, it will create a charge gradient, which will drive them towards equilibrium. Such analysis is beyond the scope of this work and here we stick with our conservative choice that the equilibration timescale of the dark protons and electrons, $t_{\rm eq}$, as given by ~\cite{Fan:2013yva, Outmezguine:2018nce}
\begin{align}
    \label{eq:tequil}
    t_{\rm eq} = \frac{m_{X} m_{c}}{2\sqrt{3}\alpha^{2}_{X}n}\left(\frac{3T}{m_{c}}\right)^{3/2} \left(\log\left(1+\frac{T^{2}}{4\alpha^{2}_{X}n^{2/3}}\right)\right)^{-1}\,, 
\end{align}
is faster than the cooling timescale $t_{\rm cool}$. Gas cools most efficiently when  
\begin{align}
    \label{eq:coolcond}
     t_{\rm eq} <t_{\rm cool} \equiv {\rm min}  (t_{\rm{brem}},t_{\rm{atomic}})  < t_{\rm{dyn}} \, .
\end{align}

The fraction of DDM that equilibrates is given by  ${\rm Min[1,(t_{\rm dyn}/t_{\rm eq})]}$. The fraction of equilibrated gas that further cools is given by
${\rm Min[1,(t_{\rm dyn}/t_{\rm cool})]}$. In the following two sections, we quantify the fraction of DDM that can cool as a function of time using realistic halo evolution to infer the typical halo $T_{\rm vir}$ and $\rho_{m}$, and hence $t_{\rm eq}, t_{\rm dyn}$, and $t_{\rm cool}$, as a function of redshift. 

Several observational signatures of DDM exist even when cooling is inefficient, and this limits the maximum DDM fraction, $\epsilon$. For example,  self-interaction limits from bullet cluster observations \cite{Randall:2008ppe} constrain $\epsilon \lesssim 30\%$. DDM can undergo dark acoustic oscillations similar to baryons and leave an imprint on the cosmic microwave background (CMB) as well as the matter power spectrum. Constraints from the CMB \cite{Cyr-Racine:2013fsa,Cyr-Racine:2012tfp, Cyr-Racine:2021oal, Bansal:2021dfh} generically allow $\epsilon < \mathcal{O}(10\%)$, though they can be relaxed by assuming a smaller dark CMB temperature $T_{d,0}$.  For all DDM parameter space, $\epsilon = 5\%$ is allowed, and we will assume this fraction for the remainder of this work.

When cooling is efficient, DDM can collapse either into spheroidal galaxies or into a dark galactic disk \footnote{Collapse also requires the mass that is able to cool be larger than the Jeans mass. However this condition is always satisfied for the region of parameter space where cooling is efficient and large galactic disks can form \cite{1986MNRAS.221...53C}.}. Such a  disk within our own galaxy would impact its gravitational potential and can therefore be constrained by observations of stellar velocities within the Milky Way (MW) galactic disk. Some works found evidence for the existence of such a galactic disk \cite{ 1992ApJ...389..234B, widmark2019measuring}, however subsequent follow-up work as well as recent works using the stellar velocity observations from the {\it Gaia} satellite put a constraint on the DDM disk surface density to be $\Sigma_{\rm DDM} \lesssim 10 M_{\odot}~ {\rm pc}^{-2}$ \cite{Holmberg:1998xu,Kramer:2016dqu, Schutz:2017tfp, Buch:2018qdr, widmark2021weighing} for a thin dark disk of height $\sim 10-100~ {\rm pc}$. However, there is large uncertainty in these constraints as can be seen from the variability in measurements of the height of the Sun above the galactic plane.

The Milky Way (MW) halo is expected to have undergone a major merger around $z \sim 2$, potentially destroying any large disk that had  formed earlier. A dark disk formed from DDM that cooled after $z\sim 2$ requires accounting for less efficient cooling due to reduced number densities at late times.  Hydrodynamical simulations indicate for specific simulated parameter regions that only 20\% of the cooled DDM remains in a disk, while the remaining contributes to the bulge \cite{Roy:2023zar}. We choose the DDM fraction, $\epsilon = 5\%$, to be consistent with the above  as well as the uncertainties in observational constraints \footnote{Previous studies considered constraints on $\epsilon = 0.05$ from the morphology of the dark component of the galaxy \cite{Ghalsasi:2017jna}. However, hydrodynamical simulations are needed to accurately constrain the DDM parameter space from mass measurements of the MW. Indeed for the specific points of the parameter space chosen in the hydrodynamical simulations, the DDM galaxy mass is smaller than the SM galaxy mass at all radii (see Fig.4 in \cite{Roy:2023zar}).} and is consistent within uncertainties in measurements of MW mass.

Finally, the charged dark matter parameter space that we consider is not unbounded. We always take $m_{c} \leq \frac{1}{10} m_{X}$ to preserve the hierarchy between the dark proton and dark electron mass. We take $\alpha_X \lesssim 1$ to avoid relativistic corrections to the dark hydrogen atom. We also assume $m_{c} \geq 10^{-6} ~\GeV$ to keep the electrons non-relativistic at the virial temperatures they experience. 

\section{Modeling the Growth of the Halo}
\label{sec:MP}

The growth of the halo that hosts the SMBH is central to the growth of the SMBH itself since the galactic disk mass is directly proportional to the mass of the halo. Moreover, the halo mass sets the virial temperature of the gas (see Eq. \ref{eq:Tvir}) that determines if the gas can ionize and cool efficiently to form a galactic disk that eventually fragments to form stars and BH seeds as well as transport matter to the center of the galaxy to feed the central BH.  Thus, it is necessary to model the growth of the halo that hosts the SMBH and the cooling of the matter within to correctly constrain the parameter space that allows for  SMBH growth. As our benchmark target we use the CEERS\_1019 observation  \cite{2023ApJ...953L..29L} of a SMBH with mass $M_{\rm SMBH} = 10^{7} M_{\odot}$ in a galaxy with stellar mass $M_{\rm gal} = 3\times 10^{9} M_{\odot}$, implying a halo with mass $M_{\rm halo} \simeq 10^{11} M_{\odot}$ at $z = 8.7$. Our choice of these values for benchmarks is explained in more detail in Sec.\,\ref{sec:illustrate}.

We will now review the Press-Schechter formalism needed to model the growth of the halo. The growth of dark matter halos is hierarchical, i.e. small halos form at earlier redshifts which then merge to form larger halos. The evolution of halos is well captured semi-analytically through the extended Press-Schechter (EPS) formalism that describes the distribution of masses of progenitor halos at an earlier redshift $z_{i}$ that merge to form a larger halo at some later redshift $z_{f}$. EPS uses the fact that matter perturbations in our universe that collapse to form halos are gaussian to an excellent approximation. The variance of the perturbations over a scale $M$ corresponding to radius $R  = \left(\frac{M}{\frac{4\pi}{3} \rho_{M}}\right)^{1/3}$ can be written as

\begin{align}
    \label{eq:S}
    S(M) = \sigma^{2}(M) = \int dk \frac{P(k)}{2 \pi^{2}} \left(\frac{3 j_{1} (k R)}{R}\right)^{2}  \, ,
\end{align}
where $P(k)$ is the linear matter power spectrum at $z = 0$. In the Press-Schechter formalism, overdensities sampled from a gaussian with variance $S(M)$ are considered to be collapsed above a certain critical threshold $\delta_{c}(z) = \frac{1.686}{D(z)}$  where $D(z)$ is the linear growth function calculated in  $\Lambda$CDM cosmology and the factor of 1.686 is the overdensity needed for a perturbation to collapse and form a halo in a spherical collapse model in an expanding universe. See Appendix \ref{app:MPevol} for more details.

The halo mass function (the number density of halos as a function of mass $M$) at a given redshift is given by
\begin{align}
    \label{eq:dndM}
    \frac{dn}{dM} (M,z) = \left(\frac{1}{2 \pi}\right)^{1/2} \frac{\rho_{m}}{M} \frac{\delta_{c}(z)}{\left(S(M)\right)^{3/2}} \left|\frac{dS(M)}{dM}\right|~e^{-\frac{\delta^{2}_{c}(z)}{2 S^(M)}} \, ,
\end{align}
where $\rho_{m}$ is the dark matter background density.

Given the mass of the halo and its redshift, the EPS formalism can reconstruct the distribution of its progenitors at even higher redshift. 
For example, the distribution of halo masses with mass $M_{2}$ at redshift $z_{2}$ that will eventually contribute to the benchmark halo of mass $M_{1} = 10^{11} M_{\odot}$ at redshift $z_{1} = 8.7$ is given by (see for e.g 
\cite{Cole:2000ex,Lacey:1993iv}) 

\begin{align}
    \label{eq:probdist}
    f(M_{2},z_{2}|M_{1},z_{1}) = \frac{\delta_{c}(z_2)-\delta_{c}(z_{1})}{(2 \pi)^{ \scalebox{.8}{$\frac{1}{2}$}}\left(S(M_2)- S(M_1)\right)^{\scalebox{.8}{$\frac{1}{2}$}}} e^{-\frac{(\delta_{c}(z_{2})-\delta_{c}(z_{1}))^{2}}{2(S(M_2)-S(M_1))}} ~  \frac{1}{S(M_2)- S(M_1)}\left|\frac{dS(M)}{dM}\right|_{M = M_{2}}\,.
\end{align}

In general Eq.\,\eqref{eq:probdist} can be used to construct a merger tree of halos (see \cite{Lacey:1993iv}, \cite{Ghalsasi:2017jna}). However, we take a simpler approach where we focus on the evolution of the main progenitor (MP).  The growth of the MP in a merger tree will be stochastic, increasing through both major and minor mergers. Averaging several 
\footnote{The authors of \cite{2014MNRAS.445.1713V} average over 2000 merger tree simulations.}
such merger trees gives the ``average'' history of the MP known as the average mass accretion history (MAH). Note that this should suffice to see whether our parameter space can account for any given observation. However, a more complete analysis would be required to ultimately predict a distribution of masses that can help distinguish our model. We leave this for future work. 

We rely on the work in \cite{2014MNRAS.445.1713V} to construct the average MAH for the MP. The key insight of  that work, evident from Eq.~\ref{eq:probdist}, is that halo growth depends for the most part on $\frac{\delta_{c}(z_2)-\delta_{c}(z_{1})}{(2 \pi)^{1/2}\left(S(M_2)- S(M_1)\right)^{1/2}}$ 
\footnote{Apart from the logarithmic dependence on mass in $\frac{d\log(S(M))}{dM}$ in Eq.\,\eqref{eq:probdist}.}. 
Thus, given the final halo mass, one can define 
\begin{align}
    \label{eq:omega}
    \tilde{\omega}(z| M, M_{f}, z_{f}) = \frac{\delta_{c}(z)-\delta_{c}(z_{f})}{\left(S(M)- S(M_{f})\right)^{1/2}} G^{\gamma}(M, M_{f} ,z_{f})\ ,
\end{align}

such that halo growth is self-similar w.r.t $\tilde{\omega}$.
Here $G^{\gamma}(M,M_{f},z_{f})$ is the perturbing function required to fit the MP data from N-body simulations. Since the halo evolution is self-similar in $\tilde{\omega}$ the median average mass accretion history  $\psi (z) \equiv \langle M(z)/M_{f}\rangle$ can be numerically determined given a final mass $M_{f}$ at redshift $z_{f}$. See Appendix \ref{app:MPevol} or \cite{2014MNRAS.445.1713V} for further details. 

\begin{figure}
    \centering
    \includegraphics[width=1\linewidth]{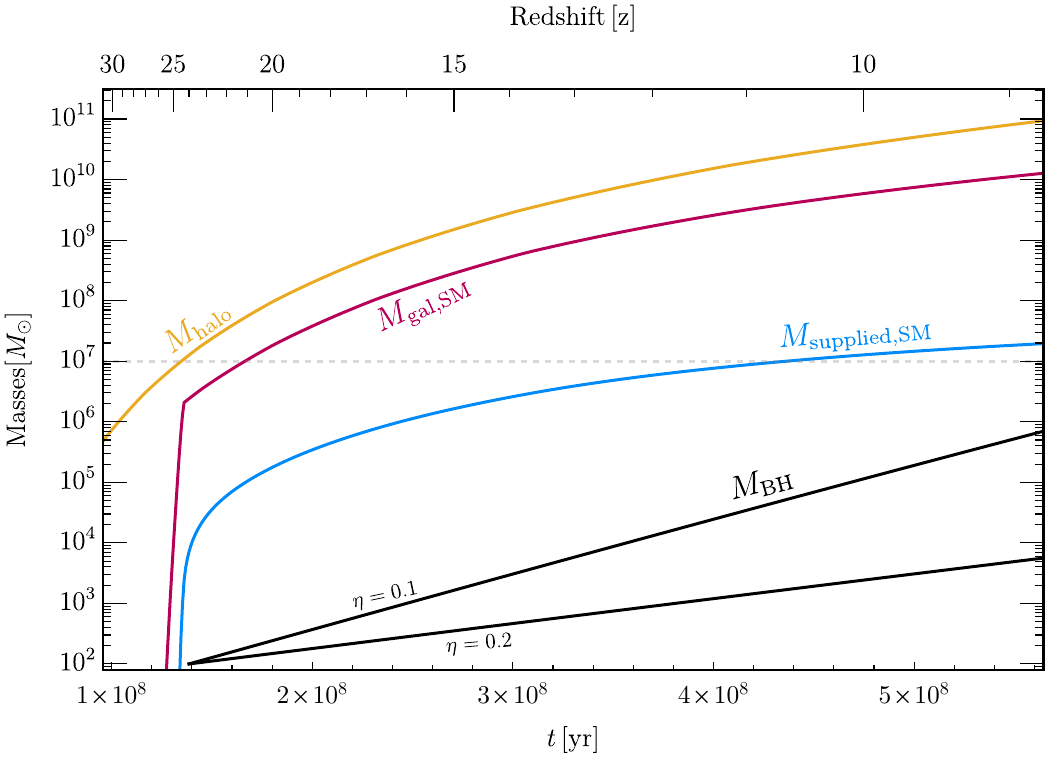}
    \caption{The mass evolution of the mass of the average main progenitor halo (yellow), SM galaxy (magenta), the reservoir of SM baryons that the BH can accrete (blue) and the black hole mass (black) assuming thin disk accretion with radiative efficiency $\eta = 0.1$ and $\eta = 0.2$  from $z = 30$ to $z = 8.7$ for the target observation CEERS\_1019. The dashed gray line indicates the observed mass of the black hole ($10^{7} M_{\odot}$) at $z = 8.7$.  }
    \label{fig:Mpevol}
\end{figure}

Fig. \ref{fig:Mpevol} shows the evolution of the benchmark MP (yellow) with mass $M = 10^{11} M_{\odot}$ at $z = 8.7$ using this formalism. Also shown are the evolution of the SM galaxy (magenta, $M_{\rm disk})$, the mass of the baryons that lose enough angular momentum to become part of the BH accretion disk (blue, $M_{\rm supplied})$ and the growth of the BH (black, $M_{\rm BH}$) which is  described further in Sections \ref{sec:galaxy}, \ref{sec:foodNew} and \ref{sec:bhacc} respectively.     

Given the typical halo mass as a function of redshift, we can determine the density and size of the halo as a function of redshift --  parameters which control the DDM cooling rate and galaxy morphology. Assuming the main progenitor halo in which the galaxy forms possesses an NFW profile, its mass density $\rho$ at a given radius $r$ is 
\begin{align}
    \label{eq:NFW}
    \rho(r) = \frac{\rho_{0}}{\frac{r}{r_{s}}\left(1+ \left(\frac{r}{r_{s}}\right)\right)^{2}} \, ,
\end{align}
where $r_{\rm vir} =  c~ r_{s}$ is the virial radius of the halo, which is related to the scale radius through the concentration parameter $c \approx 10$, 
\footnote{Typically $c$ can take values between $4-40$ but Eq.\,\eqref{eq:rvir} depends only mildly on mass (e.g see \cite{Okoli:2015dta}).}
which parametrizes the average halo density within $r_{\rm vir}$ compared to the background density. The virial radius (assumed to be the radius within which the average density of the halo is $\sim 200$ times the background density) for a halo with NFW profile is 
\begin{align}
    \label{eq:rvir}
    r_{\rm vir} (M_{\rm halo},z) = 0.32 ~{\rm kpc} \times \left(\frac{M_{\rm halo}(z)}{10^{7} M_{\odot}}\right)^{1/3} \left(\frac{21}{1+z}\right) \, ,
\end{align}
where $M_{\rm halo}$ is the mass of the halo enclosed within the virial radius. The amount of matter that can  flow towards the central BH depends on this detailed profile (see Sec. \ref{sec:foodNew}). 

\section{Galaxy Formation}
\label{sec:galaxy}
\subsection{Halo Cooling}

Our model assumes the  galaxy is made of two components: the SM component and the DDM component formed from DDM gas that can cool. We generally assume that the DDM component of the galaxy is a disk that is centered at the same vertical height as the SM disk, and refer to it as the dark disk or the dark component of the galactic disk.  These assumptions might be violated because the two disks are not required to have a common center, in which case the DDM density we assume would be reduced, or because the DDM component of the galaxy is more spheroidal than disk-like. The latter might make for more efficient flow of DDM towards the central BH in early stages due to the lower angular momentum. However, an inner disk will be important for the final stages of BH accretion. The SM and DDM disks are  coupled only gravitationally and can fragment independently. 

We now describe how the dark component of the galactic disk forms. As the main progenitor (MP) evolves, at some redshift the virial temperature becomes comparable to the dark binding energy, $T_{\rm vir} \gtrsim B_{X}/{10}$, after which cooling can become efficient through collisional excitation and bremsstrahlung (see Fig. \ref{figapp:coolingrates}). The condition in Eq.\,\eqref{eq:coolcond} is then typically met, and the DDM can cool and form the dark component of the galaxy. Baryons satisfying their respective cooling condition also contribute to the galaxy. Later on, the virial temperature increases while densities decrease, making cooling inefficient again. Thus, a large part of the galaxy is formed while cooling is efficient, with only incremental growth afterwards. 

For the SM, the virial temperature, Eq.\,\eqref{eq:Tvir}, becomes comparable to the hydrogen binding energy at $z\sim 25$ for the benchmark halo we consider. Taking into account feedback effects, we will assume that $ \epsilon_{\rm SM} = M_{\rm gal,SM}/ M_{\rm halo} = 0.1$ , lower than the cosmologically allowed  maximum fraction $\Omega_{b}/\Omega_{m} \simeq 0.16$. Feedback from stars, supernovae, and black holes eject gas from the galaxy. In the Milky Way, for e.g. $\epsilon_{\rm SM} = 0.05$. However, the large early halos that we consider here are gravitationally more tightly bound and feedback is less successful in ejecting the gas from the galaxy as evidenced by the higher star formation  rate at high redshifts  \cite{Boylan-Kolchin:2024roq}. As the MP grows, more baryons accrete onto the halo and cool efficiently and become part of the galaxy. Since SM cooling and feedback remain efficient, we assume $ \epsilon_{\rm SM} = 0.1$ to be constant. The growth of the SM component of the galaxy is shown by the magenta contour in Fig. \ref{fig:Mpevol}. 

\begin{figure}[h!]
\centering   
\includegraphics[width=0.495\linewidth]{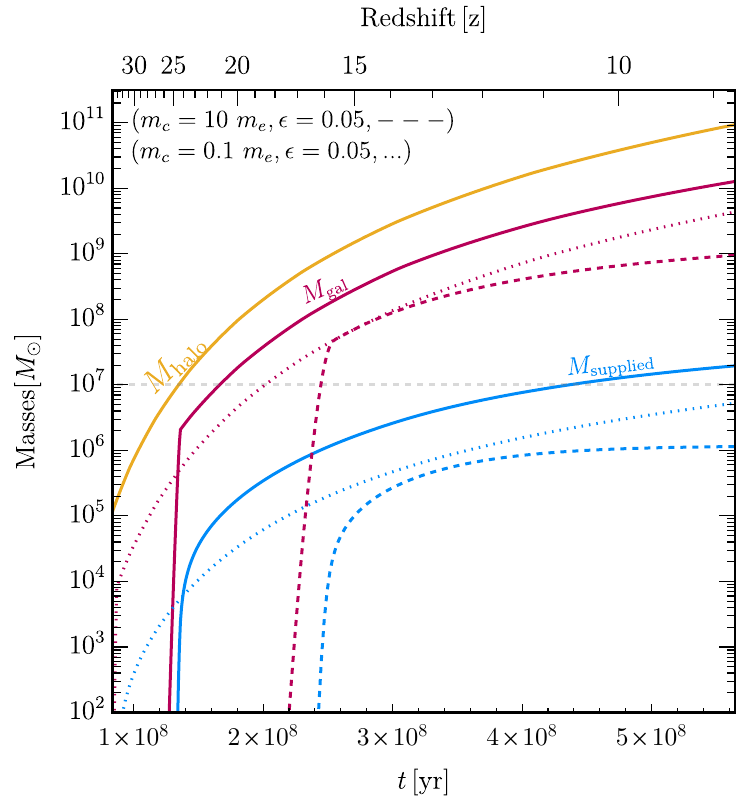}
\includegraphics[width=0.495\linewidth]{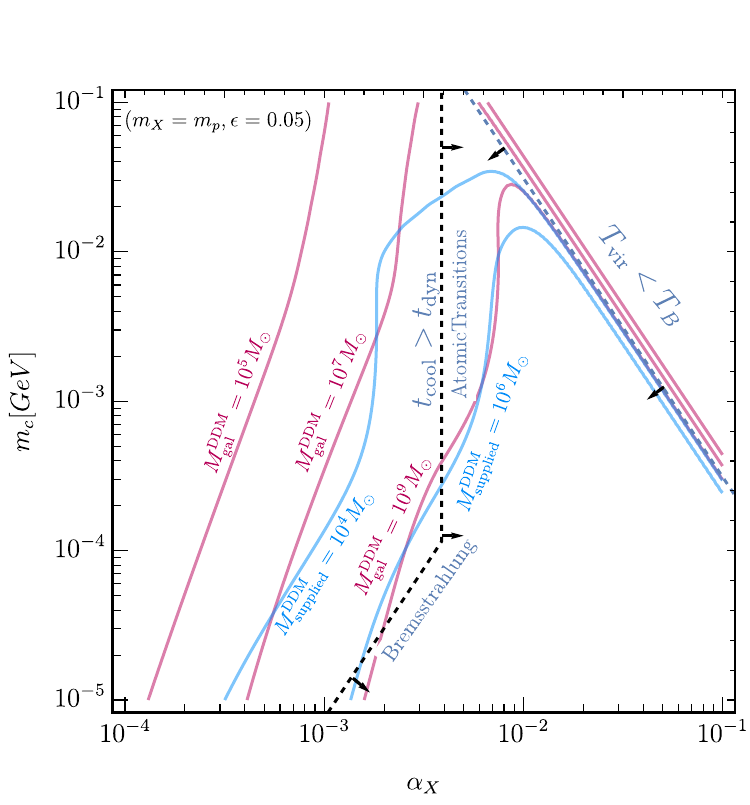}
\caption{
\textbf{Left:} The solid lines are the evolution of the SM galactic disk  (magenta) and $M_{\rm supplied, SM}$ (blue). The dotted (dashed) lines show the corresponding evolution for the DDM galactic disk and $M_{\rm supplied,DDM}$ for $m_{c} = 0.1 m_{e}, (m_{c} = 10 m_{e})$ with $\alpha_{X} = \alpha_{\rm SM}, m_{p} = m_{X}, \epsilon = 0.05$. For lower (larger) binding energy the dark galactic disk forms earlier (later) compared to the SM galactic disk. \textbf{Right:} Isocontours of the dark galactic disk (magenta) as well as dark food $M_{\rm supplied,DDM}$ (blue) for $\epsilon = 0.05, m_{X} = m_p$ for the CEERS\_1019 benchmark ($M_{\rm halo} = 10^{11} M_{\odot}$ at $z = 8.7$). See text for further details.}
\label{fig:DAgalaxy}
\end{figure}

Fig. \ref{fig:DAgalaxy} illustrates the growth of the dark component of the galaxy, showing the accumulated mass of DDM that cools with parameters $m_X = m_p$, $\alpha_X = \alpha_{\rm SM}$, and $m_c = 10 m_e$ (dashed magenta) and $m_c = 0.1 m_e$ (dotted magenta). For comparison, the solid magenta contour shows the SM baryonic mass that cools and comprises the SM component of the galactic disk. For $m_{c} = 0.1 m_{e}$,  the DDM gas begins to cool earlier (corresponding to smaller binding energy), and furthermore cools more efficiently, leading to a larger dark component of the galaxy at $z = 8.7$.

The right panel of Fig. \ref{fig:DAgalaxy} shows the isocontours of the mass of the DDM component of the galaxy, $M^{\rm DDM}_{\rm gal}$ (magenta), and the DDM food $M^{\rm DDM}_{\rm supplied}$ (blue) available for accretion for our benchmark halo of mass $M_{\rm halo} = 10^{11} M_{\odot}$ at $z = 8.7$. \footnote{Dark atoms generally will be at their most efficient cooling at different redshift compared to SM, but the dependence of cooling times on redshift through number densities of atoms is mild and  gives only an $\mathcal{O}(10)$ correction at most.} See Sec. \ref{sec:foodNew} for discussion on  $M^{\rm DDM}_{\rm supplied}$.
Inside the region denoted by the dashed black contour (indicated by arrows), cooling is efficient ($t_{\rm cool} < t_{\rm dyn}$), signifying the parameter space where most of the DDM in our benchmark halo can cool into a disk. Indeed, the magenta contours indicate $M_{\rm gal}^{\rm DDM}$ decreases outside this region. Note that even when cooling is inefficient, the fraction cooled within a dynamical time is $\sim t_{\rm dyn}/t_{\rm cool}$, which can still correspond to an appreciable $M_{\rm gal}^{\rm DDM}$. The top right corner of the panel, corresponding to large $\alpha_X$ and large $m_c$, indicates the region where the dark atomic binding energy is significantly larger than the virial temperature of the halo. In this region, the kinetic energy of the DDM gas is never large enough to excite dark atomic transitions or ionize the gas, making cooling inefficient. Outside this region, cooling can be efficient since the kinetic energy of the gas is large enough to excite atomic transitions or ionize the gas. For example, to the left of the $T_{\rm vir} < T_B$ line, atomic transitions are the dominant cooling mechanism. However,   as $\alpha_X$ becomes smaller, the atomic transition rate decreases and cooling becomes inefficient again, as indicated by the vertical $t_{\rm cool} > t_{\rm dyn}$ line. As $m_c$ decreases, bremsstrahlung becomes significant even for small $\alpha_X$, and cooling can be efficient again, as indicated.

The ability to cool efficiently delineates the relevant DDM parameter space. The virial temperature of the benchmark MP halo at $z = 8.7$ is given by $T_{\rm vir,max}  \simeq 155~{\rm eV} \frac{m_{X}}{m_{p}}$ and is lower at previous redshifts since $T_{\rm vir} (z)$ is a monotonically increasing function with increasing time (decreasing redshift). 
Thus we chose the lower bound on $m_{X} \geq 0.1 m_{p}$ so that we can satisfy $T_{\rm vir} > B_{X}/10$ for a large part of the parameter space. 
One might expect a large fraction of parameter space opens up when $T_{\rm vir} > B_{X}/10$ (right corner of Fig. \ref{fig:DAgalaxy}). However  a larger $m_{X}$ increases the virial temperature,  and furthermore lowers the number density at a fixed $\epsilon$ making it harder to cool (for the parameter space where $T_{\rm vir} \gg B_{X}/10$). Additionally, according to our conservative assumption of equilibration, the  timescale between the dark proton and dark electron scales as $t_{\rm eq} \propto m^{7/2}_{X}$ (see Eq. \ref{eq:tequil}) 
This combined effect reduces the fraction of dark atoms that can equilibrate and cool. Hence we choose the upper bound on $m_{X} \leq 10 m_{p}$.

Combining with the bounds on the parameter space already discussed in  Section \ref{sec:DA} our approximate parameter range of interest is
\begin{itemize}
    \item $m_{X} \in [10^{-1}m_{p}, 10m_{p} ]$
    \item $m_{c} \in [10^{-6} ~{\GeV}, 0.1 m_{X}]$ 
    \item $\alpha_{X} \in [10^{-4}, 1]$
\end{itemize}

\subsection{Galaxy Morphology}
\label{sec:morph}

When the gas cools, it collapses from the halo and forms a galactic disk due to its non-zero angular momentum \cite{kashlinsky1983formation}. The formation of rotating disks at high redshifts is an active area of research. It is thought that the frequent rate of major mergers at high redshifts continually disrupts the gas, leading to large turbulent velocities and hence more spheroidal configurations \cite{2011ApJ...730....4B}. If the galaxy is more turbulent due to frequent mergers, then angular momentum loss may be even more efficient than in a rotating disk, as turbulent velocities may readily drive matter to the center.  However, some JWST observations of high redshift galaxies ($z\sim 10$) find evidence for galactic disks since the rotation speed of the gas is measured to be larger than turbulent velocity dispersions, for example the GN-z11 observation we consider in this work has $V_{\rm rot}/\sigma_{\rm turb} \simeq 3$ \cite{2024ApJ...976..142X}.  Here
we conservatively assume a disk in the central region $(\lesssim  {\rm kpc})$ survives frequent major mergers at high redshifts with surface density \cite{Fan:2013yva} 
\begin{align}
\label{eq:Sigma}
\Sigma^{(i)} = \frac{M_{\rm d}^{(i)}}{2 \pi R^{2}_{d}} e^{-R/R_{d}}  \qquad i  = \text{SM or DDM}\, ,
\end{align}
for the SM baryonic and DDM components.

Assuming a cold rotating disk, $M_{D}^{(\rm SM)}$ ($M_{D}^{(\rm DDM)}$) is the mass of the (dark) galactic disk which we take to be all of the cooled baryons (DDM). For the SM,  $M_{\rm d}^{(\rm SM)} \sim \epsilon_{\rm SM} M_{\rm halo}$ since cooling is efficient \footnote{This will not necessarily be the case for dark atoms where cooling can be less efficient.}. Here, $R_{d}$ is the characteristic disk radius, given by \cite{Ghalsasi:2017jna}
\begin{align}
    \label{eq:Rd}
    R_{d} = \frac{\lambda}{\sqrt{2}} r_{\rm vir} (M_{\rm halo},z) \, ,
\end{align}
where $r_{\rm vir}$ is the virial radius described in Eq.\,\eqref{eq:rvir} and $\lambda$ is the dimensionless halo angular momentum. $\lambda$ has a lognormal distribution with mean value of $\lambda = 0.039$ which we adopt \cite{Cole:2000ex}.
The disk profile of Eqns.\,\eqref{eq:Sigma} and \eqref{eq:Rd} enter in the calculation of angular momentum loss of SM and DDM gas needed to feed the BH as described in the following section.

\section{Feeding the Black Hole}
\label{sec:foodNew}
In order to be absorbed by the central BH, gas in the galaxy needs  to not  be confined into strongly gravitationally bound objects such as stars and must furthermore lose angular momentum \cite{2010MNRAS.407.1529H}. To find out how much ``food'' is supplied to the BH, we need to know the amount of free gas and the mechanisms for how it can lose angular momentum and energy.  In Sec.\,\ref{subsec:food}, we first discuss fragmentation in order to establish the fraction of gas we expect. In Sec.\,\ref{subsec:angularMomentum}, we discuss angular momentum loss which relies on the fragmentation of the disk, and finally in Sec.\,\ref{sec:ddmstars}, DDM stars and seed formation from the fragmented gas.

\subsection{Sources of Food}
\label{subsec:food}

The condition for gravitational collapse of gas in the galaxy is determined by the angular velocity of the galaxy, the gas speed, and the gas surface density. Quantitatively, this physics is captured by the dispersion relation of gas density modes in the disk \cite{1964ApJ...139.1217T, 1960AnAp...23..979S,2010MNRAS.407.1223R,Elmegreen:2011sw}

\begin{align}
    \label{eq:gasDispersionRelation}
    \omega^2 = \kappa^2 - \frac{2 \pi G \Sigma k}{1 + kh} + k^2 v^2 \qquad v^2 =  c_s^2 + \sigma_{\rm turb}^2 \,,
\end{align}
where $k$ is the wavenumber of the mode. Gas is unstable to collapse when $\omega^2 < 0$. In Eq.\,\eqref{eq:gasDispersionRelation}, $\kappa=\sqrt{2 \frac{\Omega_{\rm rot}}{R}\frac{d}{dR}(R^2\Omega_{\rm rot})} = \sqrt{2}\Omega_{\rm rot}$ $(\Omega_{\rm rot})$ is the epicycle frequency of the galaxy with a constant (Keplerian) circular velocity profile $V_{\rm rot} = \Omega_{\rm rot} R$, $h$ the typical scale height of the gas, $\Sigma$ the surface density, and $v$ the effective speed of the gas. The gas speed comprises a thermal component, $c_{s}^2 \simeq 3T/m_X \, (3T/m_p)$ -- the squared sound speed of the DDM (SM) gas -- and a turbulent component, $\sigma^2_{\rm turb}$. 

As discussed in Sec.\,\ref{sec:morph}, high redshift galaxies are believed to contain turbulent gas due to frequent major mergers and/or feedback which disrupts the galactic disk. 
If turbulence is comparable to or more important than rotational motion ($\sigma_{\rm turb} \gtrsim V_{\rm rot}$), the morphology of the cooled gas is more of a puffy disk or a spheroid. However some early JWST observations suggest that at $z\sim 10$, $\sigma_{\rm turb} \lesssim V_{\rm rot}$. Eq.\,\eqref{eq:gasDispersionRelation} indicates that in the regime when rotation motion is moderately subdominant, the gas fragments and collapses if 
\begin{align}
    \label{eq:JeansCriterion}
    \omega^2 \approx -4\pi G \rho + k^2 v^2 < 0 
    \quad \rightarrow  \frac{2\pi}{k}  > \sqrt{\frac{\pi v^2}{G \rho}} \equiv \lambda_J \quad \text{(Jeans Instability Criterion)} \, .
\end{align}

Under the assumption that turbulence dominates, we neglect rotational motion $(\kappa \rightarrow 0)$, in going from Eq.\,\eqref{eq:gasDispersionRelation} to Eq.\,\eqref{eq:JeansCriterion}, define the gas density $\rho \equiv \Sigma/2h$, and consider perturbations on distance scales $kh \gtrsim 1$.
\footnote{The first and third terms of Eq.\,\eqref{eq:gasDispersionRelation} indicate that neglecting rotational motion is equivalent to considering scales $kR \gg V_{\rm rot}/v$. Since for a turbulent galaxy, $h \sim R$ and $V_{\rm rot}/v  < 1$, the assumption of considering perturbations on scales $kh \gtrsim1$  automatically implies rotational motion can be neglected.}
Eq.\,\eqref{eq:JeansCriterion} is the standard Jeans instability criterion, where modes $k < 2\pi/\lambda_J$ will fragment and gravitationally collapse. Since the size of the turbulent galactic cloud is $R \sim v \times (G \rho)^{-1/2} \approx \lambda_J$ the system is unstable at the scale of the galaxy.

On the other hand, if rotational motion dominates over turbulence and a galactic disk exists, then differential rotation of the disk hinders Jeans collapse of the cooled gas if the size of the perturbation (and corresponding mass) is above a critical length scale known as the Toomre scale \cite{1964ApJ...139.1217T, 1960AnAp...23..979S}, which can be derived from Eq.\,\eqref{eq:gasDispersionRelation}. In this rotational dominated regime, the gas fragments and collapses if
\begin{align}
    \label{eq:ToomreCriterion}
    \omega^2 \approx \kappa^2 - 2 \pi G \Sigma k + k^2 v^2 < 0
    \quad \rightarrow  Q \equiv \frac{\kappa v}{\pi G \Sigma} < 1 \quad \text{(Toomre Instability Criterion)} \, .
\end{align}
In going from Eq.\,\eqref{eq:gasDispersionRelation} to Eq.\,\eqref{eq:ToomreCriterion}, we assume perturbations are on distance scales $kh \lesssim 1$ -- the standard thin disk limit. Taking the disk to be composed of an $\epsilon = \epsilon_{\rm DDM} \, (\epsilon_{\rm gal, SM})$ fraction of dissipative dark matter (baryons) that have cooled from the halo in a disk of surface density given in Eq.\,\eqref{eq:Sigma}, and using Eq.\,\eqref{eq:Tvir} to express the halo mass in terms of its virial temperature, $Q$ can be written as  \cite{Oh:2001ex}
\begin{align}
    \label{eq:QToomreGalacticDisk}
    Q \approx 3\left(\frac{\lambda}{0.05}\right)\left(\frac{\epsilon}{0.05}\right)^{-1}\left(\frac{T_{\rm eff, gas}}{T_{\rm vir}}\right)^{1/2} \, .
\end{align}
Above, we have evaluated $Q$ at the disk radius, Eq.\,\eqref{eq:Rd} (i.e. on galactic scales), and defined the effective gas temperature at that of a gas with sound speed $c_s^2 \rightarrow c_s^2 + \sigma_{\rm turb}^2$.
\footnote{
 Eq.\,\eqref{eq:QToomreGalacticDisk} may slightly \textit{underestimate} the criterion for instability of each individual disk component because the components themselves are gravitationally coupled which can facilitate collapse \cite{1984ApJ...276..114J,2001MNRAS.323..445R}.
}
Typical halo spin parameters are $\lambda \approx 0.039$ \cite{Cole:2000ex} and SM baryonic disk mass fractions are $\epsilon_{\rm gal, SM}\approx 0.1$ as described earlier. Throughout this work, we will take $\epsilon_{\rm DDM} = 0.05$, fully consistent with the bounds on the DDM mass fraction as discussed in Sec.\,\ref{sec:DA}.  

With these spin parameters and disk mass fractions, Eq.\,\eqref{eq:QToomreGalacticDisk} indicates that once the gas in the halo cools below $T_{\rm vir}$ -- a necessary condition for collapsing into a disk in the first place -- the disk becomes Toomre unstable ($Q \lesssim 1$) as $T_{\rm vir}$ rises with continued halo growth. At the high redshift halos we consider here where cooling is efficient, the gas in the disk then fragments \textit{independently of microphysical parameters} such as $\alpha_X, m_c$, and $m_X$. 

Therefore, gas that cools below the virial temperature fragments into gravitationally bound clumps in both turbulent (spheroidal) and rotationally supported (disk) galaxies. These clumps gravitationally collapse and form stars (baryonic or DDM) or BHs.
\footnote{For SM baryons, these clumps can cool to sufficiently low temperature for molecules to form. For the SM, these would be the familiar giant molecular clouds of the interstellar medium.} 
However, not all of the gas remains locked up in stars; SM baryonic stars produce strong feedback in the form of radiation pressure and supernovae that prevent much of the gas in the clump from forming stars and expels a significant fraction ($\sim 95\%$) back into the diffuse interstellar medium \cite{Murray:2009yz,1997ApJ...476..166W,2009ApJS..181..321E}. For DDM, we assume there is little or no feedback, since  our model assumes there  is no nuclear physics. Nonetheless, not all of the DDM in clumps remains locked in DDM stars: First, simulations indicate that roughly $5\%$ of the DDM gas is not in any clump \cite{Roy:2023zar}. Second, not all gas within a clump ends up in stars. Feedback free simulations of collapsing molecular clouds indicate that  $\sim 75\%$ of gas in a clump ends up in stars  -- significantly higher than SM baryonic clumps with realistic astrophysical feedback \cite{2023MNRAS.521.5160M}. That star formation is not perfectly efficient even with zero feedback is likely due to the velocity turbulence in the gas cloud  \cite{2022MNRAS.517.1313M}, which can form during the formation of the clump or during its chaotic filamentary collapse \cite{2020SSRv..216...64K}.

Thus, conservatively, we assume roughly $5\% + 95\% \times 25\% =30\%$ of DDM is in diffuse gas. In principle, radiation feedback from DDM stars can also lead to a more significant DDM gas fraction. Our results are not highly sensitive to this fraction.
\subsection{Loss of Angular Momentum}
\label{subsec:angularMomentum}
\subsubsection{Clump Migration}
The gravitationally bound clumps of gas can lose angular momentum via dynamical friction \cite{1943ApJ....97..255C,binney2011galactic} and migrate toward the  galactic center in a time
\begin{align}
    \label{eq:tdf}
    t_{\rm DF} \simeq 10^{-3} \frac{M_{\rm halo}}{M_{\rm clump}} \left(\frac{\log(\Lambda)}{10}\right)^{-1} t_{\rm dyn} \, ,
\end{align}
where $\log(\Lambda)$ is the Coulomb logarithm, i.e. the logarithm of the ratio of the maximum and minimum impact parameters, set approximately by the ratio of the size of the galaxy to the scale with which scattering becomes hard, and $t_{\rm dyn}$ is the dynamical time (Eq.\,\eqref{eq:tdyn}) of the galaxy.

Eq.\,\eqref{eq:tdf} indicates that clumps do not migrate on dynamical timescales unless they are heavier than $\sim 10^{-3} M_{\rm halo}$. Even if the clumps \textit{are} sufficiently massive to migrate rapidly towards the galactic center by dynamical friction, there is no guarantee that the clumps will feed the central BH \cite{2010MNRAS.407.1529H}. This is because within a few dynamical timescales, what remains of the clump is mostly stars, since gas was depleted by feedback in the case of SM baryonic clumps or efficient conversion into DDM stars in the case of DDM clumps. Thus, the effect of dynamical friction is to migrate stars to the galactic center, not gas (except for the fraction that remains uncollapsed in clumps) \cite{2010MNRAS.407.1529H}. 

 However, even though the clumps themselves do not provide the bulk of the gas available to the central black hole, clump formation does provide an essential component of the pathway by which gas can migrate.  When DDM forms a disk, the clumps contribute to the non-axisymmetric potential in the disk and hence help source the gravitational torques that are essential to further migration of gas into the central region onto the BH, as we now discuss.

\subsubsection{Gas Migration}

The gas (SM and DDM) not locked up in stars can lose angular momentum and migrate towards the galactic center by non-axisymmetric perturbations of the gravitational potential in the galaxy, which generate torques on the gas, and hence orbit crossings, collisions, shocks, and inflows  \cite{2011MNRAS.415.1027H}. Such perturbations are sourced by the clumps and stars, bars, and merging galaxies \cite{1989Natur.340..687H,2011MNRAS.415.1027H}, which are interconnected and generate disturbances in the potential from kiloparsec to sub-parsec scales \cite{2010MNRAS.407.1529H, 2011MNRAS.415.1027H}. Parametrically, the rate of gas inflow that can feed the BH from such torques scales as  \cite{2011MNRAS.415.1027H}
\begin{align}
    \label{eq:angularMomentumApprox}
    \frac{d}{dt}M_{\rm food} \sim \frac{|a| M_{\rm gas}}{t_{\rm dyn}} \, ,
\end{align}
where $|a|$ parameterizes the strength of the non-axisymmetric gravitational potential, $t_{\rm dyn}$ is the dynamical time of the galaxy, and $M_{\rm gas}$ the gas mass.

Eq.\,\eqref{eq:angularMomentumApprox} was calibrated from a series of hydrodynamical simulations that found gas can flow at a rate of $1- 10 ~M_{\odot} {\rm yr^{-1}}$ from the outskirts of the galaxy down to sub-parsec scales to become part of the BH accretion disk \cite{2010MNRAS.407.1529H}. The rate of gas inflow towards the center of the galaxy that can feed the BH accretion disk is approximated by \cite{2011MNRAS.415.1027H} 
\begin{align}
    \label{eq:Mfooddot}
    \frac{\dot{M}_{\rm food}}{M_{\odot} {\rm yr^{-1}}} & \approx 5 f^{ \scalebox{1.01}{$\frac{7}{6}$}}_{d}\left(1+ 1.71 f^{ \scalebox{1.01}{-$\frac{4}{3}$}}_{d}\right)^{-1} \left(\frac{M_{\rm BH}}{10^{8} M_{\odot}}\right)^{ \scalebox{1.01}{$\frac{1}{6}$}}\left(\frac{M_{d}(R_0)}{10^{9} M_{\odot}}\right) \left(\frac{R_{0}}{100 {\rm pc}}\right)^{ \scalebox{1.01}{-$\frac{3}{2}$}} \left(1 + \frac{f_{0}}{f_{\rm gas}}\right)^{-1} 
    \\
    \label{eq:MfooddotApprox}
    &\approx 
    \underbrace{4 f_{d} \left(\frac{M_{\rm BH}}{M_d(R_0)}\right)^{ \scalebox{1.01}{$\frac{1}{6}$}}}_{|a|}
    \,
    \underbrace{\left(\frac{f_{\rm gas}M_{d}(R_0)}{10^{9} M_{\odot}}\right)}_{M_{\rm gas}} 
    \,
    \underbrace{\left(\frac{R_{0}}{100 \, {\rm pc}}\right)^{ \scalebox{1.01}{-$\frac{3}{2}$}} \left(\frac{M_{d}(R_0)/f_d}{10^{9} M_{\odot}}\right)^{\scalebox{1.01}{$\frac{1}{2}$}}}_{\sqrt{G}/t_{\rm dyn}} \, .
\end{align}
Above, $f_{d} = M_d(R_0)/M_{\rm enc}(R_0)$ is the ratio  of $M_{d}(R_0)$, the stellar and gas mass in the disk, to the total enclosed mass (including the dark contribution) $M_{\rm enc}(R_0)$, at a fiducial and approximately arbitrary radius $R_0$, $f_{\rm gas}$ is the gas mass fraction at $R_0$, and $f_{0} \approx  0.31 f^{2}_{d}(M_{d}(R_{0})/10^{9} M_{\odot})^{-1/3}$. Eq.\,\eqref{eq:MfooddotApprox} shows $\dot{M}_{\rm food}$ in the limit when $f_d \lesssim 1$, and $f_{\rm gas} \ll f_0$, indicating that when the gas is not supply-limited, $\dot{M}_{\rm food} \propto M_{\rm gas}/t_{\rm dyn}$, consistent with Eq.\,\eqref{eq:angularMomentumApprox}. While Eq.\,\eqref{eq:Mfooddot} was strictly derived in a galactic disk environment, which we will assume any cool DDM resides in, it should also parametrically hold in  more turbulent, puffy galaxies at high redshift when using the more fundamental $M_{\rm gas}$ instead of $f_{\rm gas} M_d$. Moreover, the strength of the non-axisymmetric perturbation, $|a|$, may be significantly higher than in a disk due to the frequent mergers that source shocked gas and sub-structure \cite{2014A&A...569A..37M}. Finally, we note that the normalization of Eq.\,\eqref{eq:Mfooddot} can vary by a factor of a few over time or across galaxies \cite{2011MNRAS.415.1027H}.

The maximum mass the BH can have at any time $t$ is the total mass that flows to it  
\begin{align}
    \label{eq:Msupplied}
    M_{\rm supplied}(t) = \int_0^t \frac{dM_{\rm food}(t')}{dt'} dt' \,.
\end{align}
The blue contour of Fig.\,\ref{fig:Mpevol} shows a sample time evolution of the total supplied SM baryonic food served to the BH, $M_{\rm supplied}^{(\rm SM)}$, numerically determined by integrating Eq.\,\eqref{eq:Mfooddot} with a disk gas fraction $f_{\rm gas} = 0.5$ and $R_0$ evaluated at the disk radius $R_d$ (see Eq.\,\eqref{eq:Rd}). The SM baryonic gas mass in the disk, $f_{\rm gas} M_d^{(\rm SM)}$, is determined at any time $t$ by finding the fraction of cooled baryons, $1-\exp{(-t/t_{\rm cool}})$, (see Eq.\,\eqref{eq:coolcond}) from a halo that evolves on a typical merger tree sequence, fixed by having a mass $M_h  = 10^{11} \, M_{\odot}$ at $z = 8.7$, representing the expected halo mass that the SMBH (CEERS\_1019) resides in at $z = 8.7$ \cite{2023ApJ...953L..29L}. 

The left panel of Fig.\,\ref{fig:DAgalaxy} shows the same disk and supplied mass evolution as Fig.\,\ref{fig:Mpevol}, but for DDM  with $(m_c, \alpha_X,m_X) = (10 m_e, \alpha_{\rm SM}, m_p)$ and $(0.1 m_e, \alpha_{\rm SM}, m_p)$, as indicated by the dashed and dotted lines, respectively. The DDM with $m_c = 0.1m_e$ collapses from the halo into a disk earlier than the $m_c = m_e$ or $10m_e$ gas because of smaller binding energy and more efficient cooling for smaller $m_c$. Cooling is also more rapid the larger $\alpha_X$ is, as can be seen in the right panel of Fig. \ref{fig:DAgalaxy} which shows isocontours of the dark component of galaxy mass (magenta) and $M_{\rm supplied,DDM}$ (blue). As can be seen, the supplied DDM food is proportional to the mass of the DDM component of the galactic disk.

In the above plots and for the rest of this paper, when calculating the component of $\dot{M}_{\rm food}$ from baryons or from DDM, we conservatively assume the perturbing potential, $|a|$, and the enclosed mass, $M_{\rm enc}(R_0)=M_d(R_0)/f_d$, are sourced only by that component.

\section{Black Hole Seed Formation}
\label{sec:ddmstars}
The first stars in the universe (Pop III stars) experience core collapse and form BHs. Similarly, dark baryons can form stars, which we refer to as DDM stars, which can collapse to form BHs as well. We collectively refer to the DDM stars and the black holes they can form as dark compact objects (DCOs). In both scenarios, these BHs can form the seeds for SMBHs.  As a reminder to the reader, we assume that there are no dark nuclear processes powering the DDM stars.

The formation and evolution of first stars is a complicated process (see \cite{Bromm:2003vv,Bromm:2013iya,Klessen:2023qmc} for reviews) and has been studied semi-analytically \cite{Tegmark:1996yt,Tan:2003bs,McKee:2007yx,Gurian:2026xnj} as well as through hydrodynamical simulations ~\cite{Bromm:2001bi,Abel:2001pr,Yoshida:2008gn,Greif:2011it,Hosokawa:2011qa,Hirano:2013lba,Susa:2014moa,Hirano:2015wxa,2016MNRAS.462.1307S}. The standard story for formation of Pop III stars is now fairly well understood, and we construct an analogous story for the evolution of DDM stars. Nevertheless, the complicated astrophysics involved at multiple scales gives rise to large uncertainties in the mass function of the Pop III stars. Generalizing to DDM stars introduces even more uncertainties. The mass and evolution of DDM stars will be shown in further detail in \cite{future-mass-function}; here we outline the relevant physics and find the seed masses of the BHs formed from collapse of DDM stars. 

\subsection{Protostar Formation}
As discussed in Section \ref{sec:foodNew}, in order for DDM stars to form, gravity must overcome thermal and rotational support in the dark gas i.e. if the Toomre criterion (see Eq.\,\ref{eq:ToomreCriterion}) is satisfied, which automatically occurs once all of the gas can cool efficiently \footnote{Cooling is efficient at the higher redshifts we consider here due to the correspondingly higher number densities. At lower redshifts, lower densities mean only a fraction of all DDM in a halo can cool, hence Toomre criterion in Eq. \ref{eq:QToomreGalacticDisk} may not be automatically satisfied in all of the parameter space.}, making $T_{\rm gas} \ll T_{\rm vir}$ so that Eq.\,\eqref{eq:QToomreGalacticDisk} is satisfied.   The subsequent collapse of gas and eventual formation of stars is controlled by the free-fall time, $t_{\rm dyn}$, sound crossing time, $t_{\rm sound}$, and cooling time, $t_{\rm cool}$, of the gas \cite{silk1977fragmentation,Bromm:2001bi}. 
Runaway gas collapse begins when  $t_{\rm dyn} = \sqrt{3\pi/32 G m_X n_X}$ is shorter than $t_{\rm sound} = R/c_{s}$, the response time of the gas to pressure waves over some distance scale $R$. The size $R$ (or cloud mass $M_{\rm cloud}$) above which this occurs
-- i.e. where gravity overcomes internal pressure -- 
is the Jeans scale (mass) \cite{jeans1929astronomy,bonnar1956boyle}
\begin{align}
    \label{eq:RJ}
    R_{J} \simeq t_{\rm dyn}c_s = \frac{1}{2}\left(\frac{15 T_{\rm gas}}{4 \pi G m^{2}_{X} n_{X}}\right)^{1/2}
    \rightarrow
    \quad M_{J} = \frac{4\pi}{3} m_{X} n_{X} R^{3}_{J} \propto  \frac{T_{\rm gas}^{3/2}}{n_X^{1/2}}\, .
\end{align}
The clumps that form from the initial fragments of the Toomre unstable galactic disk are comparable to $M_J$ (see Sec.\,\ref{subsec:food}), and consequently, will gravitationally collapse soon after they form \cite{Krumholz:2005mt,Murray:2009yz} 
\footnote{If the Toomre mass $M_T \approx M_{\rm gas} =\epsilon M_{\rm halo}$, then there is roughly one clump -- the galaxy itself. This occurs when the gas cannot cool much below  $T_{\rm vir}$ \cite{Bromm:2002hb}.}. Their average initial density is \cite{Krumholz:2005mt}
\begin{align}
    n_{\rm  cloud,0} \approx \frac{\Omega^2_{\rm rot}}{\pi Q^2 G m_X} \approx 700 \, {\rm cm^{-3}} \left(\frac{m_p}{m_X}\right) \left(\frac{H(z)}{H|_{z=10}}\right)^2 \left(\frac{1}{Q}\right)^2  \,
\end{align}
where $\Omega_{\rm rot} = V_c/R_d \simeq 10 H(z)  \sqrt{2}/\lambda$ \cite{Mo:1997vb} is the angular velocity of the disk with circular velocity $V_c$ and radius $R_d$. At a given redshift, $z$, $\omega$ is proportional to Hubble, $H(z)$ because the dynamical time of the galaxy is proportional to the age of the universe. 
With $T_{\rm gas}$ initially set by atomic cooling, and number density set by $n_{\rm cloud,0}$, the starting clump mass is
\begin{align}
    \label{eq:MJatomic}
    M_{J,{\rm atomic}} \approx 10^{6}{M_\odot} \left(
        \frac{T_{\rm gas}}{\frac{1}{20}\alpha_X^2 m_c}
    \right)^{3/2}
    \left(\frac{\alpha_X}{\alpha_{\rm SM}}\right)^3
    \left(\frac{m_c}{m_e}\right)^{3/2}
    \left(\frac{m_X}{m_p}\right)^{-3/2}
    \left(\frac{H|_{z=10}}{H(z)}\right) Q \,.
\end{align}
The subsequent evolution of the gas -- and its potential sub-fragmentation -- depends on how the gas temperature and density evolve: if $T_{\rm gas}$ falls faster than $n_X^{1/3}$ (which it does when molecular cooling is efficient), then $M_J$ decreases and the cloud can continue to fragment into smaller clumps of order the reduced $M_J$ if inhomogeneities exist \cite{10.1093/mnras/176.3.483,Guszejnov:2018hdj}
\footnote{Simulations suggest only clouds with large initial Mach numbers lead to the turbulence necessary to source fragmentation \cite{Guszejnov:2018hdj}. Only after experiencing a rapid cooling period, such as from $T_{\rm vir} \rightarrow T_B$ or from $T_{\rm vir} \rightarrow T_{\rm rot}$ is this criterion satisfied.}. 

The coldest temperature the cloud reaches controls the mass of the final cloud fragment and hence the maximum possible DDM star mass. The lowest possible temperature is set by either the atomic or molecular transition temperature:
\begin{align}
\label{eq:cloudTemperature}
T_{\rm min, cloud} =
\begin{dcases}
    T_{B} \simeq \frac{E_B}{10} = \frac{1}{20}\alpha_X^2 m_c \simeq  10^4 {\, \rm K} \left(\frac{\alpha_X}{\alpha_{\rm SM}}\right)^2 \left(\frac{m_c}{m_e}\right) \quad \hfill \text{(Atomic cooling)}
    \\
    T_{\rm rot} \simeq \frac{E_{\rm rot}}{3} = \frac{\alpha_X^2 m_c^2}{m_X} \simeq 300 {\, \rm K} \left(\frac{\alpha_X}{\alpha_{\rm SM}}\right)^2 \left(\frac{m_c}{m_e}\right)^2 \left(\frac{m_p}{m_X}\right) \quad \hfill \text{(Molecular cooling)}
\end{dcases}
\end{align}

If the DDM gas is purely atomic, then the gas can cool to $T_{\rm cloud}  = T_B \approx   \alpha_X^2 m_c/20$, the temperature where atomic transitions become kinematically forbidden. However, if the DDM gas contains even a small fraction $f_{\rm X_2}$ of dark diatomic hydrogen molecules, $X_2$, then cooling can potentially be efficient until $T_{\rm cloud} = T_{\rm rot} \approx  \alpha_X^2 m_c^2/m_X$, the temperature where molecular rotational transitions become kinematically forbidden. When this occurs, the cooling of the cloud from $T_B \rightarrow T_{\rm rot}$  would significantly reduce $M_J$, and allow the gas to fragment into multiple smaller DDM star-forming clouds. 

$X_2$ molecules can be be stably produced if there exist free dark electrons $c^-$ that act as catalysts for the chemical reactions that build up $X_2$ and if the DDM gas is not exposed to any strong sources of disassociating radiation. We assume that before gravitationally collapsing into a halo, the DDM is cold and fully atomic, with any residual free $c^{-}$ after dark recombination to be negligibly small. Therefore, the main reaction channel for $X_2$ formation remains inactive during the DDM cosmic dark ages, and we assume no $X_2$ forms during this time. 

After collapsing into a halo, however, the DDM gas becomes partially ionized if the halo virial temperature, $T_{\rm vir}$, is greater than $T_B$, after which $X_2$ can form through the following reactions: (1) Recombination, $X^+ + c^- \rightarrow  X + \gamma_D$, (2) Radiative Attachment, $X + c^- \rightarrow X^- + \gamma_D$, and (3) Radiative Association, $X^- + X \rightarrow X_2 + c^-$  \cite{mcdowell1961formation,Bromm:2001bi}. The bottlenecks of the reaction chain are the radiative attachment rate that form the $X^-$ anions (a dark proton with two bound dark electrons) and the recombination rate which reduces  $c^-$. This results in a dark molecular fraction $f_{\rm X_2} = n_{X_2}/(n_X + n_{c-} + 2 n_{X_2})\sim 10^{-3}$ independent of DDM parameters \cite{future-mass-function}, and the same $\sim10^{-3}$ fraction of $H_2$ molecules built-up from analogous reactions in the SM sector ~\cite{Bromm:2000nn, Bromm:2001bi, Tegmark:1996yt, Oh:2001ex}. Note that the condition for formation of $X_2$, $T_{\rm vir} \gtrsim {T_B}$, is one of the same requirements for DDM gas to atomically cool from the halo into the disk as discussed in Sec.\,\ref{sec:galaxy}.

The small, non-zero value of $f_{X_2}$ allows, though does not guarantee, the cloud in the disk to cool to $T_{\rm rot}$. In particular, molecular cooling is efficient only for large $\alpha_X$ and $m_c$ when the molecular quadrupole transition time is short compared to the free-fall time of the cloud. 
We describe the expected DDM parameter space where cooling to $T_{\rm rot}$ is likely in \cite{future-mass-function}, which is shown by the dotted line in Fig.\,\ref{fig:illustrationplot}. This line represents where the cooling time from $X_2$ rotational transitions, $t_{\rm cool}^{(X_2)}(n_{\rm crit},T_{\rm rot})$ equals the free fall time of the cloud  $t_{\rm dyn}(n_{\rm crit})$, where $n_{\rm crit}$ is the density for which the ratio of $t_{\rm cool}^{(X_2)}/t_{\rm dyn}$ is smallest and hence cooling is most efficient. This critical density occurs when the gas is dense enough that the collisional excitation rate is faster than the de-excitation rate. Above this critical ``loitering density'',

\begin{align} 
    \label{eq:loiteringDensity}
    n_{\rm crit} \approx \frac{\Gamma_{\rm quad}}{\langle \sigma v \rangle_{X,X_2 \, \rm col}} \approx 10^4 \, {\rm cm^{-3}} \left(\frac{\alpha_X}{\alpha_{\rm SM}}\right)^8 \left(\frac{m_c}{m_e}\right)^7 \left(\frac{m_p}{m_X} \right)^4 \left(\frac{T_{\rm rot}}{T} \right)^{1/2} \,,
\end{align}
 molecules reach local thermal equilibrium and $t_{\rm cool}^{(X_{2})}$ stops decreasing with increasing density \cite{Bromm:2001bi}, which is why $t_{\rm cool}^{(X_2)}/t_{\rm dyn}$ begins to increase for $n_X > n_{\rm crit}$. 
Here, $\Gamma_{\rm quad} \sim 10^4 \alpha_X^7 m_c^6/m_X^5$ is the quadrupole radiative decay rate of $X_2$ \cite{Ghalsasi:2017jna}, and $\langle \sigma v \rangle_{X,X_2 \, \rm col} \approx  \pi(\alpha_X m_c)^{-2} \sqrt{T/m_X}$ is the $X-X_2$ thermally averaged collision rate. 

Then using Eqns. \ref{eq:MJatomic},\,\ref{eq:cloudTemperature}, and \ref{eq:loiteringDensity}, the Jeans mass of the final cloud fragment is
\begin{align}
     \label{eq:maxDDMStar}
    M_{*\,\rm cloud} \approx 
    \begin{dcases}
        500 M_{\odot} \left(\frac{\alpha_{\rm SM}}{\alpha_X}\right) \left(\frac{m_e}{m_c}\right)^{\scalebox{1.01}{$\frac{1}{2}$}}  \left(\frac{m_p}{m_X}\right)^{\scalebox{1.01}{$\frac{3}{2}$}}
        \left(\frac{n_{\rm crit}}{\text{Max}\{n_{\rm crit},n_{\rm cloud,0}\}}\right)^{\scalebox{1.01}{$\frac{1}{2}$}} & \quad T_{\rm min,cloud} = T_{\rm rot}
        \\
        10^6 M_{\odot} \left(\frac{\alpha_X}{\alpha_{\rm SM}}\right)^{3}  \left(\frac{m_c}{m_e}\right)^{\scalebox{1.01}{$\frac{3}{2}$}} \left(\frac{m_p}{m_X}\right)^{\scalebox{1.01}{$\frac{3}{2}$}}\left(\frac{H(z=10)}{H(z)}\right) & \quad  T_{\rm min,cloud} = T_B \, ,
    \end{dcases}
\end{align}
corresponding to efficient and inefficient molecular cooling, respectively. Eq.\,\eqref{eq:maxDDMStar} sets the mass of the DDM star-forming cloud and thus the maximum mass of the DDM star. If $n_{\rm crit} < n_{\rm cloud,0}$, then the cloud starts off already denser than the loitering density and molecular cooling is reduced, and the molecular Jeans mass is reduced by a factor of $(n_{\rm crit}/\text{Max}\{n_{\rm crit},n_{\rm cloud,0})\}^{1/2}$, as indicated in the top line of Eq.\,\eqref{eq:maxDDMStar}.

For the remainder of this work, we consider the two limiting scenarios for the final cloud mass: one where molecular cooling  is inefficient, and $T_{\rm cloud}$ remains at the atomically cooled  $T_{B}$, and one where molecular cooling is efficient and $T_{\rm cloud}$ cools to $T_{\rm rot}$.
\begin{figure}
    \centering
    \includegraphics[width=1.0\linewidth]{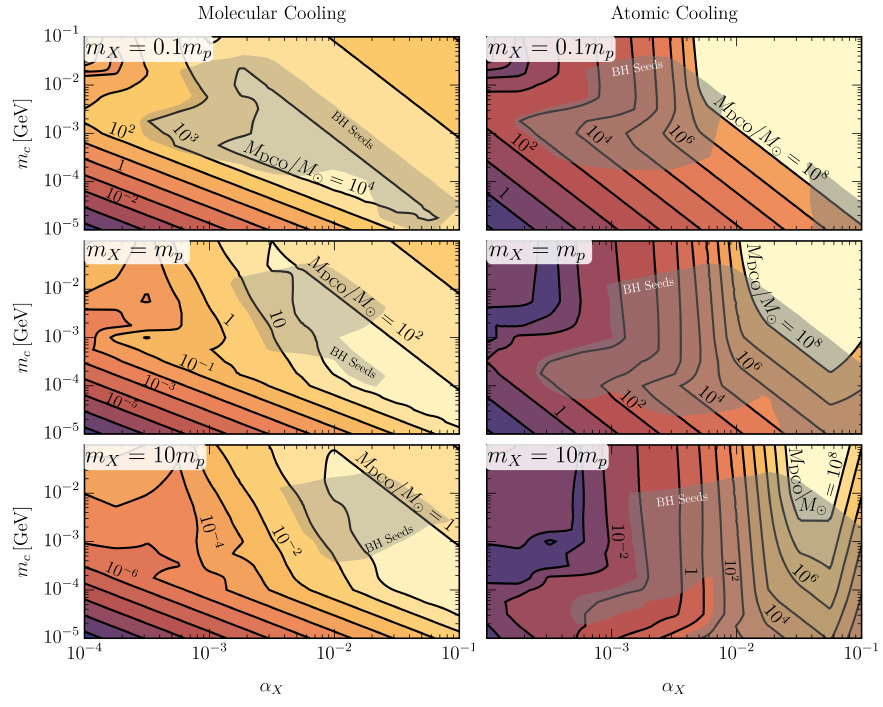}
    \caption{\textbf{Left:} Isocontours of the final mass of the dark compact object (DCO) at $z = 8.7$, assuming molecular cooling can cool the gas efficiently for $m_{X} = [0.1 m_{p}, m_{p}, 10 m_{p}]$. The shaded region outlines the region of parameter space where a dark BH seed can form by $z = 8.7$. \textbf{Right:} Same as left, except molecular cooling is assumed to be inefficient and the DDM stars are assumed to have formed in atomically cooled halos.}
    \label{fig:DCOMasses}
\end{figure}

\subsection{Stellar Evolution and Black Hole Formation}
The core of this final cloud fragment collapses slightly faster than its outer, less dense envelope. Since the core size --  which is of order $R_J$ and which depends on whether the cloud is atomic or molecularly-cooled -- and the free-fall time decrease with increasing density, the core collapses, leaving behind a roughly isothermal $1/r^2$ density profile whose total mass is $M_{* \, \rm cloud}$ \cite{Abel:2001pr,ripamonti2002radiation,2004ApJ...603..383T,Gurian:2024ivh}.

The core does not collapse to a point. Eventually, it turns into a DDM protostar once cooling transitions from volumetric to surface emission when the mean free path of photons becomes smaller than the size of the core. The resulting mass where this transition occurs is extremely insensitive to the state of the gas,  with \cite{10.1093/mnras/176.3.483}
\begin{align}
    \label{eq:Mproto}
    M_{*,i} \simeq 10^{-2} M_{c} \left(\frac{\alpha_{X}}{\alpha_{\rm SM}}\right)^{1/2} \left(\frac{m_{c}}{m_{e}}\right)^{1/4} \left(\frac{m_{p}}{m_{X}}\right)^{1/4} \left(\frac{T}{E_{B}}\right)^{1/4} ,
\end{align}
where $M_{c} = 5.6 M_{\odot} \left(\frac{m_p}{m_{X}}\right)^{2}$ is the Chandrasekhar mass and $E_{B}$ is the atomic binding energy.

The light protostellar seed, Eq.\,\eqref{eq:Mproto} continues to accrete from the cloud surrounding it, causing it to grow significantly. As gas in the cloud falls onto the protostellar star, it forms an accretion disk around the protostellar core \cite{Tan:2003bs,McKee:2007yx,Hosokawa:2011qa}, since the gas possesses non-zero angular momentum. Up to order one factors, the accretion rate of gas onto the star and disk system is the cloud mass over the free-fall time, which scales with the cloud temperature as \cite{2004ApJ...603..383T}
\footnote{The spherical accretion happens onto the star-disk system, however since they have comparable mass, and the disk accretion onto the star is not a bottleneck to the growth of the star, we assume the star growth is effectively fueled by spherical accretion of the gas}
\begin{align}
    \label{eq:Maccretion}
    \dot{M}_{*} \approx \frac{c_s^3}{G} \simeq \frac{1}{G}\left(\frac{T_{\rm min,cloud}}{m_X}\right)^{3/2} \simeq 
    \begin{dcases}
    10^{-3} \frac{M_{\odot}}{\rm yr} \left(\frac{\alpha_X}{\alpha_{\rm SM}}\right)^3 \left(\frac{m_c}{m_e}\right)^3 \left(\frac{m_p}{m_X}\right)^{3} \hfill  \quad T_{\rm min,cloud} = T_{\rm rot}
    \\
    1{\frac{M_{\odot}}{\rm yr}}
        \left(\frac{\alpha_{X}}{\alpha_{\rm SM}}\right)^3
        \left(\frac{m_{c}}{m_{e}}\right)^{3/2}
        \left(\frac{m_{X}}{m_{p}}\right)^{-3/2} \hfill \quad  T_{\rm min,cloud} = T_{B}
    \,. 
    \end{dcases}
\end{align}

If the gas can continuously accrete onto the protostar, then given enough time, the final mass of the star will be given by the mass of the cloud, Eq.\,\eqref{eq:maxDDMStar}.

However, two considerations can prevent the protostar from accreting the entire cloud: (1) Radiative feedback from the DDM star can quench accretion. This depends on the ionizing luminosity and hence the surface temperature of the star $(T_{*})$. (2) The star can  collapse into a BH seed prior to accreting the entire cloud. This depends on core temperature of the star $T_{c}$. Thus, in order to evaluate the final mass of the dark compact object and whether it forms a BH, we need to evolve the star's core temperature $T_{c}$ as well as its surface temperature $T_{*}$ along with its mass $M_{*}(t)$. This is done by modeling the star with the Eddington standard model (Eddington $\beta$ model) \cite{Fernandez:2022zmc,1926ics..book.....E,hansen2012stellar, future-mass-function} which treats the star as a $n = 3$ polytrope. Knowing the density profile of the star, as well as the associated opacity as  a function of $\kappa(\rho,T)$, allows us to calculate the surface temperature, and hence the luminosity of the star. We can then evolve the core temperature $T_{c}$, the surface temperature $T_{*}$ and the mass evolution from accretion $M_{*}$ in a self consistent fashion.

 The following scenarios can happen in the course of the stellar evolution that set the final mass of the star, 
\begin{itemize}
    \item \textbf{Star growth is capped by the timescale of observation}-- The star can accrete from protostar formation at $t_{i}$ till the relevant timescale associated with the observation, $t_{f}$. Its final mass is given by  $M_{*,f} = M_{*,i} + \dot{M}_{*} (t_{f}- t_{i})$
    \item \textbf{Stellar luminosity ionizes the surrounding medium and accretion stops.} As the star grows we can evolve the stellar core temperature as well as surface temperature. Thus, knowing the ionizing luminosity of the star and the recombination rate for given $(\alpha_{X}, m_{c}, m_{X})$, we can calculate the ionization radius $r_{\rm ion}$, i.e. the distance to which the star ionizes the surrounding gas, compared to the accretion disk radius $r_{d}$ which is the distance from which the star accretes. If the ionization radius exceeds the disk radius ($r_{\rm ion}/r_{d} > 1$), the star stops accreting \cite{McKee:2007yx,Hosokawa:2011qa}. The time at which this happens $t_{\rm ion}$ sets the final mass of the star $M_{*, \rm ion} = M_{*,i} + \dot{M}_{*} (t_{\rm ion} - t_{i})$. 
    
    \item \textbf{Star keeps on accreting until it runs out of gas to accrete}. The largest mass of the star is capped by $M_{\rm cloud}$ (see Eq. \ref{eq:maxDDMStar}).
    
    \item \textbf{Star collapses into a BH while still accreting}. If the star collapses into a BH while still accreting at some time $t_{\bullet}$, then the final mass of the dark compact object (BH) is given by $M_{\bullet} = M_{*,i} + \dot{M}_{*} (t_{\bullet} - t_{i})$
\end{itemize}

We keep track of the stellar evolution and calculate the final mass of the dark compact object given by $M_{\rm DCO} = \min\Bigl\{M_{*, f},M_{*, \rm ion},M_{*, \rm cloud},M_{\bullet}\Bigr\}$. 

A star is in approximate hydrostatic equilibrium since gravity is balanced by radiation pressure. When the core temperature of the star becomes comparable to the dark electron mass $T_{c} \simeq m_{c}/10$, pair production of non-relativistic dark electron-positron pairs reduces the radiation pressure in the core, triggering the core to collapse and form a BH. This happens if $M_{*} >260 M_{\odot} (\GeV/m_{X})$ at $T_{c} \simeq m_{c}/10$ \cite{Fernandez:2022zmc}. However, if this condition is not satisfied, then the core temperature continues to increase and the balance between radiation pressure and gravity is restored at $T_{c} \gtrsim m_{c}$. If the core temperature (and density) continues to increase, then once $T_{c} \simeq m_{X}$, the star becomes dense enough to form a BH i.e. the radius of the star becomes smaller than the Schwarzschild radius. 
\footnote{This occurs because the central temperature is parametrically of order $T_c \sim GM_*m_X/R_*$. Setting $T_c \sim m_X$ gives $R_* \sim R_{\rm schwarzschild}$. See \cite{future-mass-function} for more details.}
 We track whether a star forms a BH by tracking the above conditions as the star evolves. If the star forms a BH while accreting, the final mass is given by $M_{\bullet}$. However stars that have stopped accreting before $t_{f}$ and reached their terminal mass will continue to evolve and can form a BH. In that case we take the mass of the black hole to be the final mass of the star.

The final DCO mass at $z = 8.7$ is shown in Fig.\,\ref{fig:DCOMasses} assuming the cloud mass is set by molecular cooling (left) or atomic cooling (right). For atomically cooled halos, the mass of the DCOs can be significantly larger due to having a larger cloud mass to accrete from and from possessing faster accretion rates. The gray shading indicates the region where a BH seed forms, while in the unshaded region the DDM star is unable to, form a BH by $z = 8.7$. The evolution of the BH seed is discussed in the following Section.

\section{Black Hole Accretion}
\label{sec:bhacc}
As matter falls into orbit around a BH in the form of an accretion disk, it radiates away a fraction of its energy, $\eta$, into light, giving rise to a luminosity 
\begin{align}
    \label{eq:bhLuminosityvsAccretion}
    L_{\rm BH} = \eta \dt{M}_{\rm BH,{\rm acc}} \, ,
\end{align}
where $\dt{M}_{\rm BH,{\rm acc}}$ is the accretion rate of the BH.

For sufficiently large luminosities, the light generates an outward radiation pressure on the infalling matter, thereby halting accretion. This occurs because the flux of photons, $\mathbf{\Phi}$, impinging on matter with a cross-section $\sigma$, produces a force $\mathbf{F}_\gamma = \mathbf{\Phi}\sigma$. 
Accretion stops when this outward radiation force balances the inward gravitational pull $\mathbf{F}_g = -m \nabla V$ on an accreting particle of mass $m$ in the gravitational potential $V$ of the black hole.  The maximum \textit{luminosity} of the accretion disk is thus \cite{abramowicz1989thick}
\begin{align}
    \label{eq:maxBHLuminosity}
    L_{\rm BH, \rm max} &= \oint \mathbf{\Phi_{\rm max}}(\mathbf{r}) \cdot d\mathbf{A} =  \oint \frac{m \nabla V(\mathbf{r})}{\sigma(\mathbf{r})} \cdot d\mathbf{A} \,.
\end{align}
By applying Gauss's theorem, Poisson's equation, $\nabla^2 V = 4\pi G \rho$, and taking $m$ to be the proton mass $m_p$, and $\sigma(\mathbf{r}) = \sigma_T = 8\pi \alpha^2_{\rm SM}/(3 m_e^2)$, the Thomson scattering cross-section,  Eq.\,\eqref{eq:maxBHLuminosity} simplifies to
\begin{align}
    \label{eq:eddingontLuminosity}
    L_{\rm Edd} &\equiv \frac{4 \pi G M_{\rm BH} m_p}{\sigma_T} \,.
\end{align}
For these parameters, namely an accretion disk of protons and electrons, the maximum luminosity of Eq.\,\eqref{eq:eddingontLuminosity} defines the Eddington luminosity, $L_{\rm Edd}$, or together with Eq.\,\eqref{eq:bhLuminosityvsAccretion}, the maximum BH growth rate for SM baryonic accretion,
\begin{align}
    \label{eq:MEdd}
    \dt{M}_{\rm BH}^{(\rm SM)} = (1-\eta)\dt{M}_{\rm BH, acc}^{(\rm SM)} = \frac{1-\eta}{\eta} L_{\rm {Edd}} \simeq \left(\frac{\eta}{1-\eta} \, 4.5 \times 10^8 \, \rm yr \right)^{-1} M_{\rm BH}\, .
\end{align}

The radiative efficiency, $\eta$, can vary from 0.057 for spinless $(a = 0)$ BHs to 0.42 for near extremal $(a\rightarrow1)$  spinning BHs \cite{Shapiro:2004ud}. As the BH accretes matter, it can quickly spin up to near extremal spins. This increases the radiative efficiency and hence decreases the rate at which the BH grows, according to Eq.\,\eqref{eq:MEdd}. However, angular momentum can be extracted from the BH through the Blandford–Znajek process \cite{blandford1977electromagnetic}, or through a series of randomly oriented accretion episodes \cite{King:2006uu}, which can spin down the BH. Since the accretion onto a BH is not continuous but episodic, the growth of the BH is modulated by the duty cycle $f_{\rm duty}$, the fraction of time spent accreting suitably averaged. Here we will take this into account by considering the effective average radiative efficiency $\eta_{\rm avg}$ such that $(1-\eta_{\rm avg})/(\eta_{\rm avg})= \tfrac{1}{t_f}\int_{0}^{t_{f}} dt~f_{\rm duty}(1-\eta)/{\eta}$.  We will consider a time-averaged radiative efficiency with two benchmarks: $\langle \eta_{\rm avg} \rangle = 0.1$ as the optimistic case and $\langle \eta_{\rm avg} \rangle= 0.2$ corresponding to a constant spin of $a = 0.95$ \cite{Shapiro:2004ud} as the pessimistic case. For brevity we will write $\langle \eta_{\rm avg} \rangle \equiv \eta$ and consider the range $\eta \in [0.1,0.2]$  for growing black holes in our analysis.

DDM can also feed the BH. Analogous to Eq.\,\eqref{eq:MEdd}, the maximum accretion rate of DDM is approximately
\begin{align}
    \label{eq:MBHdotDDM}
    \dt{M}_{\rm BH}^{(\rm DDM)} \simeq \dt{M}_{\rm BH}^{(\rm SM)} \frac{\kappa_{\rm SM}}{\kappa_{\rm DDM}} \qquad\qquad \kappa \equiv \frac{n \sigma}{\rho} \quad \text{(Opacity)} \, ,
\end{align}
where $\kappa_{\rm SM} \simeq \sigma_T/m_p$ is the opacity of photons in the SM baryonic accretion disk, and  $\kappa_{\rm DDM}$ the opacity of dark photons in the DDM accretion disk, which in general, is a function of $\alpha_X, m_c, m_X$, \textit{and} the DDM accretion disk temperature and density, as described in more detail in Appendix\,\ref{app:opacities}. Opacity measures how strongly a material attenuates light per mass, decreasing with the mean-free-path of light in the material, $(n \sigma)^{-1}$, and with the mass density, $\rho$. Eq.\,{\eqref{eq:MBHdotDDM}} indicates that the ratio of the DDM to SM baryonic accretion rates is approximately the inverse ratio of the opacities of their accretion disks, and hence can be large if $\kappa_{\rm DDM} < \kappa_{\rm SM}$. Of course, the BH can  accrete only the food supplied to it, and even if $\dt{M}_{\rm BH}^{(\rm DDM)} >\dt{M}_{\rm BH}^{(\rm SM)}$, the growth of the BH may still be dominated by baryons if the amount of DDM that has cooled from the halo and migrated towards the galactic center is less than the SM baryonic mass that has done the same (see Sec.\,\ref{sec:foodNew}). In particular, the growth of a BH seed (either of SM or DDM origin -- see Sec.\,\ref{sec:ddmstars}) subject to the availability of $M_{\rm supplied}$ is 

\begin{gather}
\label{eq:BHEvolutionSMSeed}
M_{\rm BH}(t) = M_{\rm seed} + \sum_{i\in\{{\rm DDM,SM}\}}
M_{\rm accreted}^{(i)}(t) 
\\
M_{\rm accreted}^{(i)}(t)
=
\int_{t_{\rm seed}}^t dt'
\dt M_{\rm BH}^{(i)}(t')\,
\Theta\!\left[
M_{\rm supplied}^{(i)}(t')-M_{\rm accreted}^{(i)}(t')
\right].
\end{gather}

Here we are distinguishing ``supplied'' matter that has already accumulated in the black hole from matter available to facilitate further growth.

Determining $\dt{M}_{\rm BH}^{(\rm DDM)}$ beyond the spatially constant opacity approximation used in Eq.\,\eqref{eq:MBHdotDDM} requires knowing the temperature and density profile of the DDM accretion disk, as well as how $\kappa_{\rm DDM}$ scales with temperature and density. We work this out in Appendices \,\ref{app:accretionDiskDetails}-\ref{app:DiskHeight}, applying an $\alpha-$disk Shakura-Sunyaev model \cite{shakura1973black,kato2008black} to infer the DDM disk properties around the BH. We find that the maximum $\dt{M}_{\rm BH}$ is fairly insensitive to the underlying microphysics of the BH accretion disk model, and a good approximation can be found without resorting to such technicalities. The reason is the radiation pressure mainly depends on the dark Thomson opacity
\footnote{
We numerically find that other sources of opacity, such as from atomic transitions, are unimportant when determining the maximum $\dt{M}_{\rm BH,acc}$. This is because these opacity sources grow with the gas density, but as $M_{\rm BH}$ increases, the surface temperature \textit{and} the density decrease (see Eqns.\,\eqref{eq:Tsurface} and \eqref{eq:approxRho}). We numerically find that by the time $M_{\rm BH}$ is massive enough that $T_s$ near the ISCO is cool enough for $x_{\rm ion}$ to drop below unity, the density is also low enough that these other sources of opacity are subdominant.
} 
\begin{align}
    \label{eq:kappDDMApprox}
    \kappa_{\rm DDM} \simeq \frac{8 \pi}{3} \frac{\alpha_X^2}{m_c^2 m_X}  x_{\rm ion}  \simeq 0.4 {\rm \frac{cm^2}{g}} \left(\frac{\alpha_X}{\alpha_{\rm SM}} \right)^2 \left(\frac{m_e}{m_c} \right)^2 \left(\frac{m_p}{m_X} \right) x_{\rm  ion}\, ,
\end{align}
which is controlled by DDM parameters, but with the important additional factor, relative to the opacity of the SM, of $x_{\rm ion}$. Whereas for BHs accreting from SM disks with large accretion rates, $x_{\rm ion} \simeq 1$, the ionization fraction can be much less than one in our DDM parameter space.
For an accretion disk in thermal equilibrium, $x_{\rm ion}$ is mainly set by its surface temperature, which itself can be determined with only the following minimal assumptions on the macrophysics \cite{Lasota:2015cga}: The disk is (1),  Keplerian, meaning its gravity is dominated by the central BH,  (2), in viscous equilibrium, meaning at any time, the disk is approximately in a steady-state configuration with $\dt{M}_{\rm BH}$ spatially constant, and (3), in thermal equilibrium, as already assumed. Under these three assumptions, the surface temperature of the accretion disk at a particular radius $R$ is \cite{Lasota:2015cga}
\begin{align}
    \label{eq:Tsurface}
    T_s = \left[\frac{3}{8\pi \sigma_{B}} \Omega^2_{\rm AD} \dt{M}_{\rm BH, acc} \left(1- \sqrt{\frac{3R_s}{R}}\right)\right]^{1/4} 
    \simeq 3.5 \times 10^7 \, {\rm K} 
    \, 
    \left(\frac{1-\sqrt{\frac{3}{r}}}{m r^3}\right)^{1/4} \,
    \dt{m}^{1/4}_{\rm Edd}\,.
    \end{align}

Above, $\Omega_{\rm AD} = \sqrt{GM_{\rm BH}/R^3}$ is the orbital frequency of gas in the accretion disk and $R_s = 2GM_{\rm BH}$ is the Schwarzschild radius of the BH and $\sigma_B$ is the Stefan-Boltzmann constant. In the right-most equation, we introduce the dimensionless notation $m = M_{\rm BH}/M_{\odot}$, $r = R/R_s$, and $\dt{m}_{\rm Edd} = \dt{M}_{\rm BH,acc}/L_{\rm Edd}$. Eq.\,\eqref{eq:Tsurface} demonstrates that the surface temperatures of the SM and DDM accretion disks are independent of parameters like the charge and mass of the particles that make up the gas. 

\subsection{Neutral Accretion}
\label{sec:evol}
While the surface temperature of the accretion disk is independent of $(\alpha_X, m_X,m_c)$, the ionization state of the disk is not. Because DDM atoms can have a larger binding energy than SM atoms, the DDM disk may even be neutral at the same temperature that the SM baryonic disk is ionized, which, while it is dominantly neutral, significantly relaxes the Eddington limit. Since $T_s \propto m^{-1/4}$, this is especially important for large BH masses, when the disk is colder.

Quantitatively, for a disk in thermal equilibrium, the relationship between $x_{\rm ion}$ and $T$ is given by the Saha equation,
\begin{align}  
    \label{eq:xIon}
    x_{\rm ion} = 
    \frac{2}{1+\sqrt{1+32 \pi^{3/2} \frac{\rho}{m_X} a_0^3 \left(\frac{E_B}{T} \right)^{3/2} e^\frac{E_B}{T}}} \, ,
\end{align}
where, $E_B = \frac{1}{2}\alpha_X^2 m_c$ is the binding energy, $a_0 = 1/(\alpha_X m_c)$ the Bohr radius,  and $\rho$ the mass density of the gas. As expected, $x_{\rm ion}$ is mainly controlled by $T$ -- being exponentially sensitive to it --  and weakly (polynomial) sensitive to the density, which is the only parameter that introduces the underlying uncertainties of the accretion disk model. Specifically, for an accretion disk dominated by radiation pressure, the average density in the $\alpha-$disk model (see App.\,\ref{app:alphadisk}) is
\begin{align}
    \label{eq:approxRho}
    \rho_{\rm disk} \approx \frac{2 \pi^2 \left(\frac{16}{3}\right)^3}{ \alpha_{\rm visc} \kappa_{\rm DDM}^3 \dt{M}_{\rm BH, acc}^2 \Omega_{\rm AD} \left(1-\sqrt{\frac{3 R_s}{R}}\right)^2}\simeq 9\times10^{-4}
    {\rm \frac{g}{cm^3}} \frac{r^{\scalebox{1.01}{$\frac{3}{2}$}}\left(1-\sqrt{\frac{3}{r}}\right)^{-2}}{\alpha_{\rm visc} m \dt{m}^{2}_{\rm Edd}} \left(\frac{\kappa_{\rm DDM}}{0.4  \, \rm cm^2/g}\right)^{-3} 
    \, ,
\end{align}
which can be seen to explicitly depend on the disk model parameters via $\alpha_{\rm visc}$, the proportionality constant between the shear stress and pressure in the disk that parameterizes the underlying microphysics responsible for the disk viscosity. Observations of astrophysical accretion disks calibrate $\alpha_{\rm visc} \sim \mathcal{O}(0.1)$ \cite{King:2007cu}. See Appendix \ref{app:accretionDiskDetails} for further details.

Rewriting Eq.\,\eqref{eq:MBHdotDDM} as $\dt{m}_{\rm Edd} = {\kappa_{\rm SM}}/(\eta~{\kappa_{\rm DDM}})$, and inserting into the RHS $\kappa_{\rm SM} = \sigma_T/m_p$ and Eq.\, \eqref{eq:kappDDMApprox} for $\kappa_{\rm DDM}$ with an ionization fraction of Eq.\,\eqref{eq:xIon}, a surface temperature of Eq.\,\eqref{eq:Tsurface}, and mass density of Eq.\,\eqref{eq:approxRho}, gives the transcendental equation for $\dt{m}_{\rm Edd}$
\begin{align}
    \dt{m}_{\rm Edd}&= \frac{1}{\eta}\frac{r_e^2}{r_c^2}\frac{m_X}{m_p} \frac{1}{x_{\rm ion}(T_s(\dt{m}_{\rm Edd}),\rho(\dt{m}_{\rm Edd}))}
    \\
    \label{eq:mdotTranscendental}
    &=
    \frac{1}{\eta}\frac{r_e^2}{r_c^2}\frac{m_X}{m_p} + \frac{8 \pi^{3/2}}{\eta^2} \left(\frac{r_e^2}{r_c^2}\frac{m_X}{m_p}\right)^2 a_0^3 \frac{\rho_0(m,r)}{m_X} \left(\frac{E_B}{T_0(m,r)}\right)^{\scalebox{1.01}{$\frac{3}{2}$}} \dt{m}^{-\scalebox{1.01}{$\frac{27}{8}$}}_{\rm Edd} e^{{\frac{E_b}{T_0(m,r)} \frac{1}{\dt{m}^{1/4}_{\rm Edd}}}}  \,,
\end{align}
because $x_{\rm ion}$ depends on $\dt{m}_{\rm Edd}$ through the surface temperature and disk density, which are themselves functions of $\dt{m}_{\rm Edd}$
where $T_0(m,r) \equiv T_s\rvert_{\dt{m}_{\rm Edd} = 1}$, $\rho_0(m,r) \equiv \rho\rvert_{\dt{m}_{\rm Edd} = 1}$, and $r_e = \alpha_{\rm SM}/ m_e$ $(r_c = \alpha_X/ m_c$) is the classical radius of the (dark) electron. Eq.\,\eqref{eq:mdotTranscendental} has the approximate analytic solution
\begin{align}
\label{eq:mdotMaxAnalytic}
\dt{m}_{\rm Edd} &\approx
\max\!\left\{
 \frac{1}{\eta}\frac{r_e^2}{r_c^2}\frac{m_X}{m_p},
\;
\left(
\frac{2E_B}
{35\,T_0(m,r)\,W(y)}
\right)^4
\right\},
\\[2mm]
&\qquad
y=
\frac{2^{29/35}}{35 \pi^{3/35}}
\left(\frac{E_B}{T_0(m,r)}\right)^{32/35}
\left(\eta \frac{r_c^2}{r_e^2}\frac{m_p}{m_X}
\right)^{4/35}
\left(
\frac{m_X}{\rho_0(m,r)}\frac{1}{a_0^3}
\right)^{2/35} \, ,
\nonumber
\end{align}
where $W(y)$ is the product log function. The first entry in the \textit{max} function of Eq.\,\eqref{eq:mdotMaxAnalytic} corresponds to the standard Eddington-limited accretion rate of a fully ionized DDM gas; it is just the SM Eddington accretion rate rescaled by the dark Thomson cross-section and dark proton mass. The second entry corresponds to \textit{neutral accretion}, occurring when the accretion disk is much colder than the DDM binding energy; in this regime, $x_{\rm ion}^{\rm (DDM)} < 1$, the DDM opacity and dark radiation pressure are reduced, and the maximum accretion rate is enhanced.    

\begin{figure}[h!]
\centering   
\includegraphics[width=0.9\linewidth]{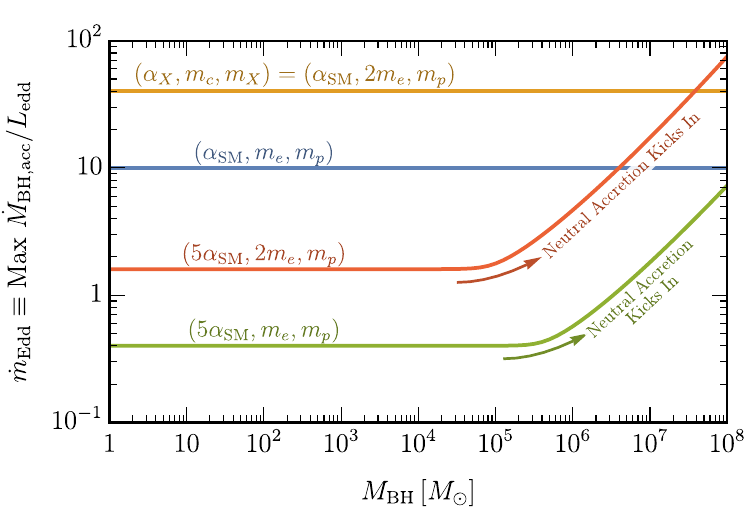}
\caption{
Ratio of the maximum black hole accretion rate, $\dot{M}_{\rm BH,acc}$ to $L_{\rm Edd}$, as a function of $M_{\rm BH}$ for different $(\alpha_{X},m_c)$ and fixed $m_X = m_p$ and accretion efficiency $\eta = 0.1$. For low $M_{\rm BH}$, the dark matter accretion disk around the BH is sufficiently hot that the dark atoms are ionized and radiation pressure limits the maximum $\dot{M}_{\rm BH,acc}$ to the standard Eddington limit scaled by the ratio of the SM to dark Thomson opacity (see first element of Eq.\,\eqref{eq:mdotMaxAnalytic}.) For larger $M_{\rm BH}$, larger $\alpha_{X}$, and larger $m_c$, the temperature of the accretion disk is sufficiently cold that dark atoms become neutral and radiation pressure is suppressed, allowing $\dot{M}_{\rm BH}$ to increase, as shown by the arrows labeled `Neutral Accretion Kicks In' and quantitatively by the second term of Eq.\,\eqref{eq:mdotMaxAnalytic}.}
\label{fig:BHAccretion}
\end{figure}

Fig.\,\ref{fig:BHAccretion} shows this analytic maximum $\dt{M}_{\rm BH,acc}$. The $\dt{M}_{\rm BH,acc}$ is shown as a function of $M_{\rm BH}$ for a few representative $(\alpha_X,m_X,m_c)$. For low $M_{\rm BH}$, the temperature of the accretion disk near the ISCO is sufficiently hot that most DDM is ionized and hence $\dt{M}_{\rm BH,acc}/\eta L_{\rm Edd} = (\alpha_{\rm SM}/\alpha_X)^2 (m_c/m_e)^2(m_X/m_e)$ -- the usual Eddington-limited accretion rate rescaled by the ratio of the Thomson opacity in the Standard Model to its analog in the dark sector. However, when $M_{\rm BH} \gtrsim 10^{5} M_{\odot}$, the temperature of the accretion disk near the ISCO is sufficiently cold that the DDM is mostly neutral so that $\kappa_s$ decreases and super-Eddington rates are permitted. This is shown by the arrows labeled `Neutral Accretion Kicks In'.

Finally, note that when solving for the vertical structure of the disk (see Appendix \ref{app:DiskHeight}), we find that when $\dt{m}_{\rm Edd} \gg 1$ in the neutral accretion regime, the disk is stratified, with radiation pressure causing most of the neutral gas to be pushed into a thin layer at the top of the disk. It is possible that this disk structure may be unstable, which we leave open to future work. 

\section{Dissipative Dark Matter Mechanisms for Enhanced Black Hole Growth and Results}
\label{sec:illustrate}

Having set up the relevant physics for calculating  the evolution of the host halo, the formation of the host galaxy, the  mass and  formation time of the seed BH,  the amount of material that becomes part of the accretion disk, the evolution of the accretion disk, and ultimately the BH mass, we are now in a position to map our parameters $(\alpha_{X}, m_{c}, m_{X}, \epsilon)$ to the benchmark SMBH observations. 

We will use the following algorithm to explore the final mass of the BH:
\begin{enumerate}
    \item Construct the average main progenitor history for the benchmark halo for a given SMBH observation.
    \item Choose a point in the $\left(\alpha_{X}, m_{c}, m_{X}, \epsilon\right)$ parameter space.
    \item Starting at $z = 40$,  find the virial temperature, density, and the associated cooling rates of the SM and DDM gas in the halo at each time step. Grow the SM and DDM galactic disk by accumulating the fraction of the total baryon and DDM mass in the halo that cooled during the previous timestep given by ${\rm Min[1,\Delta t/t_{\rm eq})] \times Min[1,(\Delta t/t_{\rm cool})]}$ (see Eq.\,\eqref{eq:coolcond}).
    \item Find the redshift when the galaxy grows large enough to become Toomre unstable and fragment and form stars. For SM Pop III stars we assume they form a BH with mass 100 $M_{\odot}$ and collapse to a BH seed within $10^{6}\rm yrs$. We evolve the DDM stars from fragmentation and find their final mass as well as if they formed a BH and the time it took to form a BH (see Sec \ref{sec:ddmstars} for details).
    \item Evolve the BH mass by accreting both SM and DDM gas using Eq.\, \eqref{eq:BHEvolutionSMSeed}. This formula imposes the bottlenecks on BH growth through radiation pressure limited accretion in the fully ionized and neutral accretion regimes via Eq.\,\eqref{eq:mdotTranscendental} and from  the availability of material that can be accreted via the Heaviside function on the BH `food supplied' sources  (ignoring the weak dependence on $M_{\rm BH}$ in  Eq.\,\eqref{eq:MfooddotApprox}).  There is also a BH that forms from a DDM seed whose mass evolution is identical to Eq.\,\eqref{eq:BHEvolutionSMSeed}, except the seed time and seed mass are given by the DDM analogs. We assume the BHs formed from the SM and DDM seeds evolve independently via Eq.\,\eqref{eq:BHEvolutionSMSeed}, and compare the benchmark SMBH observations with the heavier of the two final BH masses at the target redshift.
\end{enumerate}

The above algorithm is run on  particular benchmark observations (CEERS\_1019, GNz11 and GHz9) which we elaborate below.

For the CEERS\_1019 \cite{2023ApJ...953L..29L} observation, we target a BH mass of $M_{\rm BH} = 10^{7} M_{\odot}$ at redshift of $z = 8.7$ with the stellar mass in the galaxy approximated as $M_{\rm gal} = 3\times10^{9} M_{\odot}$. Assuming a star forming efficiency (defined to be the fraction of all baryons that end up in stars) of $20\%$ \cite{Boylan-Kolchin:2024roq}, this corresponds to a halo mass of $M_{\rm halo} \simeq 10^{11} M_{\odot}$ at $z = 8.7$. For the GNz11 observation \cite{Maiolino:2023zdu} we take a BH mass of $M_{\rm BH} = 10^{6} M_{\odot}$ at redshift of $z = 10.6$ with the stellar mass in the galaxy approximated as $M_{\rm gal} = 8\times10^{8} M_{\odot}$. Assuming a star forming efficiency of $20\%$, this corresponds to a halo mass of $M_{\rm halo} \simeq 2 \times 10^{10} M_{\odot}$ at $z = 10.6$. The third high-redshift observation we consider for our benchmark is GHz9 which is a source observed by the Chandra X-ray telescope and its redshift determined by JWST. The GHz9 observation \cite{Kovacs:2024zfh,2025ApJ...989...75N} is a lensed observation, although, based on low photon counts. Accounting for systematic uncertainty, the BH mass can be as low as $M_{\rm BH} = 2\times 10^{7} M_{\odot}$ with a stellar mass as large as $10^{9} M_{\odot}$. The benchmark values corresponding to GHz9 that we use is $M_{\rm BH} = 2 \times 10^{7} M_{\odot}$ with stellar mass $10^{9} M_{\odot}$. Assuming a $20\%$ star formation efficiency the halo mass is $M_{\rm halo} = 3\times 10^{10} M_{\odot}$ at $z = 10.1$. Another high redshift observation UHz1 \cite{Bogdan:2023ilu} is not definitively established to be a SMBH \cite{Zou:2026aqy} and we do not consider it any further.

We have outlined the reasons why DDM can facilitate large BH growth that rely  on  the  following interconnected approaches:  heavier initial seeds, another species available to accrete,  and reduced radiation pressure (relaxed Eddington bound) on DDM compared to SM in certain parts of the parameter space, the last of which allows for accretion of DDM faster than that of SM particles. Having set up the detailed evolution, we can now explore each interesting parameter region in detail with an eye to the distinct mechanisms at play. In this section, we show the regions of parameter space that emphasize each particular mechanism,singling out the distinct enhanced SMBH production mechanisms and their  associated DDM parameter space:
\begin{enumerate}
    \item Additional matter for BH to accrete.
   \item For $\alpha_X < \alpha_{\rm SM}$ and $m_c > m_e$, $\sigma_T'$, the dark photon/electron Thomson cross-section,  is smaller than the SM $\sigma_T$, thereby reducing the radiation pressure on the accreting dark electrons and protons and providing an enhanced accretion rate consistent with the  dark Eddington bound. Likewise, if $m_X > m_p$, then the greater gravitational pull of the BH on the dark protons can compensate an increase in the radiation pressure acting on them from a larger accretion rate, again allowing for a dark accretion rate greater than that for the SM.
   \item Additionally, reduced radiation pressure can also occur if the DDM has large binding energy, which occurs when  $\alpha_X > \alpha_{\rm SM}$ and $m_c > m_e$. In this case, the DDM accretion disk might remain neutral even near the BH, significantly reducing the radiation pressure on the accreting DDM.
   \item Heavier DDM seed masses as discussed in Section \ref{sec:ddmstars}, which generally happens when halos are atomically cooled and $m_{X} \gtrsim m_{p}$, $\alpha_{X} > \alpha_{\rm SM}$.
 \end{enumerate}

The first two mechanisms were considered in \cite{Outmezguine:2018nce, Buckley:2024eoe} but yielded different results due to modeling of baryons and DDM available for accretion($M_{\rm supplied})$ as discussed in Sec.\,\ref{sec:foodNew}. The last two mechanisms: heavier seed masses from DDM as discussed in Section \ref{sec:ddmstars} and neutral accretion , as discussed is Section \ref{sec:bhacc},  are new to this paper.Together these mechanisms can significantly increase the DDM parameter space $(\alpha_X,m_c,m_X)$ in which SMBHs can grow rapidly enough to explain the JWST high redshift observations.  We will illustrate all the above scenarios with CEERS\_1019 as our target observation.

\subsection{Additional  Material for Black Hole Accretion}
\begin{figure}[H]
\centering   \includegraphics[width = 1.0 \linewidth]{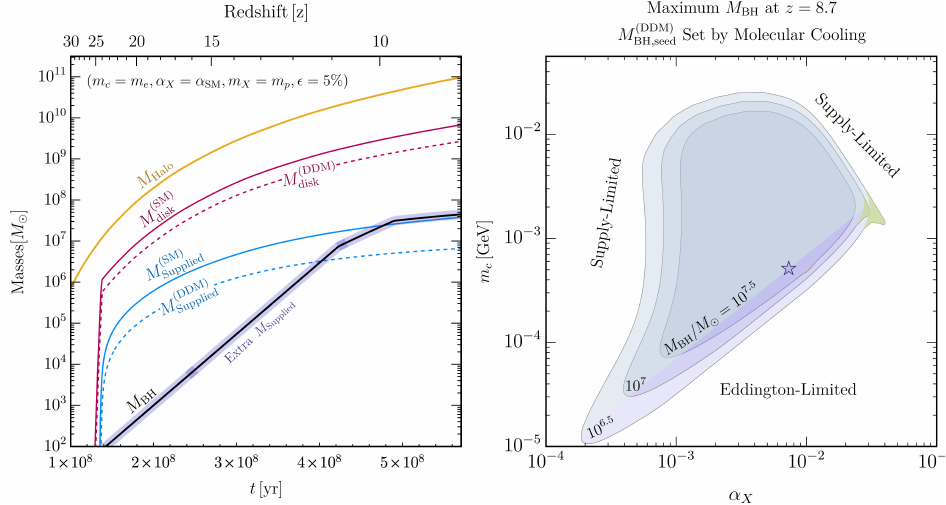}

\caption{Mechanism 1: Additional matter for BH to accrete.
\textbf{Left:}
The mass evolution of the main progenitor (yellow), galactic disk (magenta), the reservoir of baryons that the BH can accrete (blue) and the black hole mass (black) assuming thin disk accretion with radiative efficiency $\eta = 0.1$ and from $z = 30$ to $z = 8.7$ for DDM parameters $(m_{c} = m_{e},\alpha_{X} = \alpha_{\rm SM},m_{X} = m_{p},\epsilon = 0.05)$, corresponding to the purple star on the right panel. Solid (dashed) lines show the SM (DDM) quantities respectively.
\textbf{Right:} Same as Fig.\,\ref{fig:illustrationplot}, but with $m_X = m_p$ and assuming the DDM star-forming cloud is set by molecular cooling, in order to isolate the contribution from additional DDM material ({\bf \color{lightPurple} purple} region).}
\label{fig:DASM}
\end{figure}

Even if $m_X, m_c$ and $\alpha_X$ were identical to their SM counterparts, $m_p, m_e, \alpha_{\rm SM}$, the mere presence of an additional species for the BH to accrete can explain the target CEERS\_1019 SMBH observation. This is because the BH growth is exponentially sensitive to the accretion rate. Indeed, the additional presence of DDM 
is approximately equivalent to ordinary SM accretion with $\eta \rightarrow \eta/2$, given sufficient $M_{\rm supplied,DDM}$.  We demonstrate this in Fig. \ref{fig:DASM} (left panel) by choosing the DDM parameters to be exactly the same as SM parameters (apart from $\epsilon_{\rm DDM}$ which we take to be 0.05).  The eventual DDM galactic disk mass as well as $M_{\rm Supplied}^{(\rm DDM)}$ is slightly smaller than the corresponding SM quantities since $\epsilon_{\rm DDM} = 0.05$ as opposed to 0.1 for SM. Only the evolution of SM black hole seed is shown since the DDM star for these parameters does not form a BH by $z = 8.7$ assuming molecular cooling is efficient. Since the BH seed can accrete both SM and DDM it grows much faster compared to the scenario without DDM. The BH seed runs out of DDM food, then grows more slowly and runs out of SM food. After that the BH grows only as fast as $M_{\rm supplied,SM}$ and $M_{\rm supplied,DDM}$ can be accumulated. Nonetheless, the enhanced accretion rate allows for the target observations
\subsection{Small Dark Thomson Cross Section}
\begin{figure}[H]
\centering   
\includegraphics[width=1.0\linewidth]{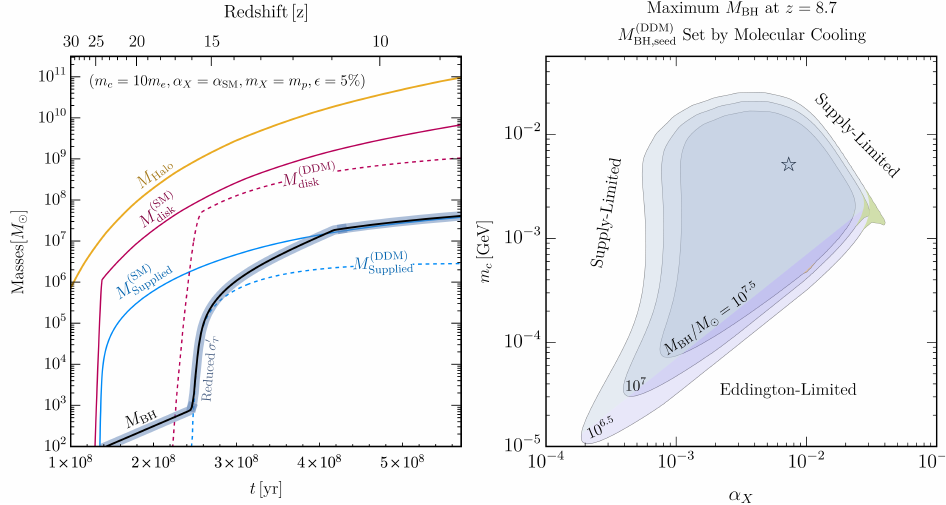}
\caption{Mechanism 2: Reduced dark Thomson opacity \textbf{Left:} Same as Fig. \ref{fig:DASM}, but for $(m_{c} = 10 m_{e},\alpha_{X} = \alpha_{\rm SM},m_{X} = m_{p},\epsilon = 0.05)$, corresponding to the blue star on the right panel. The blue shading on the BH mass evolution indicates that this point belongs to the parameter space opened up by faster accretion due to relaxed Eddington limit on DDM accretion (blue shaded region in the figure on the right). \textbf{Right:} Same as Fig.\,\ref{fig:illustrationplot}, but with $m_X = m_p$ and assuming the DDM star-forming cloud is set by molecular cooling, in order to isolate the contribution where the DDM accretion rate is faster than the SM rate ({\bf \color{blue} blue} region). See text for further details.
}
\label{fig:exampleEvolutionReducedThomsonScattering}
\end{figure}

For $\alpha_{X} < \alpha_{\rm SM}$, $m_{c} > m_{e}$ or $m_{X} > m_{p}$, the Eddington bound on accreting DDM is relaxed compared to that of SM (see Eq. \ref{eq:MBHdotDDM}). In this case the BH can grow faster by accreting DDM. Unlike the previous section in which both SM and DDM accretion played a role, here the accretion is dominantly DDM initially. Once the BH accretes all available $M_{\rm supplied, DDM}$ it grows more slowly by accreting SM baryons. However the initial growth spurt makes the BH larger than it would otherwise have been, similar to starting with a heavy seed. In Fig. \ref{fig:exampleEvolutionReducedThomsonScattering} (left) we show the evolution of a BH in which $m_{c} = 10 m_{e}, \alpha_{X} = \alpha_{\rm SM}, m_{X} = m_{p}$.The increased dark electron mass relaxes the Eddington bound compared to SM. Once the dark  galactic disk forms and $M_{\rm supplied,DDM}$ is sourced, the SM BH seeds quickly grow by accreting all available $M_{\rm supplied,DDM}$ and then grow by accreting SM food. The DDM star for this point in parameter space also forms a seed with mass slightly larger than $100 M_{\odot}$ (assuming molecular cooling), however accretion onto the SM seed is sufficient to explain the large SMBH mass at $z = 8.7$.

While we have illustrated the case of $m_{c} > m_{e}$ in Fig. \ref{fig:exampleEvolutionReducedThomsonScattering}, faster accretion compared to SM can be achieved by choosing $\alpha_{X} < \alpha_{\rm SM}$ or $m_{X} > m_{p}$ (or any combination of $\alpha_{X}, m_{c}, m_{X}$ such that $\kappa_{\rm DDM} < \kappa_{\rm SM}$). Note that cooling becomes less efficient by reducing $\alpha_{X}$, increasing $m_{c}$ or increasing $m_{X}$, leading to  a smaller amount of $M_{\rm supplied,DDM}$ for accretion. However cooling is a relatively  mild function of ($\alpha_{X}, m_{c}, m_{X}$), whereas BH growth is exponentially sensitive to these parameters, opening up a large parameter space where accreting DDM allows us to explain the target observation (shown by blue shaded region in Fig. \ref{fig:exampleEvolutionReducedThomsonScattering}) (right).

\subsection{Neutral Accretion}

\begin{figure}[h!]
    \centering    
    \includegraphics[width=1.0\linewidth]{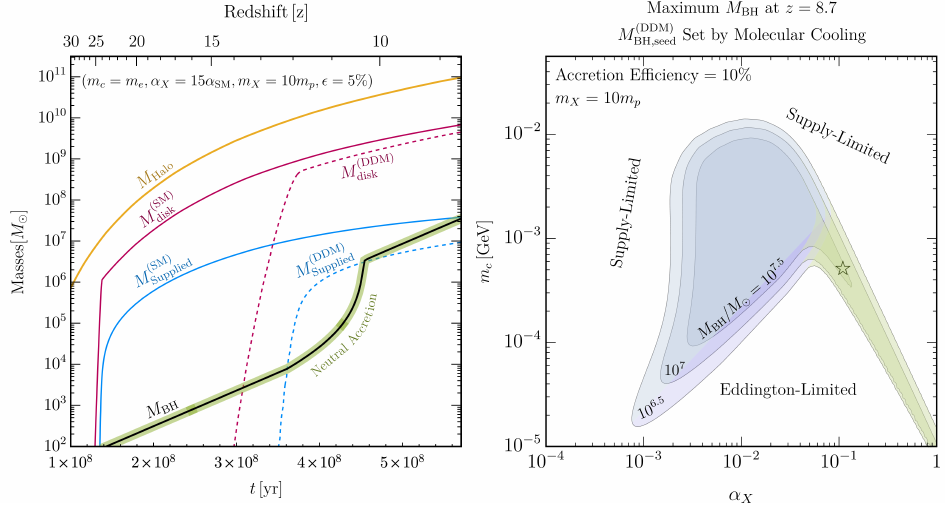}
    \caption{ Mechanism 3: Neutral Accretion
      \textbf{Left}: Same as Fig. \ref{fig:DASM}, but for  ($\alpha_X = 15 \alpha_{\rm SM}, m_{c} = m_{e},m_{X} = 10 m_{p}$), corresponding to the green star on the right panel.  The green shading on the BH mass evolution indicates that this point belongs to the parameter space opened up by faster accretion due to relaxed Eddington limit from the DDM disks being neutral.
    \textbf{Right:} Same as Fig.\,\ref{fig:illustrationplot}, but with $m_X = 10m_p$ and assuming the DDM star-forming cloud is set by molecular cooling, in order to isolate the contribution from neutral accretion ({\bf \color{green} green} region).}
    \label{fig:MBHConstraintPlotNeutralAccretionExample}
\end{figure}
The previous section considered super-Eddington accretion for DDM arising from a more relaxed Eddington bound by either reducing the radiation pressure through a reduced  dark Thomson scattering cross-section or by increasing the inward gravitational pull by an increased dark proton mass. An extreme version of the reduced cross-section occurs when the disk becomes mostly neutral at the Innermost-Stable-Circular-Orbit (ISCO). As discussed in Section \ref{sec:bhacc}, this happens when  the disk temperature drops below $T_B \sim B_{X}/10$ near the ISCO so the ionization fraction decreases.  This is shown in Fig. \ref{fig:MBHConstraintPlotNeutralAccretionExample} (left), where the BH grows by accreting mostly SM initially until at $t \sim 4.2 \times 10^8$ yrs, after which the reservoir of dissipative dark matter becomes large. At this point, the black hole grows at a super-Eddington rate since the atomic dark matter disk is only partially ionized. Once the BH accretes all available $M_{\rm supplied,DDM}$, it grows by accreting SM reaching $10^7 M_{\odot}$ by $z = 8.7$.

Fig. \ref{fig:MBHConstraintPlotNeutralAccretionExample} (right) shows in green the parameter space where neutral accretion explains the target BH observation. The shape of the neutral accretion region arises from the competition of needing a large enough binding energy so the DDM remains neutral in the BH accretion disk while simultaneously needing a small enough binding energy to cool from the halo and fall into the galaxy in the first place. If the BH had an infinite supply of DDM to accrete from, the neutral accretion region would continue to extend to large $\alpha_X$ and $m_c$ where the binding energy is large. Indeed, such an enhanced parameter range can also be accessed when $m_X$ is large. The neutral accretion region is bigger  then since cooling of the DDM gas from the halo to the disk is more efficient,  allowing for larger $\alpha_X$, as can be seen by the difference in the dashed magenta contours between Figs.\,\ref{fig:exampleEvolutionReducedThomsonScattering} and \ref{fig:MBHConstraintPlotNeutralAccretionExample}.

\subsection{Heavier Seeds}
The mass of the BH seed formed from the collapse of DDM stars (see Section \ref{sec:ddmstars}) can be larger than the seeds formed from the collapse of  Pop III stars (taken to be $100 M_{\odot}$). The DDM star mass depends strongly on whether the DDM stars formed in a molecularly cooled DDM halo or atomically cooled DDM halo. While molecular cooling can give seeds larger than $10^{4} M_{\odot}$ (see Fig. \ref{fig:DCOMasses}, $m_{X} = 0.1 m_{p}$), we find that these seeds form late, and don't have sufficient time to grow large enough to explain the JWST observations. Thus, our parameter space that explains the target observations due to large DDM seeds (shown by orange shaded region) always assumes that DDM stars formed in atomically cooled halos. We denote with dashed lines the parameter space where such an assumption is reasonable, i.e. where molecular cooling is inefficient ($t_{\rm cool}^{(X_2)} > t_{\rm dyn})$ assuming $f_{X_2} = 10^{-3}$. 

\begin{figure}[H]
\centering  
\includegraphics[width=1.0\linewidth]{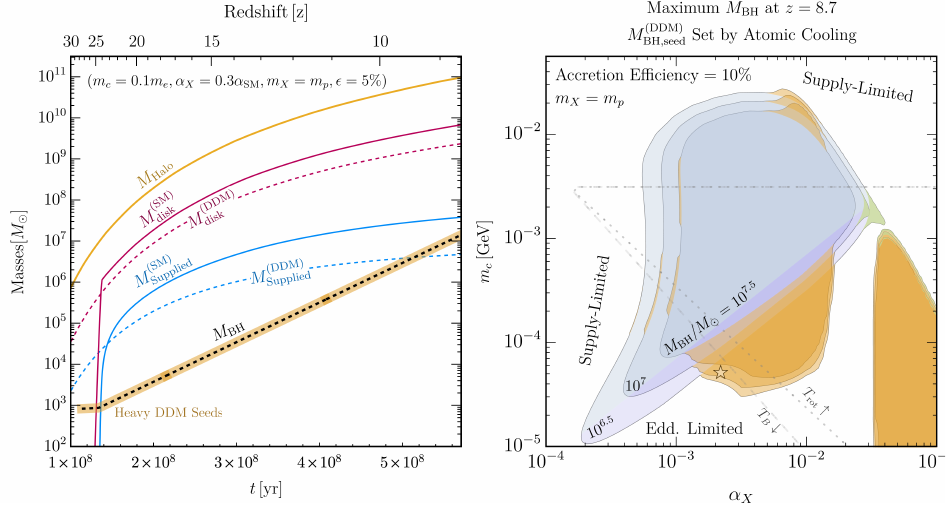}
\caption{Mechanism 4: Heavy DDM Seeds
      \textbf{Left}: Same as Fig. \ref{fig:DASM}, but for  ($\alpha_X = 0.3 \alpha_{\rm SM}, m_{c} = 0.1m_{e},m_{X} =  m_{p}$), corresponding to the orange star on the right panel.  The orange shading on the BH mass evolution indicates that this point belongs to the parameter space opened up by heavy seeds formed from DDM stars in dark atomically-cooled halos. \textbf{Right:} Same as Fig.\,\ref{fig:illustrationplot}, but with $m_X = m_p$ and assuming the DDM star-forming cloud is set by atomic cooling, in order to isolate the contribution from heavy DDM BH seeds ({\bf \color{orange} orange} region).
}
\label{fig:exampleEvolutionLargerBHSeed}
\end{figure}

In Fig. \ref{fig:exampleEvolutionLargerBHSeed}, we show (left) the evolution of the dark seed BH for $m_{X} = m_{p}, \alpha_{X} = 0.3\alpha_{\rm SM}, m_{c} = 0.1 m_{e}$ and (right) the contours of final mass of the SMBH at $z = 8.7$ with the orange shaded region indicating the parameters where a large dark seed gets us to the desired final mass. The region to the left of the dashed line indicates where DDM stars are more likely to form in atomically-cooled star-forming clouds. As $m_X$ grows, this more robust atomically-cooled region expands to larger $\alpha_X$ (see for example, the dashed line of Fig.\,\ref{fig:illustrationplot}), where the BH seed masses can be much larger than $10^{3}M_{\odot}$, as shown in the right panel of  Fig.\,\ref{fig:DCOMasses}.   

\subsection{Benchmark Scan Results}
\label{sec:res}

In this Section we  discuss the viable DDM parameter space that explains our chosen JWST benchmarks. Using the algorithm and the target benchmarks  discussed in Section \ref{sec:illustrate} we now scan the DDM parameter space and find the regions that explain these target benchmark observations which we summarize below.

\begin{itemize}
    \item Benchmark I (CEERS\_1019) \cite{2023ApJ...953L..29L}: $M_{\rm BH} = 10^{7} M_{\odot}$ with halo mass of $M_{\rm halo} \simeq 10^{11} M_{\odot}$ at $z = 8.7$.

    \item Benchmark II (GNz11) \cite{Maiolino:2023zdu}: $M_{\rm BH} = 10^{6} M_{\odot}$ with a halo mass of $M_{\rm halo} \simeq 2 \times 10^{10} M_{\odot}$ at $z = 10.6$.

    \item Benchmark III (GHz9) \cite{Kovacs:2024zfh,2025ApJ...989...75N}: $M_{\rm BH} = 2 \times 10^{7} M_{\odot}$ with a halo mass of $M_{\rm halo} = 3\times 10^{10} M_{\odot}$ at $z = 10.1$.
\end{itemize}

\begin{figure}[ht!]
\centering   
\includegraphics[width=0.49\linewidth]{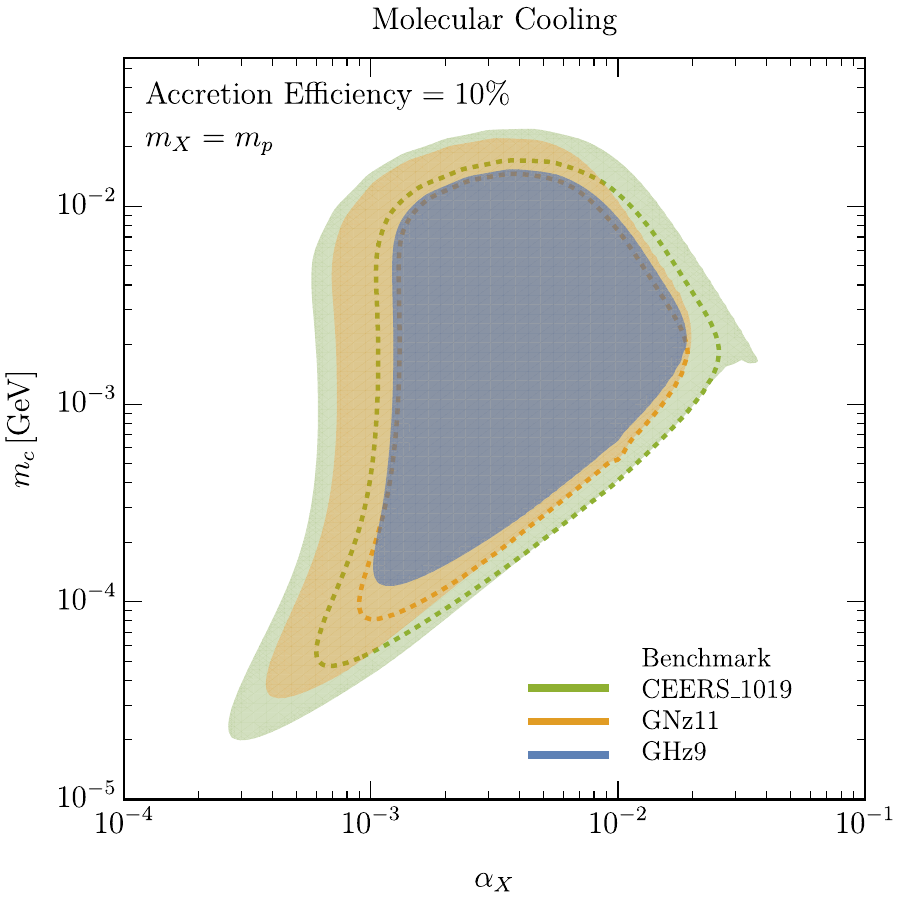}
\includegraphics[width=0.49\linewidth]{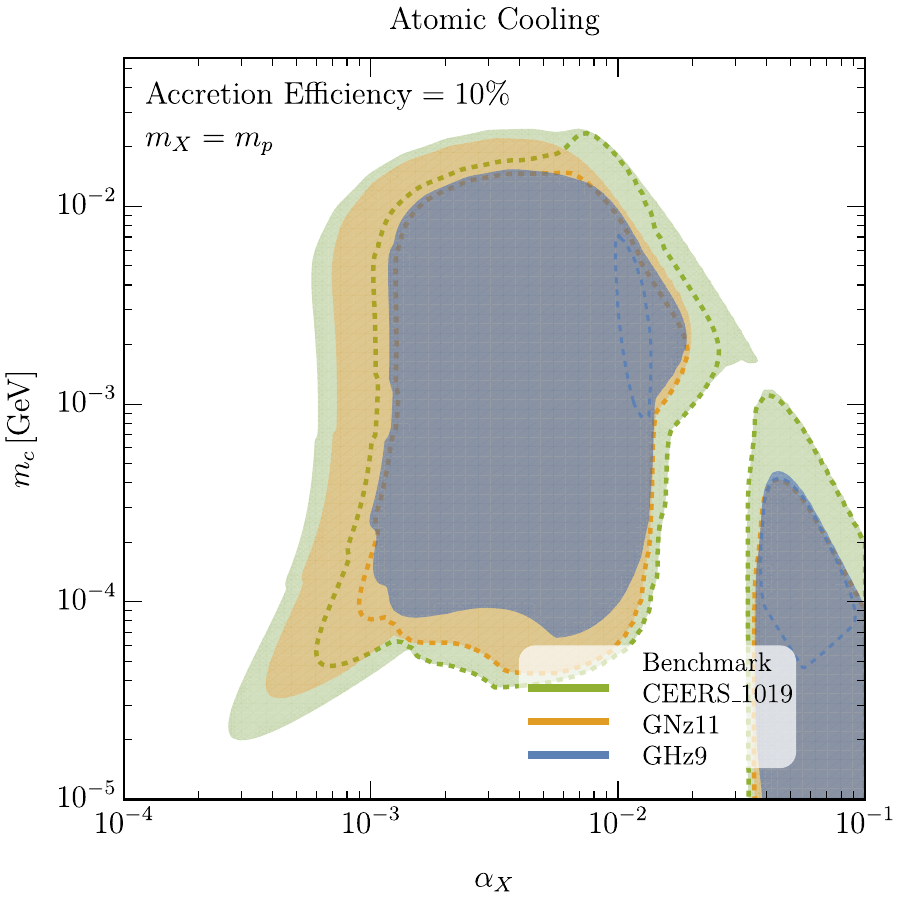}
\includegraphics[width=0.49\linewidth]{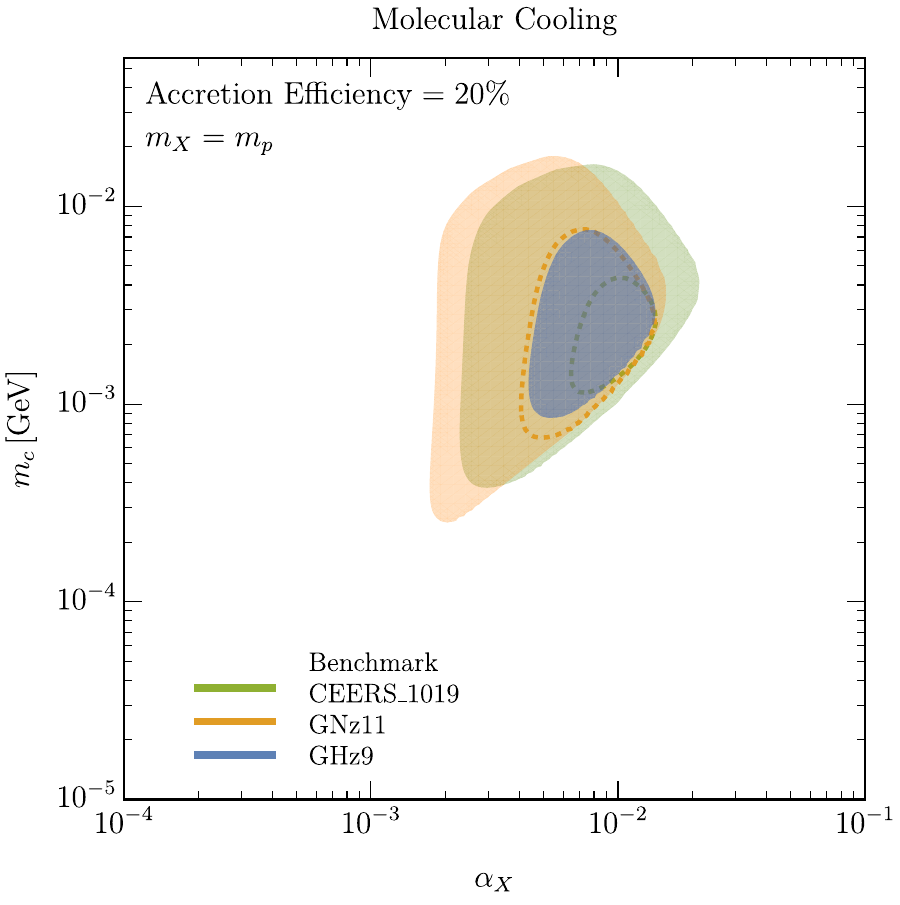}
\includegraphics[width=0.49\linewidth]{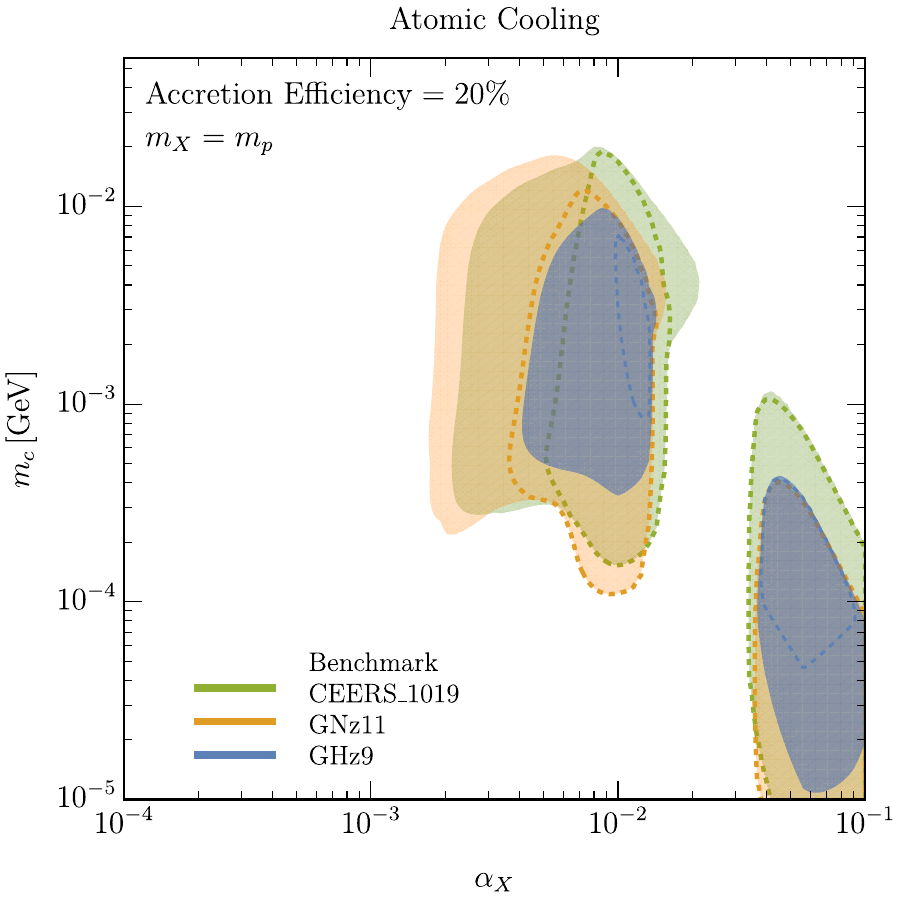}
\caption{The green, blue, and orange shaded regions indicate the $(\alpha_X,m_c)$  where CEERS\_1019, GHz9 and GNz11 can be explained, respectively, assuming an optimistic food accretion rate from gravitational torques ($ 3\times \, {\rm Eq.}\,\eqref{eq:MfooddotApprox}$). The dotted lines show the region where these target observations can be explained, assuming a pessimistic food accretion rate from gravitational torques ($(1/3)\times \, {\rm Eq.}\,\eqref{eq:MfooddotApprox}$). All panels assume $m_{X} = m_{p}$ while the accretion efficiency is taken to be $\eta = 0.1$ (top) and $\eta = 0.2$ (bottom) and assuming molecular cooling (left) and atomic cooling (right) for star formation. 
}
\label{fig:allBenchmarksmXEqualsmp}
\end{figure}

The green, orange and blue regions in Fig. \ref{fig:allBenchmarksmXEqualsmp} show the $(\alpha_X, m_c)$ parameter space that can explain the Benchmarks I,II and III respectively.  Fig. \ref{fig:allBenchmarksmXEqualsmp} assumes $m_{X} = m_{p}$ with the solid shading showing the allowed region, assuming an  optimistic food source three times larger than the fiducial rate in Eq. \ref{eq:MfooddotApprox}, consistent with the order of magnitude spread seen in simulations \cite{2011MNRAS.415.1027H}, while the dotted lines assume a pessimistic food source with a third of the fiducial rate given in Eq. \ref{eq:MfooddotApprox} . It should be noted that Benchmark III can be explained only by assuming larger than average $\dot{M}_{\rm food}$. This is not unique to our model, indeed other explanations such as large seeds from DCBH or PBH will have their growth limited by the rate $\dot{M}_{\rm food}$. Assuming  $\dot{M}_{\rm food}$ larger by a factor of 3 compared to the average rate in Eq. \ref{eq:MfooddotApprox} is well within the variance seen in \cite{2011MNRAS.415.1027H} and can be due to variations in the spin parameter $\lambda$ or the merger histories of the halo.

The characteristic shape of the region can be explained by the lack of efficient cooling when the binding energy is too large (top right corner) or when cooling is inefficient for small $\alpha_{X}$.

\begin{figure}[htb!]
\centering   
\includegraphics[width=0.49\linewidth]{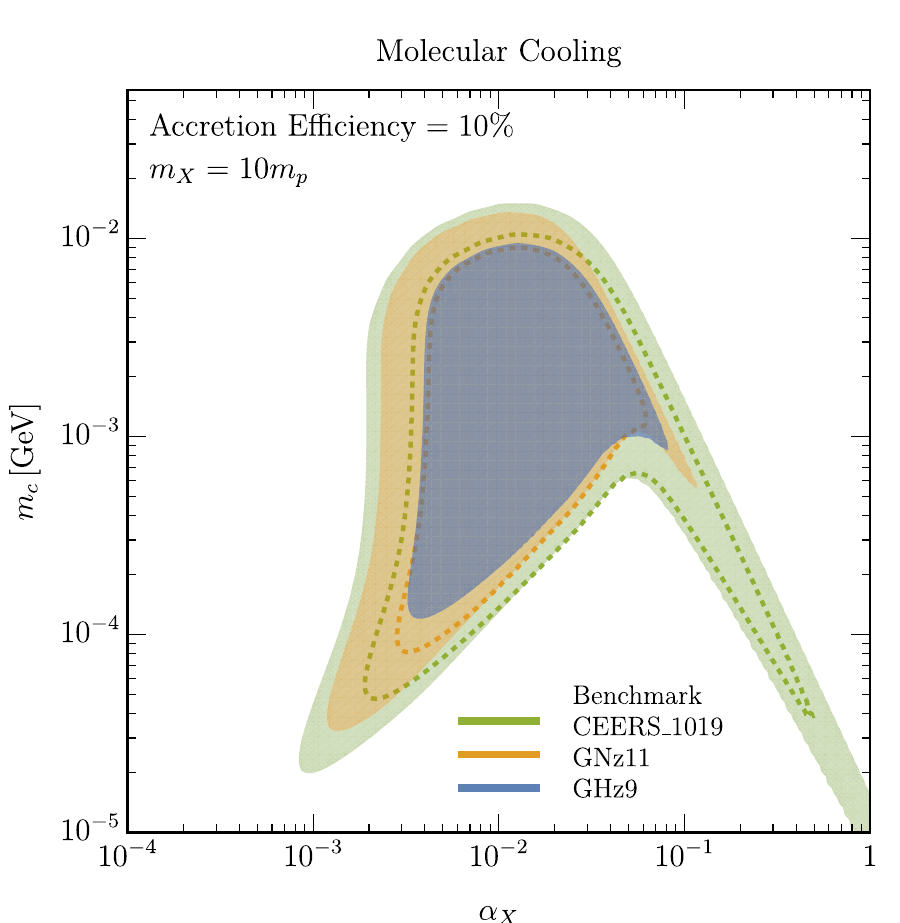}
\includegraphics[width=0.49\linewidth]{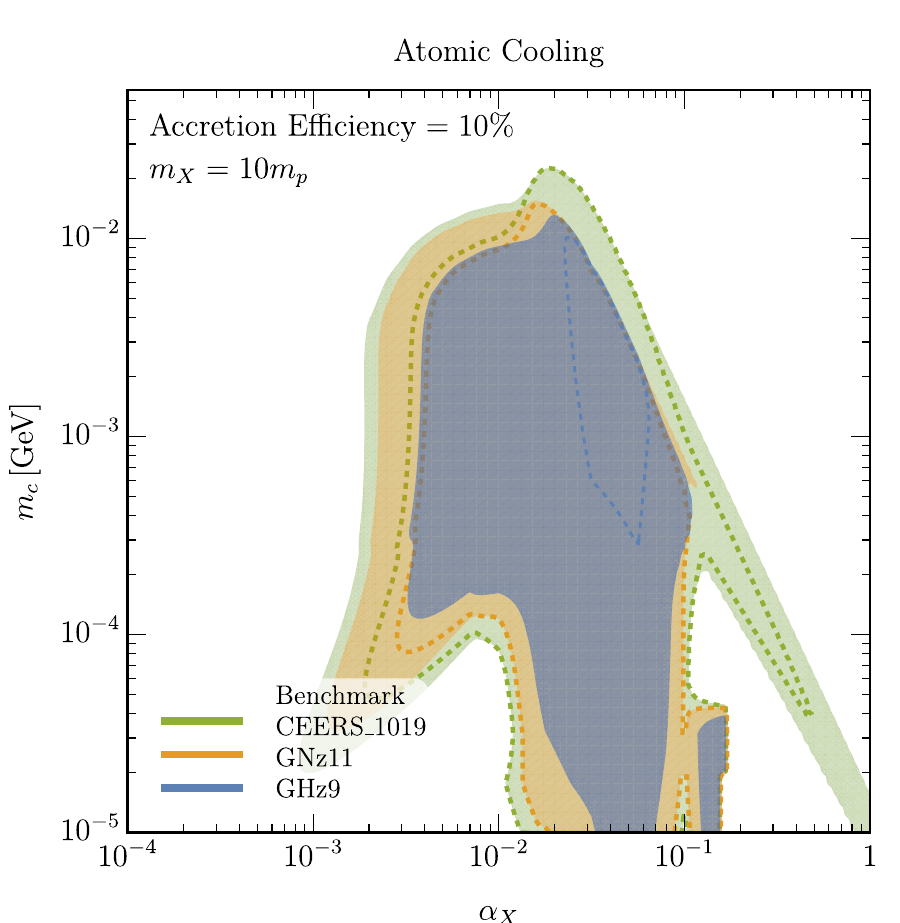}
\includegraphics[width=0.49\linewidth]{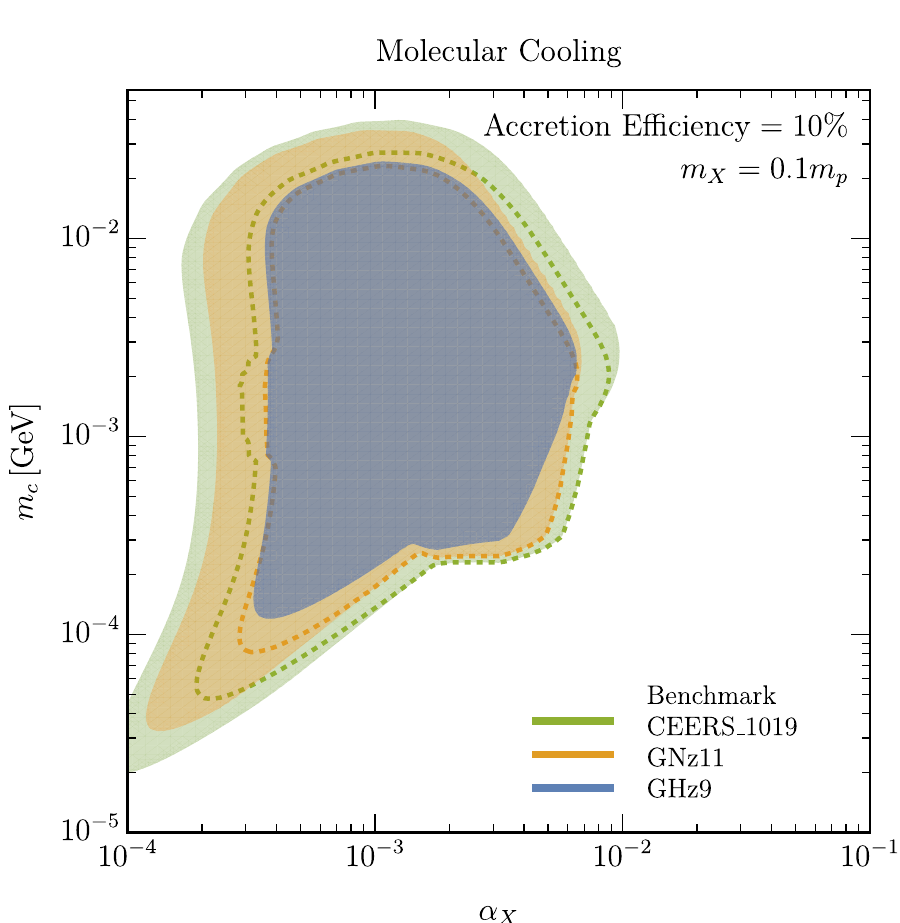}
\includegraphics[width=0.49\linewidth]{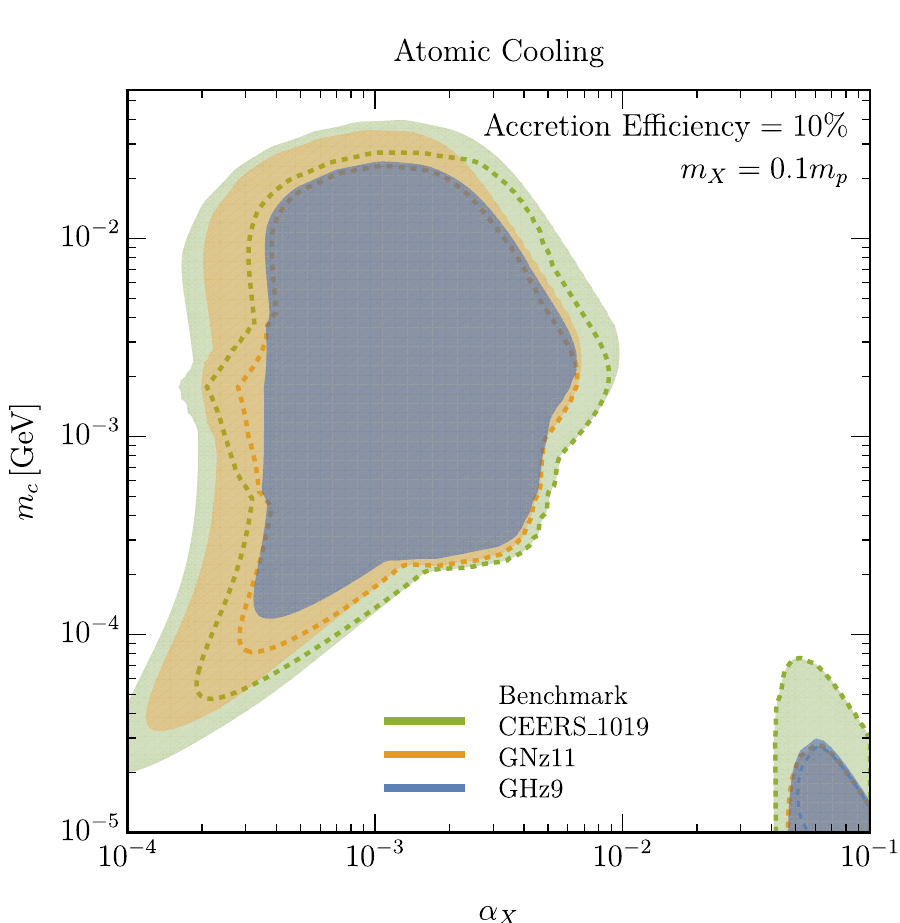}
\caption{Same as Fig. \ref{fig:allBenchmarksmXEqualsmp} except for $m_{X} > m_{p}$ (top row) and $m_{X} < m_{p}$ (bottom row) and $\eta = 0.1$}
\label{fig:allbenchmarksmXNotEqualsmp}
\end{figure}

We show similarly the allowed parameter space for $ m_{X}/m_p =1/10$ and $10$ for $\eta = 0.1$ in Fig. \ref{fig:allbenchmarksmXNotEqualsmp}. For $m_{X} > m_{p}$, the main progenitor reaches a higher virial temperature which also makes cooling inefficient for parameter space where $T_{\rm vir} \gg B_{X}/10$ and shifts the overall contours towards larger $\alpha_{X}$. For $m_{X} < m_{p}$, the virial temperature is lower, shifting the allowed parameter space to small $\alpha_{X}$. We see all the mechanisms of the previous section at work, with the ``neutral accretion nose" and the large seed regions prominent in different regions of the parameter space. 

\section{Prospects for the Future}
\label{sec:future}

Ultimately observing the distribution of black hole masses as a function of redshift would be a way of distinguishing bigger seeds from faster accretion. For dark matter we have the interesting possibility that both large seeds and super-Eddington accretion rates are possible, but in general different parameter regimes favor one over the other. The efficient accretion or larger seed masses required to explain the observations correspond to  different regions of the parameter space so if our models were the explanation for large black hole accretion, we could also learn something about the relevant parameter space. Therefore future measurements can in principle distinguish our scenario from other proposed ideas for  growing large black holes in the early universe and furthermore distinguish among different regions of  parameter space. 

In addition to distinguishing large seeds from super-Eddington accretion by measuring the number of large black holes as a function of redshift, we can  also study the UV luminosity function for large redshift black holes \cite{Mortlock_2016,2023ARA&A..61..373F}. For example,  DCBH seeds can  form  only once the galaxy becomes large enough. If black holes seeds form at or close to the observed masses and grow very little after, their overall luminosity at a given redshift will be lower compared to a much lighter BH seed that forms earlier and grows by accreting baryons to the target observation.  

Quasar proximity zones \cite{1988ApJ...327..570B, Mortlock_2016,2023ARA&A..61..373F} also depend on the amount of time  for which the quasars have been accreting. Since in our dark atoms scenario, the SMBH can grow first  by accreting DDM, the quasar proximity zones can be smaller than inferred from the mass of the SMBH.  This would be true too for large seeds. So in general we expect a smaller proximity zone. 

Neutral accretion can cause a dramatic rise in the BH mass once the BH grows large enough for its dark accretion disk to become neutral. At lower redshifts, BHs have more time to grow to reach this critical mass, and therefore a larger fraction of the DDM parameter space will experience the rapid growth of neutral accretion compared to the high-redshift SMBHs considered in this work. This will leave a clear imprint in the BH mass as a function of redshift which could be probed with more data.  especially at lower redshifts when this effect may turn on. In this late-time regime, the SMBH mass will be food-limited and hence become nearly independent of DDM parameters, assuming DDM cools into a disk in the first place.

Our scenario would fail to explain comparably large black holes at redshifts much higher than $z=10$. If such black holes were found, it might argue for scenarios where BHs grow by super-Eddington accretion within the SM in rare halos with pristine conditions \cite{Lodato:2006hw} or for primordial origin \cite{Matteri:2025vnv}, although the primordial origin of large BH seeds is constrained from CMB spectral distortions \cite{DeLuca:2025nao}. We leave the calculation of the precise redshifts and masses where dissipative dark matter cannot explain SMBH observation to future work.

Of course it could be that observations are ultimately explained by Standard Model physics alone. If so it will still be useful to have more large $z$ measurements to distinguish how this has happened.

With the handful of observations so far it is not yet possible to distinguish among our four mechanisms. 
However, future work could provide a statistically quantitative prediction for the probability of explaining  target observations within the JWST observation volume.

\section{Conclusions}
\label{sec:con}

In this work, we have developed a semi-analytical framework for the formation and growth of SMBHs in the presence of dissipative dark matter.  We start by tracking the growth of the halo that hosts the SMBH. We then evaluate the growth of the SM and dark matter disks within a galaxy  that form in the halo by tracking the amount of matter and dark matter that  cool efficiently. We then determine the amount of matter that loses enough angular momentum to end up within the accretion disk of the central SMBH. The seed BH that eventually becomes the SMBH can form from the collapse of Pop III stars as well as DDM stars. To find the seed mass of the BH formed from a DDM star we need to track the evolution of the DDM protostar formed in the DDM gas clouds. The ultimate fate of the DDM star, and the mass of a potential BH seed formed from collapse of the DDM star is found through modeling the star with Eddington $\beta$ model. These stars source seed BHs which grow through accreting both SM and DDM gas. We use the standard $\alpha$-disk prescription to model the accretion disk around the BH, tracking the ionization fraction and all contributions to the opacity, though we find the standard Thomson opacity considered in the literature approximately suffices. The steps needed for SMBH formation and their dependence on DDM parameters are  summarized in Table \ref{tab:steps}.

\begin{table}[htbp]
    \centering
    \caption{Parameter Dependence of Steps for SMBH Formation}
    \label{tab:basic}
    \small
    \setlength{\tabcolsep}{5pt}
    \renewcommand{\arraystretch}{1.3}
    \begin{tabularx}{\linewidth}{
        |>{\raggedright\arraybackslash}X
        |>{\raggedright\arraybackslash}X
        |c|c|c|}
        \hline
        \multirow{2}{*}{\textbf{Step}} &
        \multirow{2}{*}{\textbf{Condition}} &
        \multicolumn{3}{c|}{\textbf{Parameters}} \\
        \cline{3-5}
        & & $\alpha_X$ & $m_c$ & $m_X$ \\
        \hline
        Halo growth
        & No dependence on DDM parameters
        & X & X & X \\
        \hline
        DDM disk formation
        & $t_{\rm eq}, t_{\rm cool} < t_{\rm dyn}$
        & $\uparrow$ & $\downarrow$ & $\downarrow$ \\
        \hline

        DDM food supplied for BH accretion
        & Same as DDM disk formation
        & $\uparrow$ & $\downarrow$ & $\downarrow$ \\
        \hline

        \multirow{2}{=}{DDM accretion}
        & Relaxed Eddington bound
        & $\downarrow$ & $\uparrow$ & $\uparrow$ \\
        \cline{2-5}

        & Neutral Accretion
        & $\uparrow$ & $\uparrow$ & $\uparrow$ \\
        \hline

        \multirow{2}{=}{DDM BH seed formation*\\ (* seed can form from DDM or ordinary matter)}
        & DDM stars grow in atomically cooled halos
        & $\downarrow$ & $\downarrow$ & $\uparrow$ \\
        \cline{2-5}

        & Large cloud mass for protostar accretion
        & $\uparrow$ & $\uparrow$ & $\downarrow$ \\
        \hline
    \end{tabularx}
    \label{tab:steps}
\end{table}

Our analysis  currently captures only the average expected SMBH growth but not the variance. Since the anomalous observations likely have a sampling bias--that is, they likely represent the extremes of what is possible--our choice of modeling the average expected growth is a conservative one, the exceptions being the optimistic choice of the radiative efficiency $\eta  = 0.1$ and the favorable  growth of $M_{\rm supplied}$. In reality we should sample over all the variances, including halo growth, BH seed masses, growth of $M_{\rm supplied}$, radiative efficiency, and the duty cycle. We leave such an analysis for future work.

Nonetheless, our systematic framework allows us to uncover parts of the DDM  parameter space that can account for the anomalously large SMBH observations at high redshifts. Our main results for our benchmark observations are shown in Figs. \ref{fig:allBenchmarksmXEqualsmp} and \ref{fig:allbenchmarksmXNotEqualsmp}, finding that a large part of the parameter space can explain the benchmark observations. The allowed parameter space features the following different effects:
\begin{itemize}
    \item Dissipative dark matter provides another channel of accretion for the black hole. Since the BH grows exponentially, an additional contribution to the SM Eddington limited accretion helps the BH grow to the required mass. This region is shown in purple in Fig. \ref{fig:DASM}
    
    \item For $\alpha_{X} < \alpha_{\rm SM}, m_{c} > m_{e}, m_{X} > m_{p}$, the DDM Eddington bound can be relaxed compared to that of the SM , allowing for a much faster growth of the  BH seed. This region is shown in blue in Fig. \ref{fig:exampleEvolutionReducedThomsonScattering} (right) where the seed BH is assumed to come from the collapse of a Pop III star with mass $100 M_{\odot}$. This region is shown in blue in Fig. \ref{fig:exampleEvolutionReducedThomsonScattering}
    
    \item For some parts of the dark atom parameter space with large binding energy, the dark accretion disk around the BH becomes neutral, significantly relaxing the Eddington bound on accretion of dark atoms. This allows the central BH seed to grow to the required target mass. This region is shown in green in Fig. \ref{fig:MBHConstraintPlotNeutralAccretionExample}. 

    \item The dissipative sector can form BH seeds from the collapse of DDM stars that are much larger than SM BH seeds formed from collapse of Pop III stars. Starting with a large seed BH which comes from the collapse of DDM stars allows the SMBH to grow to the required mass. This region is shown in orange in Fig. \ref{fig:exampleEvolutionLargerBHSeed}.
\end{itemize}

Fig. \ref{fig:illustrationplot} shows an example of parameter space where all mechanisms contribute to grow large SMBH. The parameter dependence of each of the above mechanisms is summarized in Table \ref{tab:mechanisms}.
\begin{table}[htbp]
    \centering
    \caption{Parameter Dependence of Mechanisms for Large SMBH Formation}
    \label{tab:basic}
    \small
    \setlength{\tabcolsep}{5pt}
    \renewcommand{\arraystretch}{1.3}
    \begin{tabularx}{\linewidth}{
        |>{\raggedright\arraybackslash}X
        |>{\raggedright\arraybackslash}X
        |c|c|c|}
        \hline
        \multirow{2}{*}{\textbf{Mechanism}} &
        \multirow{2}{*}{\textbf{Condition}} &
        \multicolumn{3}{c|}{\textbf{Parameters}} \\
        \cline{3-5}
        & & $\alpha_X$ & $m_c$ & $m_X$ \\
        \hline

        Mechanism 1: Extra Food
        & Formation of large DDM galaxy
        & $\uparrow$ & $\downarrow$ & $\downarrow$ \\
        \hline

        Mechanism 2: Relaxed Eddington Bound
        & Reduced Thomson scattering cross-section
        & $\downarrow$ & $\uparrow$ & $\uparrow$ \\
        \hline

        Mechanism 3: Neutral Accretion
        & DDM has large binding energy
        & $\uparrow$ & $\uparrow$ & $\uparrow$ \\
        \hline

        \multirow{2}{=}{Mechanism 4: Large Seed Formation}
        & DDM stars grow in atomically cooled halos
        & $\downarrow$ & $\downarrow$ & $\uparrow$ \\
        \cline{2-5}

        & Large cloud mass for protostar accretion
        & $\uparrow$ & $\uparrow$ & $\downarrow$ \\
        \hline
    \end{tabularx}
    \label{tab:mechanisms}
\end{table}

Clearly, there is a lot of interesting work remaining to be done in order to determine the full range of consequences for compact objects over all $z$ and mass scales, and to determine whether DDM exists in the Universe and, if so, in which parameter regime.
\acknowledgments
We would like to thank Arushi Bodas Michael Boylan-Kolchin, Matthew Buckley, Nicolas Fernandez, Chris Fragile, Matt McQuinn, Daniel Mortlock, Julian Munoz, Sonia Paban, Wenzer Qin, Anmol Raina, Sandip Roy, Oren Slone, Neal Weiner and Huangyu Xiao for helpful conversations. LR would like to thank YITP at Kyoto University and NYU for their hospitality during the preparation of this work. AG would like to thank the Aspen Center for Physics where part of this work was performed, which is supported by NSF grant PHY-2210452. This work was supported by the GRASP initiative at Harvard University (AG). DD is supported by the James Arthur Postdoctoral Fellowship, BSF grant No. 2022287, NSF grant PHY-2514660 and the Maryland Center for Fundamental Physics, and is grateful to Harvard University, the Aspen Center for Physics, the Mainz Institute for Theoretical Physics, and the Munich Institute for Astro- and Particle Physics, where part of this work was carried out. NA is supported by
the Natural Sciences and Engineering Research Council of Canada (NSERC) and the Perimeter Institute. Research at Perimeter Institute is supported in part by the Government of Canada through the Department of Innovation, Science and Economic Development Canada and by the Province of Ontario through the Ministry of Colleges and Universities. AG acknowledges the use of Claude to make the code faster.

\appendix
\section{Dark Atom Cooling Rates}
\label{sec:appcoolingtimes}

In this work we consider dark atoms with dark protons with mass $m_{X}$, dark electrons with mass $m_{c}$, a massless dark photon with temperature $T_{d,0}$ and with an electromagnetic coupling constant $\alpha_{X}$. The binding energy of dark atoms is then given by $B_{X} = \alpha^{2}_{X} m_{c}/2$ Cooling proceeds through the lightest charged particle $m_{c}$, and the cooling processes are the same as that for SM baryons i.e. dark atoms cool through bremsstrahlung, inverse compton scattering, collisional excitation and collisional ionization of dark atoms and recombination. We make the conservative choice of not including inverse compton scattering (due to its dependence on $T_{d,0}$) as well as the subdominant process of recombination. We follow the derivations in \cite{Rosenberg:2017qia} for calculating the cooling rates of bremsstrahlung, collisional excitation and collisional ionization. Bremsstrahlung dominates at large temperatures when the gas is mostly ionized while collisional excitation and collisional ionization dominates for $T\simeq B_{X}$. We will detail the cooling rates we use in this work and refer interested readers to \cite{Rosenberg:2017qia} for further details.

We have assumed that the electrons at temperature $T$ follow the Maxwell-Boltzmann distribution
\begin{align}
    \label{eq:fe}
    f(v) = 4\pi v^{2} \left(\frac{m_{c}}{2 \pi T}\right)^{3/2} e^{-\frac{m_{c} v^{2}}{2 T}} 
\end{align}
which is used to calculate velocity averaged cross-section $\langle \sigma v\rangle$

Bremsstrahlung is the process in which a dark electron is accelerated while scattering off a dark proton, radiating away a photon in the process. The rate of cooling (energy lost per unit time per unit volume) due to bremsstrahlung is given by

\begin{align}
    \label{eq:Lbrem}
    \Lambda_{\rm brem} = x^{2} n^{2} \frac{16 \sqrt{2\pi}}{3\sqrt{3}} \frac{\alpha^{3}_{X}}{m^{2}_{c}} \sqrt{m_{c} T} 
\end{align}

where $x = \frac{n_{X,c}}{n}$ is the ionization fraction, $n$ is the total (ionized + unionized) number density of dark atoms and we have assumed the gaunt factor to be 1.

For collisional ionization, the dark electron loses energy by scattering off a dark atom ionizing it. The rate of cooling due to collisional ionization

\begin{align}
    \label{eq:LcollI}
    \Lambda_{\rm CI} = x (1-x) n^{2} \frac{\alpha^{2}_{X} m_{c}}{2} \frac{2^{7/2} \sqrt{\pi}}{m^{3/2}_{c} T^{1/2}} \int^{\infty}_{y} u e^{-u^{2}} \left(1-\frac{y^{2}}{u^{2}}\right) du
\end{align}
where $y^{2} = B_{X}/T$

Similar to collisional ionization, an electron can cool by exciting dark atoms. 

\begin{align}
    \label{eq:LcollI}
    \Lambda_{\rm CE} = x (1-x) n^{2} \Lambda_{0} \left(\frac{\alpha_{X}}{10^{-2}}\right)^{2} \left(\frac{m_{e}}{m_{c}}\right)^{1/2} \left(\frac{8.6 {\rm eV}}{T}\right)^{1/2} h(y^{2})
\end{align}
where $\Lambda_{0} = 408.17 ~ \GeV^{-1}$ and $h(y^{2})$ is a numerical integral given by
$$h(y^{2}) =  \int^{\infty}_{\frac{\sqrt{3} y}{2}} du \frac{u e^{-u^{2}}}{1+ \frac{7 y^{2}}{4 u^{2}}}\int^{x_{+}}_{x_{-}} dx \frac{1}{\left(1+ \frac{4x^{2}}{9}\right)^{6}}$$
where $x_{\pm} = \frac{u}{y}\left(1 \pm \sqrt{1-\frac{3}{4}\frac{y^{2}}{u^{2}}}\right)$

\begin{figure}
    \centering    \includegraphics{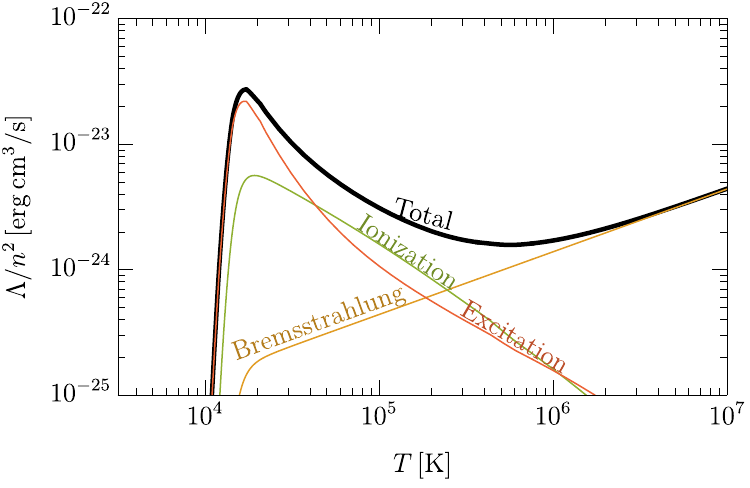}
    \caption{Individual and total cooling rate for $m_{c} = m_{e}, \alpha_{X} = \alpha_{\rm SM}$}
    \label{figapp:coolingrates}
\end{figure}

In Fig.\ref{figapp:coolingrates} we plot the individual as well as total cooling rate as well as the individual cooling rates normalized by number density squared for SM parameters $m_{c} = m_{e}, \alpha_{X} = \alpha_{\rm SM}$

\section{Evolution of the Main Progenitor}
\label{app:MPevol}

The average mass assembly history (MAH) of the main progenitor (MP) given by $\psi(z) = \langle M(z)/M_{0}\rangle$ is invariant for choice of cosmology $\mathcal{C}$ as well as choice of reference mass $M_{0}$ at redshift $z_{0}$ i.e.
\begin{align}
    \label{eq:apppsi}
    \psi(z|M_{0,r},z_{0,r},\mathcal{C}_{r}) = \psi(z'|M'_{0,t},z'_{0,t},\mathcal{C}'_{t}) 
\end{align}
where the subscript $r(t)$ corresponds to the reference (target) cosmology. This implies a relation between the target redshift as a function of the reference redshift i.e. $z' = g(z)$ which can be solved for by equating the universal time defined in Eq.~\ref{eq:omega} in the reference and target cosmology (i.e. $\omega(z,M_{0,r},z_{0,r}) = \omega(z',M'_{0,t},z'_{0,t})$). We rewrite the universal time $\tilde{\omega}$ below for convenience 
\begin{align}
    \label{eq:appomega}
    \tilde{\omega}(z| M, M_{0}, z_{0}) = \frac{\delta_{c}(z)-\delta_{c}(z_{0})}{\left(S(M)- S(M_{0})\right)^{1/2}} G^{\gamma}(M, M_{0} ,z_{0})
\end{align}
See \cite{2014MNRAS.445.1713V} for the perturbing function $G^{\gamma}(M,M_{0},z_{0})$ needed to fit the data from N-body simulations.

The calculation of $\tilde{\omega}(z)$ depends on the exact target cosmology we choose. The target cosmology used in our work is $\Lambda$CDM with the cosmological parameters fixed to be the best-fit cosmological parameters given by Planck \cite{Planck:2018vyg}. The linear matter power spectrum associated with the target cosmology then allows us to calculate $S(M)$ (see Eq.~\ref{eq:S}) as well as the critical overdensity at which the perturbation is considered collapsed given by
\begin{align}
    \label{eq:deltac}
    \delta_{c}(z) &= \frac{1.686}{D(z)},\\
    D(a = \frac{1}{1+z}) &= K\frac{\left(\Omega_{\Lambda} a^{3} + \Omega_{m}\right)^{1/2}}{a^{3/2}} \int da \frac{a^{3/2}}{\left(\Omega_{\Lambda} a^{3} + \Omega_{m}\right)^{3/2}} 
\end{align}
where $K$ is a constant to ensure $D(z = 0) = 1$.

If we know $\psi(\tilde{\omega})$ for a reference cosmology, we can then calculate the average MAH for our target cosmology. This has been done in \cite{2014MNRAS.445.1713V} by instead fitting data from N-body simulations to get the inverse function $\tilde{\omega_{r}}(\psi)$
\begin{align}
    \label{eq:F}
    \tilde{\omega}_{r}(\psi) \equiv \mathcal{F}(\psi) = a_{1}\left(1-a_{2} \log \psi\right)^{a_{3}}(1-\psi^{a_{4}})^{a_{5}}
\end{align}
with the average MAH of the MP given by the best-fit parameters $(a_{1} = 3.295, a_{2} = 0.198, a_{3} = 0.754, a_{4} = 0.090, a_{5} = 0.442)$. Then by numerically solving $\omega_{t}(\psi,z) = F(\psi)$ for a given $z$ we can reconstruct $\psi(z)$ for our target cosmology.

\section{Accretion Disk Details}
\label{app:accretionDiskDetails}
The $\alpha-$disk model is a system of equations that describe the conservation of energy, momentum, and angular momentum of infalling gas around a BH, coupled by equations for radiative heating and cooling, hydrostatic equilibrium, and expressions specifying how the gas equation of state, opacity, viscosity, and ionization fraction (via the Hummer-Mihalas formalism \cite{hummer1988equation,hubeny1994nlte,hubeny2014theory}) depend on temperature, density, and pressure. The full system of equations can be found in App.\,\ref{app:alphadisk}.

Having considered the gas accumulation near the central region, we now consider how the gas is accumulated onto the black hole. The viscosity, or friction between adjacent layers of gas in the disk, causes particle angular momentum loss and hence is the source of accretion onto the BH \cite{kato2008black}. The $\alpha-$disk model assumes the $r-\phi$ (radial and azimuthal) component of the shear stress tensor is proportional to the pressure of the disk with proportionality constant $\alpha$, hereafter denoted by $\alpha_{\rm visc}$. Calibration of $\alpha_{\rm visc}$ from observations of astrophysical accretion disks and MHD simulations suggest $\alpha_{\rm visc} \sim 0.05-0.5$ \cite{King:2007cu}, though its actual value only weakly affects the maximum $\dot{M}_{\rm BH}$. 
\footnote{The surface temperature and, to a  lesser extent the gas density, control the ionization fraction. The former is independent of $\alpha_{\rm visc}$ and the latter only  weakly depends on it. Moreover, we calibrate the maximum $H/R$ to a SM disk with $\dot{M}_{\rm BH,acc} = L_{\rm Edd}/\eta$, which further reduces any minute dependence of Eq.\,\eqref{eq:HoverR} on $\alpha_{\rm visc}$.}

Taking as inputs the mass of the BH, $M_{\rm BH}$, the accretion rate, $\dot{M}_{\rm BH,acc} = (1-\eta)^
{-1}\dot{M}_{\rm BH}$, and the viscosity parameter $\alpha_{\rm visc}$ the $\alpha-$disk model self-consistently solves at any given $R$ for the central (equatorial) temperature of the disk, $T_c$, gas density, $\rho$, pressure, $p$, opacity, $\kappa$, optical depth, $\tau$, sound speed, $c_s$, height, $H$, angular velocity, $\Omega_{\rm AD}$, surface density, $\Sigma$, viscosity, $\nu$, and gas inflow speed, $v_R$. Quantities derived from these parameters, such as the surface temperature, $T_s(R)$, are therefore also determined. 

A crucial derived quantity is the opacity at the surface, $\kappa_s \equiv \kappa(T_s(R),\rho(R))$, which is a function of $T_s$ and $\rho$. $\kappa_s$, the cross-section per unit mass at the disk surface, quantifies how powerful the radiation pressure is on  accreting DDM, and hence controls the maximum accretion rate. This can be seen from Eq.\,\eqref{eq:maxBHLuminosity}, where a smaller $\kappa_s$ (i.e. cross-section), leads to a larger $L_{\rm BH,max}$. 

For DDM, Eq.\,\eqref{eq:maxBHLuminosity} is challenging to work with because $\kappa_s$ can be position dependent since the DDM may transition from being ionized to neutral at different locations in the disk, preventing the surface integral from being neatly evaluated by Gauss's theorem as in Eq.\,\eqref{eq:eddingontLuminosity}. 
Nevertheless, the effect of radiation pressure on the accreting material is already encoded within the $\alpha-$disk model through the equation of hydrostatic equilibrium, which sets the scale height of the disk,
\begin{align}
    \label{eq:HoverR}
    \frac{H}{R} \simeq \frac{3}{4}\frac{\kappa_s}{\kappa_{T}}\frac{\dot{M}_{\rm BH, acc}}{L_{\rm Edd}}\left(1 -\sqrt{\frac{3R_s}{R}}\right) \frac{R_s}{R} \qquad (R > R_{\rm ISCO} = 3R_s) \,. 
\end{align}
Eq.\,\eqref{eq:HoverR} is a good approximation when the radiation pressure dominates over gas pressure, which will always be the case near the ISCO of BHs that are accreting at the maximum allowed by radiation pressure, as discussed more in Appendix \ref{app:DiskHeight}.
Here, $\kappa_T = \sigma_T/m_p \simeq 0.4 \, \rm cm^2/g$ is the  Thomson opacity and $L_{\rm Edd}$ the  Eddington luminosity given in Eq.\,\eqref{eq:eddingontLuminosity}.
Eq.\,\eqref{eq:HoverR} shows the connection between the aspect ratio of the disk, the accretion rate, and the opacity: a large $\dot{M}_{\rm BH, acc}$ increases the radiation pressure which causes the disk to puff up and become spherical ($H \rightarrow R$). Conversely, a small $\kappa_s$ reduces the radiation pressure so that the gravitational pull of the BH is strong enough to maintain a thin disk $(H < R)$.   $H \sim R$ therefore demarcates the boundary when radiation pressure is strong enough to disrupt the disk and halt accretion. For example, for a standard accretion disk of protons and electrons, $\kappa_s = \kappa_T$,  the maximum accretion rate is $\dot{M}_{\rm BH, acc} = L_{\rm Edd}/\eta$ (see Eqns.\,\eqref{eq:bhLuminosityvsAccretion}-\eqref{eq:eddingontLuminosity}), and hence  Eq.\, \eqref{eq:HoverR} indicates $(H/R)_{\rm max} \simeq 0.37(\eta/0.1)^{-1}$, which occurs at $R = 2.25 R_{\rm ISCO}$.
For accretion disks made of DDM -- which generally have $\kappa_s\neq \kappa_T$ -- we determine the maximum $\dot{M}_{\rm BH,acc}$ by demanding $H/R <  (H/R)_{\rm max}$.

\begin{figure}
\centering   
\includegraphics[width=0.49\linewidth]{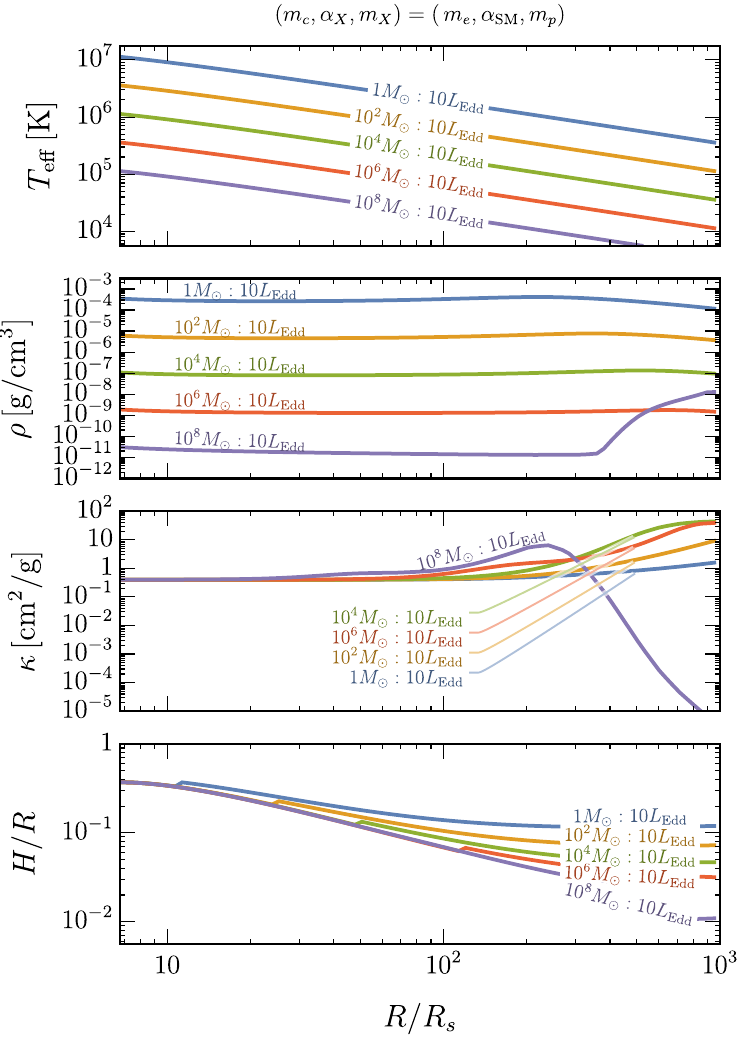}
\includegraphics[width=0.49\linewidth]{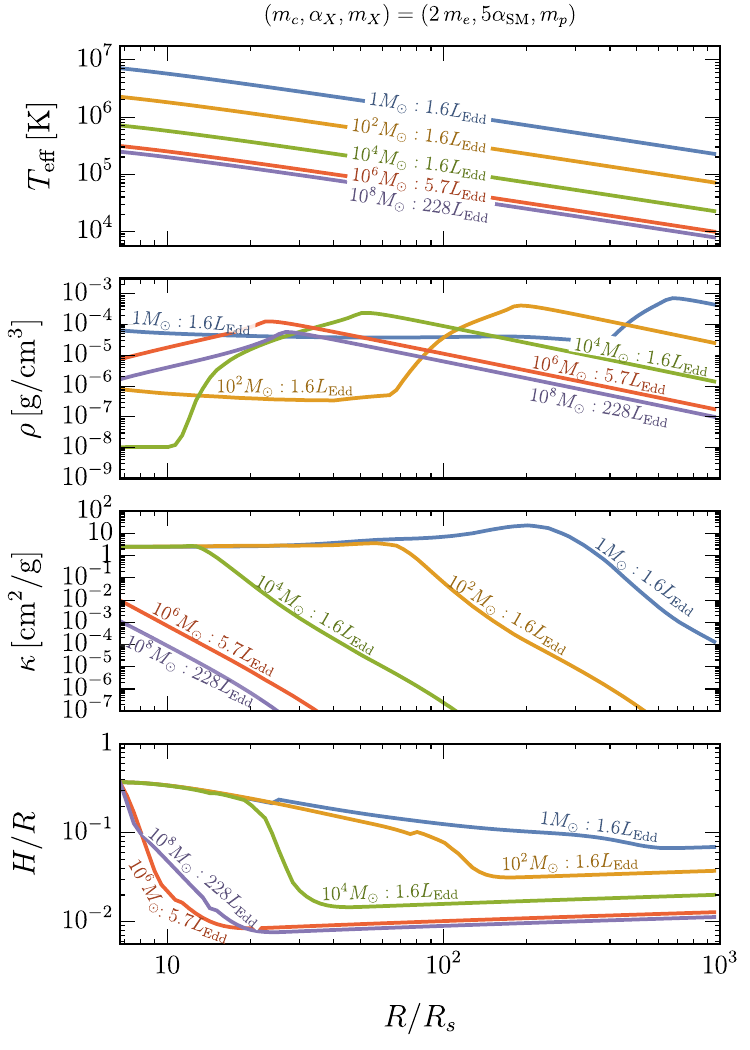}
\caption{Profile of the surface temperature, $T_{\rm eff}$, peak density, $\rho$, opacity $\kappa(\rho,T_{\rm eff})$, and aspect ratio, $H/R$, of the accretion disk as a function of the disk radius in units of the BH Schwarzschild radius, $R_s$. Each colored contour corresponds to a particular BH mass from $1 - 10^8 M_{\odot}$ and an accretion rate, which is determined by demanding the maximum $H/R \simeq 0.37$ (see Eq.\,\eqref{eq:HoverR}, as can be seen by the bottom panels. The left panels correspond to a SM accretion disk while the right panels correspond to a DDM accretion disk with $\alpha_X = 5\alpha_{\rm SM}$, $m_c = 2 m_e$, and $m_X = m_p$. For large BH masses, $T_{\rm eff}$ drops so that the disk can be neutral, thereby reducing the radiation pressure and allowing for large $\dot{M}_{\rm BH,acc}$, as shown by the red and purple contours in the DDM panel.}
\label{fig:radialProfileComparisonPlot}
\end{figure}

\begin{figure}
\centering   
\includegraphics[width=0.49\linewidth]{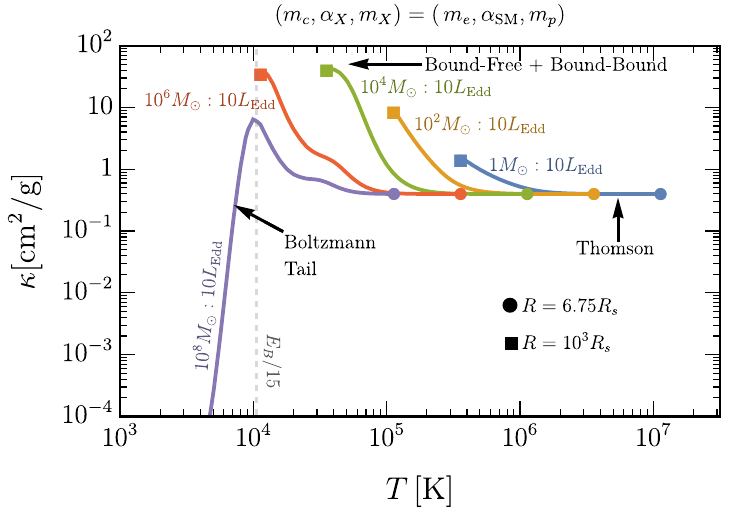}
\includegraphics[width=0.49\linewidth]{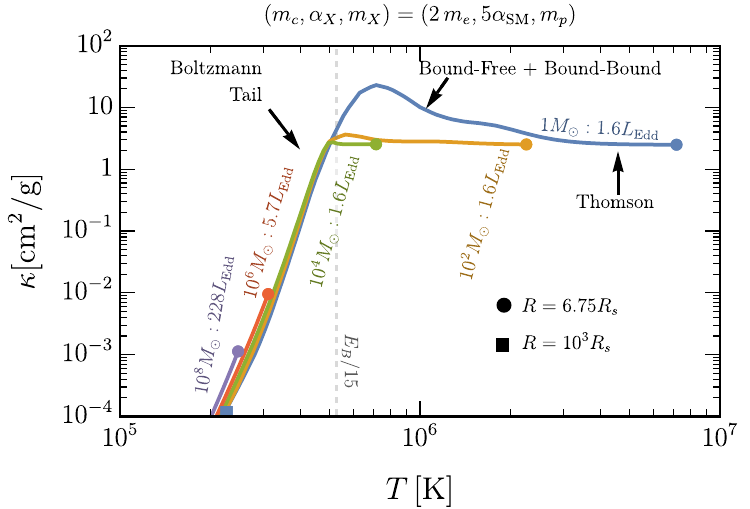}
\caption{Surface opacity vs surface temperature of the accretion disks associated with the left and right panels of Fig.\,\ref{fig:radialProfileComparisonPlot}. The curves are constructed by plotting $\left\{T(R), \kappa(R)\right\}$ for $R$ from $6.75R_s$ (demarcated by the circular point) to $10^3 R_s$ (demarcated by the square point). At high temperatures ($T \gg E_B)$, the Rosseland opacity is dominated by the Thomson cross-section and is independent of temperature or density. At intermediate temperatures ($E_B/10 \lesssim T \lesssim E_B$), bound-free and bound-bound interactions increase the opacity as shown by the large peak. At low temperatures ($T \ll E_B/10$), most of the DDM is neutral and the opacity is Boltzmann suppressed. For heavy BH masses in the DDM example of the right panel, the surface temperature and densities can be sufficiently low that the disk is highly neutral even near the ISCO.}
\label{fig:opacityComparisonPlot}
\end{figure}
This is accomplished for an arbitrary $(m_c,\alpha_X,m_X,M_{\rm BH})$ as follows: first, we generate an opacity lookup table for the DDM, computing the Rosseland mean opacity $\kappa$
as a function of $T,\rho,\alpha_X, m_c$ and $m_X$. The Rosseland mean opacity -- a weighted average of the opacity over photon frequencies -- is the relevant quantity that enters the radiation transport equation used in the $\alpha-$disk model.
As discussed in Appendix \ref{app:opacities}, the opacity incorporates dark photon interactions from their scattering and absorption with unbound dark electrons (dark Thomson scattering and inverse Bremsstrahlung), and  absorption by neutral DDM (bound-bound and bound-free absorption). Importantly, $\kappa$ decreases exponentially for temperatures well below the DDM binding energy, $T \ll \frac{1}{2} \alpha_X^2 m_c$, due to the decrease in the ionization fraction as shown in Fig.\,\ref{fig:opacityComparisonPlot}. Next, for a given $(m_c,\alpha_X,m_X,M_{\rm BH})$, we solve the $\alpha-$disk equations with a guess input $\dot{M}_{\rm BH,acc}$, and check if $H/R <  (H/R)_{\rm max}$, which typically occurs at  $R = 2.25R_{\rm ISCO}$. If $H/R$ is less (greater) than $(H/R)_{\rm max}$, we increase (decrease) the input $\dot{M}_{\rm BH,acc}$ and repeatedly re-solve the $\alpha-$disk equations until we relax to the $\dot{M}_{\rm BH,acc}$ that fixes $H/R = (H/R)_{\rm max}$. Finally, the process is repeated for different $M_{\rm BH}$. 

\section{Solving Black Hole Accretion Disk Equations}
\label{app:alphadisk}
The $\alpha-$disk model takes as inputs a black hole mass $M_{\rm BH}$, black hole accretion rate $\dot M_{\rm BH,acc}$, viscosity parameter $\alpha_{\rm visc}$, and disk radius $r$. Supplemented with how the opacity, $\kappa$, depends on temperature, density, and $\alpha_X,m_c,m_X$ (see App.\,\ref{app:opacities}), it self-consistently solves for the following  parameters at a fixed radius $r$: the angular velocity, $\Omega_{\rm AD}$, surface density, $\Sigma$, viscosity, $\nu$, and gas inflow speed, $v_r$, plus the vertical profile of the temperature, $T$, gas density, $\rho$, and pressure, $P$. Other disk properties can be derived from these quantities, such as the sound speed $c_s$, opacity, $\kappa$, optical depth, $\tau$, and disk height, $H$ (defined at every $r$ as the point when $\rho$ and $\tau = 0$). The $\alpha-$disk equations are  \cite{shakura1973black,kato2008black,suleimanov2007thickness}: 

\begin{enumerate}
    \item \textbf{Mass conservation}
    \begin{align}
        \frac{dM_{\rm BH,acc}}{dt} &=  \frac{1}{1-\eta} \frac{dM_{\rm BH}}{dt} = -2\pi r v_r \Sigma \\
        \label{eq:sigmaDef}
        \Sigma &\equiv \int_{-H}^H \rho(z) dz \approx \underbrace{2 \rho(T_c) H}_{\text{one-scale approx.}}  
    \end{align}

    \item \textbf{Momentum conservation}
    \begin{align}
        \Omega_{\rm AD} = \sqrt{\frac{GM_{\rm BH}}{R^3}}
    \end{align}

    \item \textbf{Angular momentum conservation}
    \begin{align}
        \label{eq:angMomentumConservationDef}
        \nu_{\rm visc} \Sigma &= \frac{dM_{\rm BH, acc}}{dt} \frac{1}{3\pi} \left(1 - \sqrt{\frac{R_{\text{in}}}{R}}\right)
        \\
        R_{\rm in} &\simeq 3 R_s = 6 G M_{\rm BH}
    \end{align}
    \item \textbf{Equation of State}
    \begin{align}
        P = P_{\rm gas} + P_{\rm rad} =\frac{2 \rho}{m_X} T + \frac{4 \sigma_B}{3} T^4
    \end{align}
     \item \textbf{Rosseland Opacity}
    \begin{align}
    \label{eq:OpacitiesAlphaDisk}
        \kappa_R^{-1} &= \frac{\int_0^\infty (\kappa_{\nu,\rm FF}  + \kappa_{\nu,\rm T} + \kappa_{\nu, \rm BF} + \kappa_{\nu,\rm BB})^{-1}\frac{dB_\nu}{dT} d\nu}{\int_0^\infty  \frac{dB_\nu}{dT} d\nu} \\
        \frac{dB_\nu}{dT} &= \frac{2}{(2\pi)^3}T^3 \frac{x^4 e^x}{(e^x-1)^2} \quad x \equiv (2\pi\nu)/T
    \end{align}

    \item \textbf{Viscosity}
    \begin{align}
    \label{eq:viscosityDef}
        \nu_{\rm visc}  = \frac{2}{3} \alpha_{\rm visc} \frac{P}{\rho} \frac{1}{\Omega_{\rm AD}} 
    \end{align}
    \item \textbf{Heating and cooling}
    \begin{align}
    \label{eq:alphaDiskDissipation}
    Q(z) - &Q(z=0) = \int_{0}^z \frac{3}{2} \Omega_{\rm AD} \alpha_{\rm visc} P(z') dz' \underbrace{\approx \frac{3}{2} \Omega_{\rm AD} \alpha_{\rm visc} P(T_c) H}_{\text{one-scale approx.}}
    \\
    \text{Boundary Conditions: }&Q(z=0) = 0 
     \label{eq:alphaDiskDissipationBoundaryConditions}
    \\
    &Q(z=H) \equiv T_{\rm eff}^4 = \underbrace{\frac{3}{8\pi \sigma_{B}} \Omega^2_{\rm ad}\frac{dM_{\rm BH, acc}}{dt} \left(1-\sqrt{\frac{R_{\rm in}}{R}} \right)}_{\text{Inserting Eqns.}\,\eqref{eq:sigmaDef},\eqref{eq:angMomentumConservationDef},\eqref{eq:viscosityDef} \text{into} \eqref{eq:alphaDiskDissipation}} 
    \nonumber 
    \end{align}
    \item \textbf{Radiative Transfer}
    \begin{align}
    \label{eq:alphaDiskRadiativeTransfer}
        &P_{\rm rad}(z) -P_{\rm rad}(z=H) =  \int_{z}^H \kappa_R(z') \rho(z') Q(z')  dz'  \approx \underbrace{\kappa_R(T_c,\rho_c)\rho(T_c)T_{\rm eff}^4 H}_{\text{one-scale approx.}}
        \\
       &\text{Boundary Conditions: }P_{\rm rad}(z=H) = \frac{2 \sigma_{B}}{3}T_{\rm eff}^4 
        \\
        \label{eq:tauOneScale}
       &\tau(z) \equiv \int_z^H \kappa_R(z') \rho(z') dz' \approx \underbrace{\kappa_R(T_c,\rho_c)\rho(T_c) H}_{\text{one-scale approx.}} 
    \end{align}
    \item \textbf{Hydrostatic Equilibrium}
    \begin{align}
    \label{eq:alphaDiskHydrostaticEquilibrium}
        &P(z) - P(z=H) =  - \int_{z}^H \rho(z') g_{z'} dz' \simeq \underbrace{  \int_z^H \rho(z') \Omega^2_{\rm ad}  z' dz'}_{\text{Keplerian approx.}} \approx \underbrace{ \vphantom{\int_0^H}\rho(T_c) \Omega^2_{\rm ad} H^2}_{\text{one-scale approx.}}
        \\
        &\text{Boundary Conditions: }P(z=H) = P_{\rm gas}(z=H)+ P_{\rm rad}(z=H) = P_{\rm rad}(z=H)
    \end{align}
\end{enumerate}

In the one-scale approximation, the $\alpha-$disk equations  can be reduced to a system of just two equations for the mass density, $\rho$, and the central temperature, $T_c$, of the disk
\begin{align}
    \frac{
\frac{32}{9}\,\sigma_B T_c^4
}{
\alpha_{\rm visc}\kappa(\rho, T_c)\,
\left(
\frac{2  \rho T_c}{m_X}
+
\frac{4}{3}T_c^4
\right)^2
}
&=
\sqrt{\frac{R^3}{GM}}
\\
\frac{1}{4\pi}
\frac{dM_{\rm BH,acc}}{dt}\left(1-\sqrt{\frac{R_{\rm{in}}}{R}}\right)
\left(\frac{GM}{R^3}\right)
&=
\alpha_{\rm visc}
\left(
\frac{
\frac{2\rho T}{m_X}
+
\frac{4}{3}T_c^4
}{
\rho
}
\right)^{3/2}
\rho \, .
\end{align}
In the limit where the radiation pressure is greater than the gas pressure $(\frac{4}{3}T_c^4 \gg \frac{2 \rho T_c}{m_X})$ -- as will generally be the case in radiation-limited accretion -- $\rho$ and $T_c$ can be solved analytically, as given in Eq.\,\eqref{eq:approxRho}.

The harmonically-weighted frequency-averaged opacity in Eq.\,\eqref{eq:OpacitiesAlphaDisk} is known as the Rosseland Mean Opacity, which is the relevant expression used in radiative transport \cite{mihalas1978stellar,kato2008black}. The functional dependence of $\kappa_\nu$ on $\alpha_X,m_c,m_X$ and $\rho$ is given in Table \ref{tab:opacityTable}, and described in more detail in the following section.

\section{Dark Atom Opacities}
\label{app:opacities}
Opacity quantifies the amount of attenuation or absorption of light through a material. If $\Gamma_{A_i}(\nu)$ ($\Gamma_{S_i}(\nu)$) is the absorption (scattering) rate of a dark photon of frequency $\nu$ with species $i$, then the opacity of a material of mass density $\rho$, is \cite{mihalas1978stellar}, 
\begin{align}
    \label{eq:opacityDef1}
    \kappa_\nu &= \frac{1}{\rho} \left[\sum_{ \text{absorber }i} \Gamma_{A_i}(\nu) + \sum_{ \text{scatterer }i} \Gamma_{S_i}(\nu) \right] 
    \\
    \label{eq:opacityDef2}
    &= \frac{1}{\rho} \left[\sum_{ \text{absorber }i} n_{A_i} \sigma_{A_i}(\nu)\left(1 - \exp{(-2\pi \nu/T)}\right) + \sum_{ \text{scatterer }i} n_{S_i} \sigma_{S_i}(\nu) \right] \, .
\end{align}
In Eq.\,\eqref{eq:opacityDef2}, we write the rates in terms of the dark photon cross-section, $\sigma$, with the absorber or scatterer of number density $n$, and the stimulated emission correction factor for absorption \cite{mihalas1978stellar}. 

We include the following opacities and their dependence on $\alpha_X,m_c,m_X$ in
\begin{table}[h!]
    \small
    \centering
    \begin{tabular}{|l|c|}
    \hline
    Opacity  & Value
    \\
    \hline
    \rule{0pt}{4ex}
       $\kappa_{\nu,\rm FF}$  \footnotesize{\text{(Free-Free Absorption)}} & $\left(1 - e^{-2\pi \nu/T}\right)\dfrac{ n_c^2}{\rho} \left(\dfrac{4}{3(2\pi)^{1/2}} \dfrac{\alpha_X^3 Z^2}{(3m_c T)^{1/2} m_c \nu^3} \right)g_{\rm FF}$   
       \rule[-3ex]{0pt}{0pt}
        \\
       \hline
       \rule{0pt}{4ex}
       $\kappa_{\nu,\rm T}$   \footnotesize{\text{(Thomson Scattering)}} & 
       $\dfrac{n_c}{\rho}\left(\dfrac{8 \pi}{3}\dfrac{\alpha_X^2}{ m_c^2} \right)$
         \rule[-3ex]{0pt}{0pt}
       \\ 
       \hline
       \rule{0pt}{4ex}
       $\kappa_{\nu,\rm BF}$   \footnotesize{\text{(Bound-Free Absorption)}} & 
       $\left(1 - e^{-2\pi \nu/T}\right)\dfrac{n_{X_i}}{\rho}\left(\dfrac{8 \pi}{3\sqrt{3}}\dfrac{1}{i^5}\dfrac{\alpha_X^5 Z^4 m_c}{ (2\pi \nu)^3} \right)\Theta\left(2 \pi \nu - \dfrac{\alpha_X^2 m_c}{2i^2}\right)g_{\rm BF}$
         \rule[-3ex]{0pt}{0pt}
       \\ 
       \hline
       \rule{0pt}{4ex}
       $\kappa_{\nu, \rm BB}$   \footnotesize{\text{(Bound-Bound Absorption)}} & 
       $\left(1 - e^{-2\pi \nu/T}\right)\dfrac{n_{X_i}}{\rho}\left(\dfrac{8 \pi}{3}\dfrac{\alpha_X^2}{ m_c^2} \dfrac{f_{ij}(2\pi \nu)^4 }{((2\pi \nu)^2-\omega_{ij}^2)^2 + \gamma_{ij}^2(2\pi \nu)^2}\right)$
         \rule[-3ex]{0pt}{0pt}
       \\ 
       \hline
    \end{tabular}
    \caption{List of opacities and their dependence on DDM parameters, $\alpha_X, m_c, m_X$.}
    \label{tab:opacityTable}
\end{table}
Table \ref{tab:opacityTable}. Here, $n_c = n_0x$, is the number density of dark electrons, where $n_0 = n_{X} + n_{\rm DDM}\simeq \rho/m_X$ is the total number density of dark protons and neutral dissipative dark matter, and $x$ the ionization fraction. We assume local charge neutrality so that $n_X = n_c$ everywhere in space. Likewise, $n_{X_i} = (1-x)n_0 \times f(i)$, is the number density of neutral dark atoms in energy level $i$ whose population fraction is $f(i)$. $Z =1$ is the charge of the dark proton, and $g_{\rm FF}$ and $g_{\rm BF}$ are the free-free and bound-free Gaunt factors given by
\cite{rybicki2024radiative,radiative_processes_phy642} 
\begin{align}
    g_{\rm FF} \approx 
    \begin{cases}
        \frac{\sqrt{3}}{\pi} \ln\left(\frac{4}{\gamma} \frac{T}{2\pi \nu} \times \text{Min}\left\{1, \sqrt{\frac{T}{\frac{Z^2}{2}\alpha_X^2 m_c \gamma^3}} \right\} \right) \quad & T \geq 2 \pi \nu
        \\
        \sqrt{\frac{3}{\pi}}\sqrt{\frac{T}{2\pi \nu}} \quad & T < 2 \pi \nu
    \end{cases}
\end{align}
where $\gamma \simeq 0.57721$ is the Euler-Mascheroni constant, and 
\cite{1935MNRAS..96...77M,mihalas1978stellar} 
\begin{align}
    g_{\rm BF} \sim 1- 0.3456{\left(\frac{2 \pi \nu}{\frac{1}{2} \alpha_X^2 m_c} \right)^{1/3}} \left(\frac{\frac{1}{2 i^2} \alpha_X^2 m_c }{2 \pi \nu} -\frac{1}{2}\right) \, .
\end{align}
In the bound-bound opacity, the transition energy between energy levels $i\rightarrow j$ is 
\begin{align}
    \label{eq:oscillatorStrength}
    \omega_{ij} = \frac{1}{2}\alpha_X^2 m_c \left(\frac{1}{i^2} - \frac{1}{j^2}\right) \, ,
\end{align}
which has an associated `oscillator strength' \cite{mihalas1978stellar}
\begin{align}
    f_{ij} = \frac{32}{3\pi \sqrt{3}}\left(\frac{1}{i^2}-\frac{1}{j^2}\right)^{-3} \frac{1}{i^5 j^3}
\end{align}
and damping factor \cite{mihalas1978stellar}
\begin{align}
    \gamma_{ij} = \frac{2}{3} \frac{\alpha_X \omega_{ij}^2}{m_c} \, .
\end{align}
The ionization fraction $x$, and the energy-level fraction, $f(i)$, are determined self-consistently by the method of Hummer-Mihalas \cite{hummer1988equation, hubeny2014theory}, an extension of the usual Saha equation. This is because the Saha equation does not accurately capture the relative ionization state of the gas when it is partially ionized since the partition function formally diverges, making occupation probabilities dependent on \textit{when} the partition function is cutoff \cite{hubeny2014theory}. Inglis and Teller \cite{1939ApJ....90..439I} realized this and argued that in a partially ionized gas, the electric fields generated by the charged constituents generate Stark-broadening in nearby neutral atoms, causing adjacent energy levels in the atom to overlap at quantum number $i_{\rm cutoff}$, which naturally defines the continuum and hence the cutoff state in the partition function. Hummer-Mihalas \cite{hummer1988equation} sharpened the criteria on how plasma interactions affect bound states in a gas, assigning number density and temperature-dependent occupation weights, $w(i)$, to the atomic state $i$ that smoothly go to zero for large $i$, signifying dissolution of those atomic states into the continuum \cite{hubeny2014theory}. These weights, $w(i)$, simply modify the partition function and hence relative population of atomic states,
\begin{align}
    Z_{\rm HM} &= \sum_{i=1}^\infty w(i) g(i) e^{- \omega_{1i}/T}
    \\
    f(i) &= \frac{g(i) w(i)  e^{- \omega_{1i}/T}}{Z_{\rm HM}}
\end{align}
where $g(i) = 2i^2$ is the degeneracy of energy level $i$, $\omega_{1i}$  its energy relative to the ground state as given in Eq.\,\eqref{eq:oscillatorStrength}, and the occupation weights \cite{hummer1988equation,hubeny1994nlte,hubeny2014theory} are given by
\begin{align}
    w(i) &\simeq \frac{F}{1+F}
    \\
    F &\simeq \frac{0.1408(1+a)^{3.15} \beta_c^3}{1 + 0.1285(1+a)^{3.15} \beta_c^{3/2}}
    \\
    a &= \frac{(\frac{4}{3} \pi n_c)^{-1/3}}{\lambda_{\rm Debye}} \simeq 0.09 \left(\frac{\alpha_X}{\alpha_{\rm SM}}\right)^{1/2}\left(\frac{n_c}{1 \, \rm cm^{-3}}\right)^{1/6} \left(\frac{T}{1 \, \rm K} \right)^{-1/2}
    \\
    \beta_c &\simeq 8.3\times 10^{14} \left(\frac{n_c}{1 \, {\rm cm^{-3}}} \right)^{-2/3} \left(\frac{\alpha_X m_c}{\alpha_{\rm SM} m_e} \right)^2 \frac{1}{i^4} \times \text{Min}\left\{1,\frac{16}{3}\frac{i}{(i+1)^2} \right\} \,.
\end{align}
Likewise, the ionization fraction, $x$, is determined from the usual equilibrium balance equation \cite{rybicki2024radiative}, giving the modified Saha equation 
\begin{align}
        \frac{n_cn_X}{n_{\rm DDM}} \equiv \frac{x^2}{1-x}n_0 =\frac{g_c}{Z_{\rm HM}} \frac{\exp({-\frac{1}{2}\alpha_X^2 m_c/T})}{\lambda_T^3} \, ,
\end{align}
where $g_c =2$ is number of degrees of freedom of a dark electron, $\lambda_T = (2 \pi/m_cT)^{1/2}$ is the thermal de Broglie wavelength, and $n_{\rm DDM}$ is the density of the neutral dissipative dark matter states.

Using the formalism above, we generate a lookup table of the Rosseland mean opacity, Eq.\,\eqref{eq:OpacitiesAlphaDisk}, for  arbitrary $T,\rho,\alpha_X,m_c$ and $m_X$ in order to compute the properties of a DDM disk using the $\alpha-$disk model (see App. \ref{app:alphadisk}).

\section{Disk Height and the Eddington Limit}
\label{app:DiskHeight}
As discussed in Sec.\,\ref{sec:bhacc}, the balance between disk pressure and gravity sets the scale height, $H$, of the disk at radius $R$; hence $H$ is directly related to the Eddington limit. Once $H(R)$ becomes close to $R$, the disk begins to puff up, or `spherize' \cite{shakura1973black}, signifying the turning point when radiation pressure begins to dominate over gravity - the Eddington limit. For a disk made of Standard Model protons and electrons, the maximum accretion rate $L_{\rm Edd}/\eta$ corresponds to a maximum aspect ratio $H(R)/R = 0.44(12\eta)^{-1}$ at $R = 6.75 R_{s}$. In contrast, for a disk composed of dissipative dark matter, the accretion rate when the aspect ratio reaches $0.44(12\eta)^{-1}$ is not necessarily $L_{\rm Edd}/\eta$ because the opacity of a dissipative DM disk can strongly differ from the typically assumed Thomson (electron scattering) opacity of a fully ionized electron and proton plasma. Indeed, the dissipative DM can become neutral at some position $(R,z)$ which alters the radiation pressure on the accreting matter. In this section, we incorporate all these effects to determine the scale height of the disk, and hence maximum accretion rate.

The three relevant equations are that of hydrostatic equilibrium Eq.\,\eqref{eq:alphaDiskHydrostaticEquilibrium}, together with radiative transfer, \eqref{eq:alphaDiskRadiativeTransfer}, and energy dissipation \eqref{eq:alphaDiskDissipation}. These equations can be written as set of coupled dimensionless differential equations,
\begin{align}
    \label{eq:dimensionlessDissipation}
    \frac{dq}{d\xi} &= \alpha_{\rm visc} (\Pi_{\rm rad} + \Pi_{\rm gas})\frac{H}{R_s} \sqrt\frac{1}{2r^3} 
    \\
    \label{eq:dimensionlessGasPressure}
    \frac{d\Pi_{\rm gas}}{d\xi} &= - \left(\frac{d\Pi_{\rm rad}}{d\xi} + \left(\frac{H}{H_{\rm gas}}\right)^2\frac{\Pi_{\rm gas}}{(\Pi_{\rm rad}/2)^{1/4}}\xi \right)
    \\
    \label{eq:dimensionlessRadPressure}
    \frac{d\Pi_{\rm rad}}{d\xi} &= -\frac{H H_{\rm rad}}{H_{\rm gas}^2} \frac{\Pi_{\rm gas}}{(\Pi_{\rm rad}/2)^{1/4}}q  \, 
\end{align}
where $\xi \equiv z/H$, $r \equiv R/R_s$, $q \equiv Q/Q_0$, $\Pi_{\rm rad} \equiv P_{\rm rad}/(\frac{2}{3} Q_0)$, and $\Pi_{\rm gas} \equiv P_{\rm gas}/(\frac{2}{3} Q_0)$ are dimensionless versions of scale height, radius, flux, radiation pressure, and gas pressure, respectively. The dimensionful parameters above are
\begin{align}
    Q_0 &\equiv T_{\rm eff}^4 = (3/8\pi) \Omega^2_{\rm ad} \dot{M}_{\rm BH,acc}(1-\sqrt{R_{\rm in}/R})
    \\
    H_{\rm gas} &\equiv R_s \sqrt{\frac{4 T_{\rm eff} r^3}{m_X}}
    \\
    \label{eq:radiationScaleHeight}
    H_{\rm rad}(\Pi_{\rm rad},\Pi_{\rm gas}) &\equiv \frac{3}{8\pi} \kappa_R(\Pi_{\rm rad},\Pi_{\rm gas}) \dot{M}_{\rm BH, acc}(1-\sqrt{R_{\rm in}/R}) \, .
\end{align}
Here, $Q_0$ is the flux at the surface of the disk (see Eq.\,\eqref{eq:alphaDiskDissipationBoundaryConditions}), and  $H_{\rm gas}$ and $H_{\rm rad}$ are gas and radiation scale-heights. Here, we make explicit that $H_{\rm rad}$ depends on $\Pi_{\rm rad}$ and $\Pi_{\rm gas}$ since it is a function of temperature and density through $\kappa_R$ .
In terms of these dimensionless parameters, the boundary conditions of Eqns.\,\eqref{eq:dimensionlessDissipation}-\eqref{eq:dimensionlessRadPressure} are
\begin{gather}
    q_{\rm surface} = q(\xi = 1) = 1  \quad q_{\rm midplane} = q(\xi = 0) = 0 
    \\
    \label{eq:boundaryPiGas1}
    \Pi_{\rm gas,surface} = \Pi_{\rm gas}(\xi = 1) = 0
    \\
    \label{eq:boundaryPiRad1}
    \Pi_{\rm rad,surface}=\Pi_{\rm rad}(\xi = 1) = 1 \, .
\end{gather}
These four boundary conditions allow one to determine $q(\xi), \Pi_{\rm gas}(\xi), \Pi_{\rm rad}(\xi)$, and $H$ \cite{suleimanov2007thickness}. An expression for $H$ can be found as follows: Insert $\Pi_{\rm gas}/(\Pi_{\rm rad}/2)^{1/4}$ from Eq.\,\eqref{eq:dimensionlessRadPressure} into Eq.\,\eqref{eq:dimensionlessGasPressure} and eliminate the differential on $\xi$ to find
\begin{align}
    \label{eq:dPiGasEq1}
    \frac{d\Pi_{\rm gas}}{d \Pi_{\rm rad}} &= \left(\frac{H}{H_{\rm rad}(\Pi_{\rm rad}, \Pi_{\rm gas})} \frac{\xi}{q(\xi)} - 1 \right) 
    \\
    \label{eq:dPiGasEq2}
    &\simeq \left(\frac{H}{H_{\rm rad}(\Pi_{\rm rad}, \Pi_{\rm gas})} - 1 \right) \, .
\end{align}
In the second line, we use the fact that when numerically solving Eqns.\,\eqref{eq:dimensionlessDissipation}-\eqref{eq:dimensionlessRadPressure} in the regime when radiation pressure dominates over gas pressure -- which is always the case when considering sufficiently large $\dot{M}_{\rm BH, acc}$ -- we find that at any fixed $r$, $q(\xi) \simeq \xi$ between $\xi=0$ (the disk midplane) and $\xi \simeq 1$ (the disk surface). As pointed out in Appendix A of \cite{Hubeny:1999hy}, this behavior of linear dissipation can also be understood analytically by noting that in this regime, $\Pi_{\rm gas} \simeq 0$  so that the term in parenthesis of Eq.\,\eqref{eq:dPiGasEq1} must be small. That $q \simeq \xi$ and $\Pi_{\rm gas} \ll \Pi_{\rm rad}$ except near the disk surface dictates that through Eq.\,\eqref{eq:dimensionlessDissipation}
\begin{align}
    \label{eq:boundaryPiRad2}
    \Pi_{\rm rad,midplane} =\Pi_{\rm rad}(\xi \ll 1) \simeq \frac{R_s}{H}\frac{\sqrt{2r^3}}{\alpha_{\rm visc}} \, ,
\end{align}
which, together with Eq.\,\eqref{eq:boundaryPiRad1}, provides the new integration domain of Eq.\,\eqref{eq:dPiGasEq2}. Integrating Eq.\,\eqref{eq:dPiGasEq1} over $\Pi_{\rm rad}$ with boundary conditions \eqref{eq:boundaryPiGas1} and \eqref{eq:boundaryPiRad1}, gives
\begin{align}
     \Pi_{\rm gas}(\Pi_{\rm rad}') &= \int_{\Pi_{\rm rad,surface}}^{\Pi_{\rm rad}'} \left(\frac{H}{H_{\rm rad}(\Pi_{\rm rad},\Pi_{\rm gas})} - 1\right) d \Pi_{\rm rad}
     \\
    \label{eq:HApproxfromDiskEquations}
     \Rightarrow H &\simeq \left[\frac{1}{\Pi_{\rm rad,midplane}-\Pi_{\rm rad,surface}} \int_{\Pi_{\rm rad,surface}}^{\Pi_{\rm rad,midplane}} H_{\rm rad}(\Pi_{\rm rad},\Pi_{\rm gas})^{-1} d\Pi_{\rm rad} \right]^{-1} \equiv 1/\langle H_{\rm rad}^{-1}  \rangle \, .
\end{align}
In the second line, we take the upper limit of the integral to be at the disk midplane, and use the fact that $\Pi_{\rm gas, midplane} \ll 1$ on the left-hand-side. The key result of this section is that when radiation pressure is strong, $H(R)$ can be understood as the harmonically-averaged radiation scale height, Eq.\,\eqref{eq:radiationScaleHeight}, averaged over the radiation pressure across the vertical structure of the disk at radius $R$. From the definition of $H_{\rm rad}$, Eq.\,\eqref{eq:radiationScaleHeight}, we see $H(R)$ is then dominantly set by the vertical position of the disk with the smallest $\kappa_R$, which typically occurs at the lowest $T$ and $\rho$. Hence, to an excellent approximation 
\begin{align}
    \label{eq:HapproxAppendix}
    H \approx \frac{3}{8\pi}\kappa_{R}(T_{\rm eff},\bar{\rho})  \dot{M}_{\rm BH, acc}(1-\sqrt{R_{\rm in}/R})
\end{align}
where $\bar{\rho}$ is the average gas density in the disk as solved for numerically from the one-scale approximation. Eq.\,\eqref{eq:HapproxAppendix} is equivalent to Eq.\,\eqref{eq:HoverR}, and we confirm numerically that it agrees well with the full numerical solutions of Eqns.\,\eqref{eq:dimensionlessDissipation}-\eqref{eq:dimensionlessRadPressure} or Eq.\,\eqref{eq:HApproxfromDiskEquations}. 

\bibliographystyle{JHEPfixed}
\bibliography{refs}

\end{document}